\pdfoutput=1
\newif\ifjournalclass
\IfFileExists{quantumarticle.cls}{\journalclasstrue}{\journalclassfalse}
\ifjournalclass
  \documentclass[a4paper,10pt,twocolumn,unpublished]{quantumarticle}
\pdfoutput=1
\else
  \documentclass[a4paper,10pt,twocolumn]{article}
  \usepackage[margin=20mm]{geometry}
  \usepackage{lmodern,caption}
\fi
\usepackage[utf8]{inputenc}
\usepackage[english]{babel}
\usepackage{amsmath,amssymb,amsthm,booktabs,graphicx,xcolor,pgfplots,cite}
\usepackage{hyperref}
\pgfplotsset{compat=1.17}
\definecolor{ocean}{HTML}{006D72}
\definecolor{brick}{HTML}{B14924}
\definecolor{ink}{HTML}{193A53}
\hypersetup{colorlinks=true,linkcolor=ink,citecolor=ocean,urlcolor=ocean,bookmarksnumbered}
\pgfplotsset{paperplot/.style={width=.907\linewidth,height=5.65cm,
axis line style={black!55},tick style={black!55},tick align=outside,
tick label style={font=\scriptsize},label style={font=\footnotesize},
legend style={font=\scriptsize,draw=none,fill=white,inner sep=2pt,cells={anchor=west}},
ymajorgrids,grid style={black!10},mark size=1.65pt}}
\allowdisplaybreaks[1]
\newtheorem{theorem}{Theorem}
\newtheorem{proposition}[theorem]{Proposition}
\newtheorem{corollary}[theorem]{Corollary}
\newtheorem{lemma}[theorem]{Lemma}
\newcommand{\tr}{\operatorname{Tr}}
\newcommand{\id}{\mathbb I}
\newcommand{\KL}{D_{\rm KL}}
\newcommand{\dd}{d_{\rm b}}
\newcommand{\EE}{\mathbb E}
\newcommand{\R}{\mathbb R}
\newcommand{\J}{\mathcal J}

\newcommand{\calP}{\mathcal P}
\newcommand{\sgn}{\operatorname{sgn}}
\newcommand{\op}{\mathrm{op}}

\newcommand{\ket}[1]{\lvert #1\rangle}
\newcommand{\bra}[1]{\langle #1\rvert}
\newcommand{\paperdoi}[2]{\href{https://doi.org/#1}{#2}}
\newcommand{\arx}[1]{\href{https://arxiv.org/abs/#1}{arXiv:#1}}

\newcommand{\papername}{Observational entropy and the cost of certifying energy descent under restricted quantum control}
\hypersetup{pdftitle={\papername},pdfauthor={Xiang Zhou}}
\begin{document}
\title{Observational entropy and the cost of certifying energy descent under restricted quantum control}
\ifjournalclass

\author[1,2]{Xiang Zhou}
\email[Corresponding author: ]{zhoux2032@163.com}

\author[1]{Xiao-Lu Tan}
\email{2743601586@qq.com}

\author[1]{Yu-Xuan Lin}
\email{lin000lin0@126.com}

\affil[1]{School of Mathematics and Physics,
Shangrao Normal College, Shangrao 334001, China}

\affil[2]{School of Physical Science and Intelligent Education, Jiangxi Province Key Laboratory of Applied Optical Technology, Shangrao 334001, China}

\else

\author{%
Xiang Zhou$^{1,2,*}$,
Wei Zhang$^{1}$,
and Ming Li$^{1}$\\[5pt]
\small $^{1}$School of Mathematics and Computational Science,
Shangrao Normal College, Shangrao 334001, China\\
\small $^{2}$School of Physical Science and Intelligent Education,
Jiangxi Province Key Laboratory\\
\small of Applied Optical Technology, Shangrao 334001, China\\[3pt]
\small $^{*}$Corresponding author:
\href{mailto:zhoux2032@163.com}{zhoux2032@163.com}}

\date{}
\fi
\maketitle

\begin{abstract}
A detector can distinguish sectors that a control line must rotate together. Can these labels help certify an energy decrease on a fresh copy? For a fixed projective readout and sectorwise Pauli rotations, the optimal exponent for strict descent with adjustable small angles equals the largest observational entropy drop retained by an executable grouping. The generator restricts the classical binary channel quantizer. At a positive target, one compatible state minimizes the gain of every allowed pulse. We use this state to select and test rotations under simultaneous limits on angle size and the number of distinct magnitudes. For one prescribed nonzero angle, fix the signed mean, a magnitude cap below one and interior first and second magnitude moments. Over arbitrary magnitude laws with free sign splitting, the exact entropy drop gives a sharper gain interval than either the third or fourth magnitude moment, apart from degenerate cases. For one such baseline the minimax absolute error with entropy is 55.46\% smaller than with both moments together. Yet at the same target, each description resolves a decision the other misses, even with five equal weights. Four-spin simulations separate the frequency of certified returns from the mean realized decrease at equal shot and angle budgets.
\end{abstract}

\section{Introduction}
Suppose a detector resolves two sectors but a control line drives them through the same angle. Pooling the two records suffices to find the signed slope of the common rotation. Does it also suffice to certify that a proposed pulse lowers the energy? The distinction matters when the readout sees one component of a qubit and a finite rotation changes the energy through two components. A constraint on the rotation can leave the extra measurement labels useful.

Variational quantum algorithms and adaptive eigensolvers must repeatedly choose gates \cite{Cerezo,adapt,Grimsley}. Barren plateaus concern concentration across circuits or parameter distributions \cite{McClean,localBP,Wang,reviewBP}. Expressibility, the observable and the underlying Lie algebra affect that concentration \cite{Holmes,Ragone,Fontana}. Here the state and insertion point are given. We seek a reliable local decision relative to a set of operations \cite{Chen}. This complements estimates of ensemble cost variance \cite{Roseler} and entropy diagnostics of weak barren plateaus \cite{Sack,shadows}.

Our information measure is the drop in observational entropy (OE) under a projective refinement \cite{OE1,OE2,reviewOE}. The ranks specify the reference law. For balanced pairs a shot records a sector $C$ and sign $B$, and the drop is $J=\ln2-H(B\mid C)$. For $N$ shots, $N\widehat J$ is the classical log generalized likelihood ratio (GLR) against conditional fairness. Sector counts and signed responses reconstruct the entire record up to order. A scalar $J$ loses the signs. Its operational meaning depends on which quantum rotations these signs control.

\subsection{Assumptions and main results}
We assume finite dimension, independent copies of a fixed state and an ideal projective readout. For the energy results we use the sectorwise Pauli model of Eq.~\eqref{eq:model}. The pulse acts coherently on a fresh copy. With a fixed number of sectors we require nonvanishing probability of return at a given alternative and optimize the exponent of the worst-case probability of a wrong return. A pulse can fail even on a state admitting another successful pulse. Logarithms are natural unless stated otherwise.

\paragraph{What can a gate retain?}
Theorems~\ref{th:span} and~\ref{th:lossless} relate the readout to stationarity and coherence. Theorems~\ref{th:rate} and~\ref{th:speeds} identify the statistical cost of specifying a direction with at most $L$ nonzero speed magnitudes. If arbitrarily small angles can be chosen anew, the strict-improvement exponent is the largest OE drop of an allowed signed grouping. Section~\ref{sec:quant} gives the exact classical equivalent. The operator fixes the pairing of opposite outcomes. Maximizing retained information can fail at a finite target. For weights $(0.7,0.3)$ and biases $(0.46,0.99)$, a single active magnitude with cap $\pi/2$ retains $0.206200$ nats by rotating both sectors, but guarantees at most $0.243813$ in normalized units. Using only the second sector retains $0.198500$ nats and can guarantee $0.257680$, enough for a target of $0.25$.

\paragraph{What is lost by pooling?}
A single compatible state minimizes the gain of every allowed pulse. This fact lets one projection specify both a test and executable angles under two simultaneous limits (Theorems~\ref{th:robust} and~\ref{th:groupenergy}). Theorem~\ref{th:pool} identifies when keeping fine labels helps a tied gate. A prescribed nonzero pulse can benefit even at zero target. For adjustable angles, within-group OE losses bound the leading change in exponent as the target grows from zero (Eq.~\eqref{eq:asymptoticOE}). We also distinguish declaring that a suitable pulse exists from specifying one, and prove that an optimum uses consecutive groups of sorted response magnitudes (Sec.~\ref{sec:selection}).

\paragraph{What does entropy add?}
Fix a common nonzero angle, the signed mean, a cap below one and interior first and second moments of the response magnitude. For arbitrary magnitude laws with free sign splitting, Theorem~\ref{th:rank} orders three sharp gain intervals on the same preparation. Retaining the exact OE drop gives the narrowest interval, followed by the fourth and then the third magnitude moment. Joint use of both moments strictly improves their individual worst-case errors (Theorem~\ref{th:score}). At the baseline of Fig.~\ref{fig:moments}, the joint error still exceeds the entropy error by a factor of $2.245$. Yet neither description settles every decision that the other settles. Propositions~\ref{prop:joint}--\ref{prop:reverse} show this at the same target, even for five equal weights. The comparisons use exact summaries. Given all signed counts, one can estimate the cost directly.

\paragraph{What does a fixed budget buy?}
We cross two angle-selection rules with two validation methods on the same pilot and validation records. This isolates a change of test at a frozen candidate. We split the gain difference into trials with joint returns and trials with a return from only one procedure. We count a decision to abstain as zero gain. Appendix~\ref{app:forecast} separately examines prediction of later stagnation.

\subsection{Relation to prior work}
Kurkoski and Yagi \cite{Kurkoski} optimize mutual information with a bound on the output cardinality of a binary-input channel. Interval clustering and sequential quantization admit dynamic programs \cite{Nielsen,He}. Degradation, upgrading and symmetric degradation are well developed \cite{TalVardy,Kartowsky,Jiao}. In particular, Jiao et al.\ give a necessary condition for optimal symmetric capacity. In our setting an involution acts on each pair of input cells of the quantizer. Each retained pair must represent one signed response of the available generators. The zero-target objective on this class is exactly classical. For positive energy targets we derive the ordering property anew from the validation factor of the physical pulse.

The posterior distribution of a binary-input channel organizes mutual information, posterior moments and the Bhattacharyya parameter \cite{Blackwell}. Extremal information combining studies how component channels constrain the information of a combined channel \cite{Sutskover}. Here a single readout constrains an unmeasured quadrature. We use classical principal representations \cite{Dette} and the small-support perspective of divergence inequalities \cite{GSS}. The ordering in Theorem~\ref{th:rank} compares sharp intervals for the \emph{same pulse} on the \emph{same preparation} under different retained summaries. Affine recovery of scalar linear functionals on convex classes is also well established \cite{Foucart}. Here the Pauli constraint identifies a realizable worst-case energy cost. It determines which of these classical summaries can certify a given action. The equal-weight models require separate arguments because one cannot freely mix lists.

OE has established links to relative entropy, recovery, generalized priors and maximum entropy \cite{Strasberg,Buscemi,Bai,Jaynes}. Classical processing induces partial orders on measurements \cite{Teixido,Orders}. Work extraction from unknown sources gives OE a thermodynamic interpretation \cite{Work}. Related problems concern extraction with limited prior information \cite{Canzio}, the sample complexity of work estimation \cite{BlackBox} and the allocation of copies between learning and extraction \cite{Guarnieri}. Pagliaro et al.\ bound work for a chosen unitary on compatible states and treat finite measurement statistics \cite{Pagliaro}. We restrict the Hamiltonian and controls so that one worst state works simultaneously for all candidates. This yields the optimum error exponent for returning a specific allowed rotation.

Operator-gradient grouping and its costs are studied in Refs.~\cite{Anastasiou,Bowles,Chinzei}. Adaptive eigensolvers can reuse measurements, allocate shots by variance or change insertion locations \cite{Reuse,Troughs}. Directional gradient methods also optimize resource allocation \cite{Coyle}. We fix the readout and insertion point.

Our statistical tools include multinomial large deviations \cite{Hoeffding}, power divergences \cite{Cressie}, safe testing, reverse information projections and e-variables for constrained hypotheses \cite{Safe,Numeraire,Clerico,Constraints}. The additional requirement here is that a supporting statistic give a permitted pulse and remain valid on \emph{every} law where that very pulse fails.

\section{A criterion for stationarity}\label{sec:span}
Consider orthogonal projectors $F_{cb}$ summing to the identity. Forgetting $b$ gives $P_c=\sum_b F_{cb}$. Write $v_{cb}=\tr F_{cb}>0$, $V_c=\tr P_c$, $p_{cb}=\tr(\rho F_{cb})$, $w_c=\sum_b p_{cb}$ and $\nu_{b|c}=v_{cb}/V_c$.
For any projective partition $\calP$, its OE is
\begin{equation}
 S_{\calP}(\rho)=-\sum_i p_i\ln(p_i/V_i).
\end{equation}
Take $0\ln0=0$ and omit zero-mass conditionals. The reduction upon refinement is
\begin{align}
 J&=S_{\{P_c\}}(\rho)-S_{\{F_{cb}\}}(\rho)\notag\\
  &=\sum_c w_c\KL(p_{\cdot|c}\|\nu_{\cdot|c})\notag\\
  &=\inf_{u}\KL(p\|u_c\nu_{b|c}).\label{eq:oe}
\end{align}
Indeed, the last divergence equals $J+\KL(w\|u)$. The infimum ranges over probability vectors. Changing the ranks without changing the probabilities generally changes the null law.

For a cost $H$ and an appended gate $e^{itG_j}$ with $G_j$ Hermitian, write $B_j=i[G_j,H]$. The derivative of the energy at zero is $-\tr(\rho B_j)$. Stationarity here means that all these derivatives vanish. Both signs of each infinitesimal control are allowed.
\begin{theorem}[Readout criterion]\label{th:span}
For every density operator, $J=0$ is equivalent to stationarity if and only if the two real spans below agree.
\begin{equation}
 \operatorname{span}_{\R}\{B_j\}_j =
 \operatorname{span}_{\R}\{F_{cb}-\nu_{b|c}P_c\}_{c,b}.
 \label{eq:span}
\end{equation}
\end{theorem}
\begin{proof}
All operators in both lists are traceless. Equation~\eqref{eq:oe} gives the zero set on the right as the density matrices orthogonal to every listed contrast. The corresponding description on the left follows by differentiation. For every traceless Hermitian $T$, $\id/d+\epsilon T$ is a state for sufficiently small $|\epsilon|$, where $d$ is the dimension. Equality on states therefore gives equality of orthogonal complements in the traceless space. The reverse implication is immediate.
\end{proof}
In particular, incompatible gradient operators cannot all be represented this way by a single projective refinement. A coarsening can also retain too many contrasts. If only the sum of two derivatives is controllable, equal and opposite responses must count as stationary for that control.

\begin{corollary}[Feasibility at fixed cost]\label{cor:admissible}
Let $\Pi_e$ be the full spectral projectors of $H$. Some family of Hermitian generators satisfies Eq.~\eqref{eq:span} if and only if each contrast $D_{cb}=F_{cb}-\nu_{b|c}P_c$ satisfies
\begin{equation}
 \Pi_e D_{cb}\Pi_e=0\quad\text{for every }e .
\end{equation}
\end{corollary}
\begin{proof}
Every commutator with $H$ vanishes within each eigenspace. Conversely, for each such $D_{cb}$ take a generator with zero diagonal blocks and
\[
 \Pi_e G_{cb}\Pi_{e'}=\frac{\Pi_e D_{cb}\Pi_{e'}}{i(e'-e)}
 \quad(e\ne e').
\]
It is Hermitian and $i[G_{cb},H]=D_{cb}$.
\end{proof}
Thus a nontrivial refinement diagonal in the energy basis cannot by itself detect stationarity for all states. The construction does not bound gate complexity or generator norm near a degeneracy. For an existing circuit parameter, the test applies to the generator conjugated through the downstream unitary gates to the output.

\paragraph{Why the ranks matter.}
On a qutrit let $D=\ket0\bra1+\sqrt2\ket1\bra2$, $H=D+D^\dagger$ and $G=(D-D^\dagger)/(2i)$. Then $i[G,H]=\id-3\ket2\bra2$. Refine the trivial partition by measuring whether the system is in level 2. If this occurs with probability $p$, the energy derivative is $3p-1$ and
\[
 J=p\ln(3p)+(1-p)\ln[3(1-p)/2].
\]
The laws $p=1/3$ and $2/3$ have the same binary Shannon entropy. Their OE reductions are zero and $(\ln 2)/3$, respectively. Only the first law is stationary. The raw population suffices if one knows which value defines stationarity. The rank term in OE supplies that reference automatically when Eq.~\eqref{eq:span} holds.

\subsection{A balanced readout and an exact energy step}
Let $X,Y,Z$ be a Pauli triple with possible multiplicity, and let sector projectors $P_c$ commute with the triple. Assume
\begin{equation}
 H=H_0-\lambda Z,\quad \lambda>0,\quad [H_0,P_cY]=0
 .
 \label{eq:model}
\end{equation}
The last condition holds for each $c=1,\ldots,K$. No commutation of $H_0$ with $Z$ is required. For $u\in[-1,1]^K$ consider
\begin{equation}
 U_u(t)=\exp\left(\frac{it}{2}\sum_c u_c P_cY\right).
\end{equation}
The speed constraint is per sector. It fixes the operator norm of the generator to at most $1/2$. It does not charge for the synthesis of a controlled gate. The fine readout
\begin{equation}
 F_{cb}=P_c(\id+bX)/2,\qquad b\in\{-1,1\},
\end{equation}
has equal ranks within each sector since $Z$ interchanges the signs. Define
\begin{align}
 m_c&=p_{c+}-p_{c-}=\tr(\rho P_cX),&
 r_c&=m_c/w_c,\notag\\
 A&=\sum_c |m_c|,& Q&=\sum_c w_c r_c^2.\label{eq:A}
\end{align}
Set $r_c=0$ for $w_c=0$. With $z=\tr(\rho Z)$ and $L_u(t)=\tr(HU_u(t)\rho U_u(t)^\dagger)$,
\begin{align}
 -L'_u(0)/\lambda&=u\cdot m, &
 \max_{\|u\|_\infty\le1}u\cdot m&=A.\label{eq:slope}
\end{align}
For sign controls $s_c=\pm1$, conjugating $Z$ gives $Z\cos t+\sum_c s_c P_cX\sin t$. Thus
\begin{align}
 [L_s(0)-L_s(t)]/\lambda&=z(\cos t-1)+(s\cdot m)\sin t,\notag\\
 \max_{s,\,0\le t\le\pi}\frac{L_s(0)-L_s(t)}{\lambda}
 &=\sqrt{z^2+A^2}-z.\label{eq:gain}
\end{align}
The second equality follows by choosing signs aligned with $m$ and maximizing a sinusoid, as in analytic one-angle updates \cite{Nakanishi,Ostaszewski}. If $A=0$ and $z<0$, a finite rotation can still help. A slope certificate addresses first-order descent. Estimating $z$ may require another setting.

Write $\dd(x\|y)$ for the divergence between binary laws with means $x,y\in[-1,1]$ on $\{-1,1\}$. Then
\begin{align}
 f(x)&=\dd(x\|0)=\tfrac12\sum_{b=\pm1}(1+bx)\ln(1+bx),\notag\\
 J&=\sum_c w_c f(r_c).
 \label{eq:f}
\end{align}
The scalar $J$ is determined by the sector weights and the full signed response vector. Its utility lies in the decision problem solved by the aggregation. In the balanced case it is also $\ln2-H(B|C)$ for the recorded sign $B$ and sector $C$. No reconstruction of $S(\rho)$ is needed.

\begin{proposition}[Resolution and robustness]\label{prop:bounds}
In the balanced model,
\begin{equation}
 f(A)\le f(\sqrt Q)\le J\le (\ln 2)A.
 \label{eq:bounds}
\end{equation}
If sectors are merged and controls tied accordingly, the fine and merged values satisfy
\begin{equation}
 f(A_{\rm fine}-A_{\rm merged})\le J_{\rm fine}-J_{\rm merged}.
 \label{eq:merge}
\end{equation}
For an actual Hamiltonian $H+R$ with $\|R\|_{\op}\le\epsilon$, the optimal slope differs from $\lambda A$ by at most $\epsilon$.
\end{proposition}
\begin{proof}
The series $f(x)=\sum_{k\ge1}x^{2k}/[2k(2k-1)]$ gives convexity of $f(\sqrt{\cdot})$ including the endpoints. Apply Jensen's inequality, $A^2\le Q$ and the chord between $0$ and $1$. Within a merged sector let $v=\EE|r|$ and $u=|\EE r|$. The loss is at least $f(v)-f(u)\ge f(v-u)$ since $f'$ increases on $[0,1)$. Average and apply Jensen again. The lower bound is attained with two equally weighted opposite responses of equal magnitude. The perturbation claim follows from $\|[G,R]\|_{\op}\le 2\|G\|_{\op}\epsilon$ uniformly in the control.
\end{proof}

\subsection{How much coherence reaches the readout?}
Let $\Delta_Z(\rho)=(\rho+Z\rho Z)/2=\sigma$. Its block coherence $C_Z=D(\rho\|\sigma)=S(\sigma)-S(\rho)$ uses quantum relative entropy $D$ and von Neumann entropy $S$ \cite{Aberg,BCP,Bischof}. The readout of $\sigma$ has the same weights $w_c$ and fair conditional signs. Hence $J\le C_Z$ by data processing. The comparison uses a matched dephased input. It is sensitive to coherence only insofar as the measurement can detect it \cite{Theurer}.

\begin{theorem}[Lossless readout]\label{th:lossless}
Let $T=\sum_c r_c P_c X$. Then $J=C_Z$ if and only if
\begin{equation}
 [T,\sigma]=0,\qquad \rho=\sigma(\id+T).
 \label{eq:lossless}
\end{equation}
\end{theorem}
\begin{proof}
The support of $\rho$ lies in that of $\sigma$, since $\sigma\ge\rho/2$. Equality in relative-entropy data processing for the measurement, by the Petz criterion \cite{Petz}, is equivalent to
\[
 \rho=\sqrt\sigma(\id+T)\sqrt\sigma .
\]
Indeed, the likelihood ratios on positive-weight sectors are $1+br_c$. Zero-weight sectors are annihilated by $\sqrt\sigma$. Now $\tr(\rho T)=\sum_c w_cr_c^2=\tr(\sigma T^2)$ and $\tr(\sigma T)=0$. Substitution gives
\[
 \tfrac12\|[\sqrt\sigma,T]\|_2^2=
 \tr(\sigma T^2)-\tr(\sqrt\sigma T\sqrt\sigma T)=0,
\]
where the norm is Hilbert--Schmidt. This proves necessity. Conversely, Eq.~\eqref{eq:lossless} gives the recovery identity.
\end{proof}
The commuting lift $\rho=\sum_{cb}p_{cb}F_{cb}/v_{cb}$ saturates the bound for every law $p$. In contrast, a $Y$ eigenstate on the target with a fixed spectator state has $C_Z=\ln 2$ and $J=0$. The orientation of the readout matters.

\section{The cost of a reliable declaration}\label{sec:rate}
Fix $K$ and the readout. Let $N$ independent shots have law $p$. A slope threshold $\lambda a$ in physical units defines the null
\begin{equation}
 \mathcal N_a=\{q:A(q)\le a\},\qquad 0\le a<1.
\end{equation}
The weights under $q$ are unknown and may differ from those under $p$. Consider a procedure which either abstains or declares that $A>a$. Its risk $R_N$ is the supremum of the declaration probability over $\mathcal N_a$. At a fixed active law $p$ with $A(p)>a$, require the probability of a declaration to have positive lower limit.
The exponent is $\liminf_N -N^{-1}\ln R_N$. Our constructions attain power tending to one. In a second task the procedure must return a control $u$ and the risk becomes
\begin{equation}
 \sup_q\Pr_q\{\text{a control is returned and }u\cdot m(q)\le a\}.
 \label{eq:named}
\end{equation}
This risk counts a wrong choice even when a better control exists. The exponents describe verification under repeated preparation, without a promise that the state belongs to a low-dimensional ansatz.

For any law $p$, including empirical laws with empty cells, define $\J_a(p)$ by the infimum in Eq.~\eqref{eq:proj}. It is zero on $\mathcal N_a$. An optimal exponent means the supremum over sequences of admissible procedures.

\subsection{The classical test on these records}
Let $\ell_N(q)=\sum n_{cb}\ln q_{cb}$ and $\widehat p_{cb}=n_{cb}/N$. Subtracting log likelihoods gives the identity
\begin{equation}
 \sup_q\ell_N(q)-\sup_{A(q)\le a}\ell_N(q)
   =N\J_a(\widehat p).
 \label{eq:GLR}
\end{equation}
It holds record by record, even with zero counts. For $a=0$ the fitted law is $\widehat w_c/2$ per sign. More generally Eq.~\eqref{eq:oe} uses $\widehat w_c\nu_{b|c}$. At $a>0$ the GLR still applies, but $\J_a$ generally differs from the original OE reduction. A likelihood ratio against a specified alternative and an integrated likelihood ratio use different numerators.

For comparison let $p^\leftrightarrow$ exchange the two signs in every sector. With total variation defined as half the $\ell^1$ distance, Jensen--Shannon divergence in nats and $\Delta(p,q)=\sum_i(p_i-q_i)^2/(p_i+q_i)$, substitution gives
\begin{align*}
 A&=\mathrm{TV}(p,p^\leftrightarrow),\quad
 Q=\tfrac12\Delta(p,p^\leftrightarrow),\\
 J&=\mathrm{JS}(p,p^\leftrightarrow).
\end{align*}
Zero denominators contribute zero. The corresponding symmetry tests and divergences have a long classical history \cite{Bowker,Topsoe,Cressie}. When $w$ and the signed appended-gate responses $m$ are available, $p_{c\pm}=(w_c\pm m_c)/2$ reconstructs every statistic here. Holding $m=(0.2,0)$ fixed while changing $w$ from $(0.5,0.5)$ to $(0.25,0.75)$ changes $J$ from $0.5 f(0.4)$ to $0.25 f(0.8)$. This difference is supplied by the measured sector populations. The gradient vector of the upstream ansatz is a separate observable.

The threshold in a pointwise exponent may depend on the target alternative. A fixed numerical test sequence has just one worst-case risk sequence. The optimization here asks for its best attainable exponential decay at each specified law, without imposing a common optimal threshold across alternatives. We reserve $t$ in the remaining statistical arguments for the parameter of a likelihood factor and use $\theta$ for a physical pulse duration.

\subsection{Existence, sign controls and graded controls}
\begin{theorem}[Three declaration tasks]\label{th:rate}
At a fixed active law $p$ with $w_c>0$ and $|r_c|<1$, the optimal exponents are
\begin{align}
 \text{existence:}\quad &\J_a(p)=\inf_{q\in\mathcal N_a}\KL(p\|q),\label{eq:proj}\\
 \text{named sign control:}\quad &\dd(A\|a),\label{eq:sign}\\
 \text{named graded control:}\quad &\J_a(p).
 \label{eq:graded}
\end{align}
Here a graded control allows any $u\in[-1,1]^K$. At $a=0$, the identity $\J_0=J$ for the existence problem includes boundary laws. For $0<a<A$, put $x_c=|r_c|$. There is a unique root $t\in(0,\max x_c)$ of
\begin{equation}
 (1+at)\sum_c w_c(x_c-t)_+=a(1-t^2).
 \label{eq:root}
\end{equation}
Set $\ell_c=\min(x_c,t)$ and $v_c=\sgn(r_c)\ell_c$. Then
\begin{align}
 q^*_{cb}&=\frac{(1+at)p_{cb}}{1+bv_c},\label{eq:qstar}\\
 \J_a&=\sum_c w_c[ f(x_c)-\dd(x_c\|\ell_c)]
          -\ln(1+at).\label{eq:clip}
\end{align}
A graded direction attaining the exponent is $u_c=v_c/t$. For $a=0$ one can take $t=\max_c x_c$.
\end{theorem}

\begin{proof}
\emph{Converse for existence.}
For any fixed $q$ of finite divergence, the log likelihood ratio per shot converges in $p$-probability to $\KL(p\|q)$. Intersect the declaration event with the set on which this ratio is at most $\KL(p\|q)+\delta$. Its $p$-probability stays bounded away from zero. Changing measure gives the converse after taking $\delta\downarrow0$ and the infimum over the null. The same bound applies to every named control, because on $\mathcal N_a$ all controls fail.

\emph{Projection.}
For $a=0$ the null consists precisely of conditional fair coins, so Eq.~\eqref{eq:oe} applies.
For $a>0$, divide the left side of Eq.~\eqref{eq:root} by $1-t^2$. Each nonzero summand decreases strictly, since for $x>t$ its logarithmic derivative is at most
\[
 \frac{a}{1+at}-\frac{1}{1+t}<0 .
\]
The sum decreases from $A$ to zero. For $u=v/t$ the nonnegative one-shot factor
\begin{equation}
 W(c,b)=\frac{1+bt u_c}{1+at}
 \label{eq:e}
\end{equation}
has expectation at most one under every law satisfying $u\cdot m(q)\le a$. The log-sum inequality gives $\KL(p\|q)\ge\EE_p\ln W$ there. To check equality, use $q^*=p/W$. Its signed masses are
\[
 m_c(q^*)=(1+at)w_c\frac{r_c-v_c}{1-v_c^2}.
\]
They vanish in the unsaturated sectors. All others align with the unit entries of $u$. Equation~\eqref{eq:root} gives $A(q^*)=u\cdot m(q^*)=a$. In particular $1=\sum q^*W=(\sum q^*+ta)/(1+ta)$, giving $\sum q^*=1$. This proves optimality even for the single larger half-space associated with this $u$. Taking the log expectation gives Eq.~\eqref{eq:clip}. At zero threshold $v=r$ yields $q^*_{cb}=w_c/2$.

\emph{Achievability without knowing the state.}
For existence one may use the empirical law $\widehat p$. A declaration at $\J_a(\widehat p)\ge h$ has risk at most $(N+1)^{2K}e^{-Nh}$ by the method of types \cite{Hoeffding}. For a named graded control a more constructive test uses the first $\lceil\sqrt N\rceil$ shots to estimate $p$ with one pseudocount per cell. If active, solve for $u,t$ from that estimate. Otherwise abstain. On the independent remainder multiply the factors in Eq.~\eqref{eq:e} and declare only when the product reaches $\exp(Nh)$. Conditional on training, the probability of a wrong return is at most $e^{-Nh}$ by Markov's inequality. For every $h<\J_a(p)$, power tends to one by consistency, continuity of the root and the law of large numbers. In a compact neighborhood of the limiting parameters $t<1$ keeps the log factors uniformly bounded, so the conditional law of large numbers applies. The limiting score $u\cdot m(p)$ exceeds $a$ since $\EE_p\ln W>0$. Taking the supremum over $0<h<\J_a(p)$ proves the rate. For the empirical test, consistency follows from the displayed projection at interior active laws and continuity of $J$ at zero tolerance, including boundary laws. More generally, under Eq.~\eqref{eq:span}, the zero-tolerance existence exponent is $J$ for \emph{any} ranks. In that case the stationary laws are exactly $u_c\nu_{b|c}$, every such law has a block-uniform lift, and the same converse and type argument use Eq.~\eqref{eq:oe} with the actual alphabet size.

\emph{Named signs.}
For fixed $s$, $b s_c$ is a binary observation with mean $M_s=s\cdot m(p)$. For $M_s>a$,
\begin{equation}
 \inf_{q:s\cdot m(q)\le a}\KL(p\|q)=\dd(M_s\|a).
 \label{eq:half}
\end{equation}
Data processing gives the lower bound. Retaining the conditional distribution of $c,b$ given the aligned sign and setting its mean to $a$ attains it. If $M_s\le a$, the infimum is zero. Some sign pattern must have return probability bounded away from zero along a subsequence, since there are finitely many. Applying the same change of measure on that subsequence bounds the exponent by $\dd(A\|a)$. Conversely, learn signs on a vanishing fraction as above and run the corresponding one-sided binary likelihood test on the remainder. Any limiting choices on zero-response cells give mean $A$. Equivalently, test all $2^K$ signs with a union bound, which costs only $K\ln 2$ in log evidence.
\end{proof}

The use of an independent validation sample follows the principle of split likelihood methods \cite{Universal}. The factor in Eq.~\eqref{eq:e} is a bounded-mean bet \cite{Bet}. What matters for gate selection is that the optimal bet is itself an allowed vector of angular speeds. A graded certificate need not implement the largest instantaneous slope.

\begin{corollary}[When signs suffice]\label{cor:threshold}
Under the hypotheses of Theorem~\ref{th:rate}, put $t_0=(A-a)/(1-aA)$. Then
\begin{equation}
 \J_a=\dd(A\|a)\quad\Longleftrightarrow\quad
 \min_c |r_c|\ge t_0 .
 \label{eq:threshold}
\end{equation}
At zero threshold the gap is the mutual information between the sector and the aligned sign for $s_c=\sgn r_c$, with arbitrary signs at zero.
\end{corollary}
\begin{proof}
With aligned signs and $t=t_0$, Eq.~\eqref{eq:e} is the optimal binary likelihood ratio. For each cell the numerator's conditional expected log is strictly concave in $v_c=t u_c$, maximized on $[-t,t]$ by clipping $r_c$. If any $x_c<t_0$, clipping strictly improves the expectation at $t_0$ and yields a valid factor for the existence test. Otherwise $t_0$ solves Eq.~\eqref{eq:root} for $a>0$, or all $x_c=A$ for $a=0$. Finally $J-f(A)=H(Bs_C)-H(Bs_C|C)$.
\end{proof}

\paragraph{Computing the projection with zero counts.}
The interior restriction in Theorem~\ref{th:rate} matters when Eq.~\eqref{eq:GLR} is evaluated. For $0<a<A$ discard unoccupied sectors and let $R_1=\sum_{x_c=1}w_c$. As $t\uparrow1$, the left side of Eq.~\eqref{eq:root} divided by $1-t^2$ tends to $(1+a)R_1/2$. If this limit is below $a$, the interior formula works, with $x_c=1$ allowed. Otherwise put $t=1$, $v=r$ and
\[
 \J_a=J-\ln(1+a),\qquad
 \xi=(1+a)R_1/2-a .
\]
To verify the endpoint, put $(1+a)w_c/2$ on each occupied cell. Within a pure sector put $\xi w_c/R_1$ on its unobserved partner. These masses sum to one and give $A(q^*)=r\cdot m(q^*)=a$. On the empirical support $p/q^*=W$, and the extra cells have $W=0$. The log-sum bound is therefore tight. For a single observed sign one obtains $\ln[2/(1+a)]$ despite the absence of an interior root. Use Eq.~\eqref{eq:oe} at $a=0$ and zero on the null.

\paragraph{What a rate implies at finite $N$.}
For a declaration probability of at least $\pi$ at the active law and risk at most $\alpha<\pi$, processing the record down to the decision gives the necessary condition
\begin{equation}
 N\J_a(p)\ge\pi\ln\frac{\pi}{\alpha}
 +(1-\pi)\ln\frac{1-\pi}{1-\alpha}.
 \label{eq:nshot}
\end{equation}
Indeed, the divergence of the decision laws is bounded by $N\KL(p\|q)$ for every null law. The binary divergence increases as the two probabilities separate. This bound also applies to a named control by ignoring its identity. Its converse need not hold at finite $N$.

\paragraph{Calibration.}
General continuity bounds for OE concern perturbations of a state or measurement \cite{Cont}. Here a direct way to protect the decision is to bound the total variation distance of the observed law from the ideal law by $\delta$. Every score $bu_c$ has absolute value at most one, so its mean changes by at most $2\delta$. To certify a true slope above $\lambda a$ in the presence of both this error and the perturbation in Proposition~\ref{prop:bounds}, one can test at $a+2\delta+\epsilon/\lambda$ when this is below one. This requires an independent bound on the errors and independent records from a fixed observed law.

\paragraph{Quantum scope of the slope rates.}
The slope exponents also hold in a minimax sense if one may jointly measure $N$ copies but must retain power for every state inducing the specified active law. Indeed, the commuting lifts following Theorem~\ref{th:lossless} form a subexperiment on which any collective measurement is a randomized processing of $N$ records. The classical converses apply on that family. The prescribed readout attains the guarantees uniformly on each fiber of states. This argument makes no assertion of pointwise optimality on a known coherent family, where quantum composite testing can be subtler \cite{Berta}.

\paragraph{Certifying small response.}
Failure to reject stationarity gives no upper bound on $A$. For $A<a<1$ the opposite separation satisfies
\begin{equation}
 \inf_{q:A(q)\ge a}\KL(p\|q)=\dd(A\|a).
\end{equation}
Indeed the excluded set is a union over sign half-spaces. Reversing Eq.~\eqref{eq:half} and minimizing gives the claim. The same type bound and converse apply. Thus the direction of the decision changes the role of OE.

\section{What survives simpler summaries?}
\subsection{Exact cost of quadratic thresholding}
Suppose the null is $A=0$ and we declare descent for large empirical $Q$, where hats denote substitution of the empirical law. The statistic $N\widehat Q$ is the Pearson statistic for conditional fair signs with fitted sector counts. The likelihood-ratio statistic for the same problem is $2N\widehat J$. These are familiar members of the power divergence family \cite{Cressie}. Our comparison of large-deviation rates is related to Bahadur efficiency \cite{Bahadur}.

\begin{proposition}[Threshold exponents]\label{prop:quadratic}
For fixed $K$ and an interior active law, the best false-declaration exponents among upper thresholds on $\widehat A$, $\widehat Q$ and $\widehat J$ are, respectively,
\begin{equation}
 f(A),\qquad f(\sqrt Q),\qquad J .
 \label{eq:exps}
\end{equation}
The second threshold loses strictly to the third unless $|r_c|$ is constant on the occupied sectors.
\end{proposition}
\begin{proof}
For a threshold $q_0\in(0,1)$, the infimum of $J(p')$ over $Q(p')\ge q_0$ is $f(\sqrt{q_0})$ by Eq.~\eqref{eq:bounds}, attained by constant magnitudes. By Eq.~\eqref{eq:oe} and the finite-alphabet type bound, the worst null probability is at most $(N+1)^{2K}\exp[-Nf(\sqrt{q_0})]$. The same argument applies to the other statistics. For the converse, thresholds with positive limiting power at $p$ cannot have a subsequential limit above the corresponding population statistic. Choose a law with constant magnitude just above the required magnitude. The threshold event then has power tending to one there. Change measure to the fair law with the same weights and take the magnitude down to the boundary. Thresholds just below the population values attain the stated suprema. The strict inequality follows from strict convexity of $f(\sqrt{\cdot})$.
\end{proof}
This comparison concerns upper thresholds and a fixed-power large-deviation criterion. It does not rule out other uses of the original counts. Near zero, $J=Q/2+\sum_c w_c r_c^4/12+O(\max_c|r_c|^6)$, so little separates the statistics for uniformly weak signals.

The series in Proposition~\ref{prop:bounds} gives the more specific loss
\[
 J-f(\sqrt Q)=\frac{\operatorname{Var}_{w}(r_c^2)}{12}
                  +O(\max_c|r_c|^6).
\]
Thus heterogeneity of the squared conditional means is the leading correction. Full signed counts permit all three tests at the same preparation cost.

\subsection{Which upper thresholds are optimal?}

\begin{theorem}[Ordering at fixed tolerance]\label{th:tolerant-order}
Fix $0\le a<1$. A fixed continuous score $T$ on the entire simplex attains the pointwise existence exponent by upper thresholds at every interior active law if and only if there is a strictly increasing continuous $\varphi$ on $[0,\ln(2/(1+a))]$ such that
\begin{align*}
 T(p)&=\varphi(\J_a(p)) &&\text{if } A(p)\ge a,\\
 T(p)&\le\varphi(0) &&\text{if } A(p)<a.
\end{align*}
Thresholds may depend on the target law. Ties use only the score and external randomness.
\end{theorem}
\begin{proof}
Joint convexity of relative entropy and convexity of the null give convexity of $\J_a$. Compactness and lower semicontinuity give lower semicontinuity of $\J_a$. Mixing any minimizing law with a small fraction of a full-support fair law gives upper semicontinuity. Let $p^\leftrightarrow$ reverse every recorded sign. The feasible law $[(1+a)p+(1-a)p^\leftrightarrow]/2$ gives the upper bound $\ln(2/(1+a))$. With fixed positive weights and every conditional mean equal to $x\in[a,1]$, the rate $\dd(x\|a)$ covers the entire interval.

For interior alternatives $p,q$ with $\J_a(p)>\J_a(q)>0$, we must have $T(p)\ge T(q)$. Otherwise every upper threshold with nonvanishing power at $p$ has power tending to one at $q$, bounding its exponent by $\J_a(q)$. Mixing one of two equal-rate laws with its conditional fair law strictly lowers the positive rate by convexity. Taking a limit in the weak ordering and then exchanging the laws gives equality of the scores. The constant-mean path thus defines a continuous nondecreasing $\varphi$. Every law with $A\ge a$ is a limit of interior alternatives by mixing in a full-support law with aligned signs and constant magnitude greater than $a$. The asserted equality extends there by continuity.

A nontrivial plateau would give two distinct positive levels in its interior. Under either corresponding law the empirical score equals the same constant with probability tending to one. Power at the higher level therefore implies power at the lower level, contradicting the exponent there as an upper bound. If any null score exceeded $\varphi(0)$, an active law with smaller score would have exponent zero by the same ordering argument. Conversely, for every $h>0$ in range, thresholding $T$ at $\varphi(h)$ reproduces the projection test at $h$.
\end{proof}

When $a>0$, the scores $\J_a$ and $\J_a-(a-A)_+$ give identical positive upper level sets but differ on the interior of the null.

At $a=0$ Theorem~\ref{th:tolerant-order} reduces to $T=\varphi\circ J$ everywhere. The scope is a fixed continuous score used by upper thresholds. It makes no claim about arbitrary decision rules, finite-sample most powerful tests or the uniqueness of a quantum measurement.

For $a=0.30$ take equal weights on two sectors. The active means $(0.31,0.31)$ give $(Q,J)=(0.09610,0.048851)$ and $\J_a=0.00005507$. The null means $(0.59,0)$ give $(0.17405,0.092945)$. Any upper threshold on the original $J$ or $Q$ with nonvanishing power at this alternative has false-declaration probability tending to one at that null. Even retaining $J$ exactly can lose the entire exponent once the target changes.

\section{What the controls can retain}

\subsection{How many distinct speeds are needed?}
\label{sec:speed}
Keep the interior active law of Theorem~\ref{th:rate}.
Write $M_p(u)=u\cdot m(p)$ and define
\[
 D_a(p,u)=\inf_{q\,:\,M_q(u)\le a}\KL(p\|q).
\]
We first give a reduction that allows the chosen direction to vary continuously with the data.

\begin{lemma}[Selection from a compact set]\label{lem:compact}
Let $\mathcal U$ be a compact set of controls with $\|u\|_\infty=1$ containing the sign patterns. Under risk~\eqref{eq:named}, the pointwise optimum is
\begin{equation}
 \max_{u\in\mathcal U}D_a(p,u),\qquad
 D_a(p,u)=\max_{0\le t<1}\EE_p\ln W ,
 \label{eq:dirrate}
\end{equation}
with $W$ from Eq.~\eqref{eq:e}. If power at $p$ counts only returns with $M_p(u)\ge s$, $0\le s\le A$, restrict the first maximum to those directions.
\end{lemma}

\begin{proof}
If $M_p(u)\le a$, both directional values vanish. Otherwise the expected log starts with positive derivative and tends to $-\infty$ at $t=1$ by full support. At an interior maximum, differentiating gives
$\sum_{cb}(p_{cb}/W)(bu_c-a)=0$.
Together with $\sum (p_{cb}/W)W=1$, this makes $p/W$ a law on the required boundary. The log-sum bound is exact. The divergence is continuous in $(p,u)$ near the given interior law since the decay at $1$ is uniform there.

Let $I$ be the restricted maximum. For each eligible $u$ choose a law $q_u$ with $\KL(p\|q_u)<I+\epsilon$ and $M_{q_u}(u)<a$. Strictness follows by mixing the projection with a small amount of mass on an outcome having $bu_c=-1$. This same law makes every direction in a neighborhood of $u$ wrong. Finitely many neighborhoods cover the eligible set. Along a subsequence one of them receives a return with probability bounded away from zero under $p$. Changing measure to its $q_u$ bounds the exponent by $I+\epsilon$.

For the pointwise lower bound fix a maximizing direction and use Eq.~\eqref{eq:e} at any log threshold $Nh$ with $0<h<I$. Without a slope constraint one can also maximize $D_a(\widehat p,u)$ on the full sample and return the maximizer only for a value at least $h$. At a wrong return, $\KL(\widehat p\|q)\ge h$ by definition, even for empty cells. The type bound gives risk at most $(N+1)^{2K}e^{-Nh}$ without a union bound over directions. An empirical maximum exists by upper semicontinuity, using the same strict perturbation with full support. Consistency gives power tending to one.
\end{proof}

\paragraph{Empty cells for a fixed direction.}
For a normalized direction put $X=bu_c$ and $\kappa=t/(1+at)$. For every empirical law the directional rate is the maximum of
\[
 \EE_{\widehat p}\ln W,\qquad W=1+\kappa(X-a),
 \qquad 0\le\kappa\le (1+a)^{-1}.
\]
Omit empty cells. The interior proof applies unless the maximum is at an endpoint. At the left endpoint the rate is zero. At the right endpoint all cells with $X=-1$ must be empty. The left derivative $\xi=\EE_{\widehat p}[(X-a)/W]$ is nonnegative. The masses $\widehat p/W$ on the empirical support sum to $1-\kappa\xi$. Put the missing mass $\kappa\xi$ on any cell with $X=-1$. The resulting distribution has mean $a$ for $X$ and attains the log-sum bound.

Let $\mathcal U_L$ permit zero and at most $L$ distinct positive magnitudes, freely chosen for a single pulse of common duration. Normalize the largest to one. For a positive slope, rescaling up to this limit can only increase the slope and shrink the directional null. For $L=1$ we obtain ternary controls. Write $I_{a,L}$ for the optimal rate and set
\[
 g_x(v)=f(x)-\dd(x\|v)
       =\tfrac12\ln(1-v^2)+x\operatorname{atanh}v .
\]
Let $t_*$ solve Eq.~\eqref{eq:root} for $a>0$, and set $t_*=\max_c x_c$ for $a=0$.

\begin{theorem}[Loss from a finite number of speeds]\label{th:speeds}
For $1\le L\le K$,
\begin{equation}
 J-I_{a,L}=\min_v\left\{\sum_c w_c\dd(x_c\|v_c)
                     +\ln(1+a\|v\|_\infty)\right\},
 \label{eq:speedloss}
\end{equation}
where $0\le v_c<1$ with at most $L$ distinct positive entries. In particular,
\begin{align}
 I_{a,1}&=\max_{0\le t<1}
 \left\{\sum_c w_c[g_{x_c}(t)]_+-\ln(1+at)\right\},\label{eq:ternary}\\
 I_{a,L}&=\J_a\quad\Longleftrightarrow\quad
 L\ge \#\{\min(x_c,t_*)\,:\,x_c>0\}.\label{eq:losslessL}
\end{align}
The braces in Eq.~\eqref{eq:losslessL} count distinct values. At positive tolerance the loss relative to the graded optimum is the minimum in Eq.~\eqref{eq:speedloss} minus $J-\J_a$, where $\J_a$ is given by Eq.~\eqref{eq:clip}.

Sort the sectors by increasing $x_c$. Consider an optional initial interval $G_0$ of idle sectors and at most $L$ consecutive nonempty groups $G$ on the rest. Write $W_G=\sum_{c\in G}w_c$ and $\mu_G=\sum_{c\in G}w_c x_c/W_G$. At zero tolerance the loss is the minimum over these partitions of
\begin{equation}
 \sum_{c\in G_0} w_cf(x_c)
 +\sum_G\left[\sum_{c\in G}w_cf(x_c)-W_Gf(\mu_G)\right].
 \label{eq:groupgap}
\end{equation}
\end{theorem}

\begin{proof}
Aligning each sign increases or preserves both the expected log and the slope. Put $v_c=t|u_c|$ in Eq.~\eqref{eq:dirrate}. Then $t=\|v\|_\infty$, giving Eq.~\eqref{eq:speedloss}. For one speed each sector can contribute either $g_x(t)$ or zero, proving Eq.~\eqref{eq:ternary}. At fixed $t$ the unique unconstrained best entry on $[0,t]$ is $\min(x,t)$ because $g'_x(v)=(x-v)/(1-v^2)$. For $a>0$ the resulting objective has its unique maximum at $t_*$ by Eq.~\eqref{eq:root}. For $a=0$ every divergence must vanish to attain $J$. This proves Eq.~\eqref{eq:losslessL}.

For fixed available levels assign each $x$ to a maximizer of $g_x(v)$, including the option $v=0$. Discarding unused levels cannot increase the penalty. As functions of $x$ these are lines of increasing slope in $v$, so a monotone assignment exists. Each positive group contributes $W_Gg_{\mu_G}(v_G)$ before the penalty. At $a=0$ its optimal level is $\mu_G$, proving Eq.~\eqref{eq:groupgap}. A zero mean can be assigned to the idle group.
\end{proof}

\begin{corollary}[OE retained by an executable refinement]\label{cor:grouped}
Partition the sectors into at most $L$ active groups $G$ and an optional idle set. In each active group choose a sign $\sigma_c$ for every member and form
\[
 P_G=\sum_{c\in G}P_c,\qquad
 F_{Gb}^{\sigma}=\sum_{c\in G}F_{c,\sigma_c b}.
\]
Leave the idle projector unrefined. Let $J_{\mathcal G,\sigma}$ be the OE reduction of this pair of measurements. Then
\begin{equation}
 I_{0,L}=\max_{\mathcal G,\sigma}J_{\mathcal G,\sigma}.
 \label{eq:grouped}
\end{equation}
For any signs define $D=\sigma_C B$ and let $U$ denote the group. With the idle event indexed by zero, the exact loss for this grouping is
\begin{align}
 J-J_{\mathcal G,\sigma}
 &=\sum_{c\in G_0}w_cf(x_c)\notag\\
 &\quad+\sum_{G\ne G_0}W_G I(C;D\mid U=G).
 \label{eq:group-info}
\end{align}
\end{corollary}
\begin{proof}
For every active group both subprojectors have rank $\tr P_G/2$. The signed mean in group $G$ is $\sum_{c\in G}\sigma_c m_c/W_G$. Aligning signs maximizes its magnitude and gives $\mu_G$. The resulting reduction $\sum_G W_G f(\mu_G)$ has exactly the loss in Eq.~\eqref{eq:groupgap}. The identity for mutual information follows by expanding the two conditional entropies. The corresponding physical generators are $\sum_{c\in G}\sigma_c P_cY/2$. They commute with $H_0$ and yield the grouped signed responses.
\end{proof}

The entropy identity holds at any fixed signs by expanding the conditional entropies. The maximum permits a grouping chosen for the alternative. A fixed coarse instrument may fall short. Learning the signs can use fine pilot records or separate calibration. The value of the drop alone cannot recover them.

\subsection{Exactly which channel quantizers can a gate use?}
\label{sec:quant}
Take a fair auxiliary input $S=\pm1$ independent of the observed pair $(C,B)$, and let the output be $Y'=(C,SB)$. No extra physical randomization or measurement is required. Conditionally on $C$, $SB$ is fair, whereas given $(C,S)$ it has entropy $H(B\mid C)$. Thus
\[
 I(S;Y')=\ln 2-H(B\mid C)=J.
\]
Write $\iota$ for sign reversal on the input pairs to a quantizer. Allow at most $L$ output pairs $(j,\pm1)$ and one erasure $\bot$. On this alphabet $\iota$ reverses the sign and fixes $\bot$.

\paragraph{Exact correspondence.}
A deterministic map $\mathsf T$ satisfying $\mathsf T\iota=\iota\mathsf T$ sends the two outcomes in each sector either both to $\bot$ or to $(j,\sigma_c b)$ for $b=\pm1$. Indeed, the image of $(c,+1)$ determines the other image. This is precisely the signed grouping in Corollary~\ref{cor:grouped}, with unused labels permitted. For such maps,
\begin{align}
 I(S;\mathsf T(Y'))&=\sum_G W_G f(M_G/W_G)=J_{\mathcal G,\sigma},\notag\\
 I_{0,L}&=\max_{\mathsf T\iota=\iota\mathsf T}I(S;\mathsf T(Y')) .
 \label{eq:quant}
\end{align}
Here $M_G=\sum_{c\in G}\sigma_c m_c$ and sums omit idle sectors. Randomized maps with the same covariance cannot increase the maximum. Draw one image independently for each $(c,+1)$ from its prescribed distribution and mirror it at $(c,-1)$. This expresses the kernel as a mixture of deterministic covariant maps. Revealing the independent mixing index can only increase information and gives the mean of their informations.

Why impose this symmetry? In Eq.~\eqref{eq:slope}, the coefficient paid by cell $(c,b)$ is $b u_c$. Equivalently, the readout contrast for a tied generator is
\[
 F^\sigma_{G+}-F^\sigma_{G-}=\sum_{c\in G}\sigma_cP_c X .
\]
Giving a speed to one sign fixes the opposite coefficient on its partner. The pulse acts coherently on a new copy, without conditioning on a measured value of $b$ on that copy. Conversely, given the map, the generator in Corollary~\ref{cor:grouped} implements each signed direction. The map specifies which coefficients are tied, leaving their numerical values to be chosen. It need not describe a physical loss of fine records.

\paragraph{Three labels alone do not impose this symmetry.}
Take two equal weights and $r=(0.35,0.80)$. One magnitude plus idle gives
\[
 \max\{f(0.575),f(0.80)/2\}=0.184032 .
\]
An ordinary three-symbol quantizer merges the positive posteriors and keeps the two negative ones separate. Its information is
\[
 \tfrac12 f(0.575)+\tfrac14[f(0.35)+f(0.80)]=0.195606.
\]
In fact this attains the unrestricted optimum. The four equiprobable posterior means are $\pm0.35,\pm0.80$. One can restrict to deterministic maps by the same mixture argument, and refine to three nonempty cells by data processing. Of six possible pair merges, two same-sign merges give the value above. The two opposite-sign merges of unequal magnitudes replace $0.575$ by $0.225$ in the first term. Cancelling equal magnitudes leaves at most $f(0.80)/2$. The better asymmetric map does not specify a one-speed generator.

Mutual-information quantization of a binary channel, ordered clustering and degradation have extensive classical treatments \cite{Kurkoski,Nielsen,TalVardy,Kartowsky,Jiao}. Equation~\eqref{eq:quant} identifies a particular constrained instance. The quantum ingredients are the rank reference for the two projective partitions and the operator forcing the sign pairing. At $a>0$ the normalization of Eq.~\eqref{eq:e} adds $\ln(1+a\|v\|_\infty)$ to the loss. At a finite gain target the unmeasured quadrature adds a different constraint, even when the grouping is held fixed (Sec.~\ref{sec:pooling}). Neither the GLR identity nor the use of interval dynamic programming requires quantum information processing.

\paragraph{Exact computation at positive tolerance.}
Only the highest level incurs the penalty. In an optimal partition with distinct levels, each lower positive level is its group mean by differentiation. For a final interval $S$ at the highest level the contribution including the penalty is
\[
 W_Sg_{\mu_S}(t)-\ln(1+at).
\]
Its interior optimum requires $W_S\mu_S>a$ and is the unique root of
\[
 (1+at)W_S(\mu_S-t)=a(1-t^2)
\]
in $(0,\mu_S)$ by the monotonicity used in Eq.~\eqref{eq:root}. Thus one can try each final interval and retain preceding groups with means at most its root. For a prefix of length $j$ let $B_{\ell j}$ be the best unpenalized contribution with at most $\ell$ positive groups and an optional idle prefix. Initialize $B_{0j}=B_{\ell 0}=0$. A zero-level prefix is wholly idle. Each further step appends a positive contiguous block, skipping blocks of zero mean that can be absorbed into the idle prefix. Use
\[
 B_{\ell j}=\max_{0\le i<j}
 \{B_{\ell-1,i}+W_{i+1:j}f(\mu_{i+1:j})\},
\]
where $i+1:j$ denotes a consecutive interval. For each $S$ scan the preceding group's start, applying the root constraint only to that group since all earlier means are smaller or equal. Use $B_{L-2,i}$ on the prefix before it, or leave the whole prefix idle if there is no preceding group. For $L=1$ only the latter case applies. Prefix sums give $O(LK^2)$ arithmetic operations after sorting.

\paragraph{A prescribed alphabet.}
If magnitudes must belong to a fixed finite set $\mathcal B\subset[0,1]$ containing $0,1$, a pulse need not use the largest speed. Its rate optimized over this alphabet is
\begin{equation}
 \max_{t\ge0}\left\{
 \sum_c w_c\max_{\substack{d\in\mathcal B\\td<1}}g_{x_c}(td)
 -\ln(1+at)\right\}.
 \label{eq:alphabet}
\end{equation}
Indeed, for a fixed nonzero pulse the proof of Eq.~\eqref{eq:dirrate} extends to $t<1/\|u\|_\infty$. The multiplier can exceed one when the largest available speed is unused, but every selected product $td$ must stay below one. There are finitely many pulses, so one may optimize first over each magnitude. At $a=0$ the alphabet is lossless exactly when some $t>0$ has $x_c/t\in\mathcal B$ for all $c$. At $a>0$ the criterion is $\min(1,x_c/t_*)\in\mathcal B$ for all $c$. An optimal pulse then uses unit speed since reducing $t$ to $\max_c t|u_c|$ at fixed products would otherwise strictly improve the unrestricted objective.

\subsection{Evidence at a required operating slope}
The certified threshold $a$ controls errors under every law. Separately, at a target $p$ we may want a return with normalized slope at least $s$. Only $a$ defines errors at other states. Certifying a slope greater than $s$ uniformly would require changing the failure event. Write $\Psi_a(s)$ for the pointwise exponent in Lemma~\ref{lem:compact} with all normalized directions allowed. Define
\[
 s_*=\sum_c w_c x_c\min(1,x_c/t_*).
\]

\begin{theorem}[Evidence and slope]\label{th:frontier}
On $[0,A]$, $\Psi_a$ is continuous, equals $\J_a$ up to $s_*$, and decreases strictly on $[s_*,A]$ if $s_*<A$. With $P=\sum_{c:x_c>0} w_c$,
\begin{equation}
 \Psi_a(A)=\max_{0\le t<1}
 \{P g_{A/P}(t)-\ln(1+at)\}.
 \label{eq:fastest}
\end{equation}
In particular the fastest direction attaining the full rate has slope $Q/\max_c x_c$ at zero tolerance.
\end{theorem}

\begin{proof}
Add $\sum_c w_c x_cv_c\ge s\|v\|_\infty$ to Eq.~\eqref{eq:speedloss} with $L=K$. Equivalently allow $v_c\le t$ and impose $\sum_cw_cx_cv_c\ge st$, charging $\ln(1+at)$. Reducing $t$ to $\max v_c$ can only help. Set $\kappa=t/(1+at)$, $y_c=v_c/(1+at)$ and $p^+_{cb}=w_c(1+bx_c)/2$. Then $\Psi_a(s)$ is the concave maximization
\begin{align}
 &\max_{y,\kappa}\ \sum_{cb}p^+_{cb}\ln(1-a\kappa+by_c),\nonumber\\
 &0\le y_c\le \kappa\le (1+a)^{-1},\qquad
   \sum_cw_cx_c y_c\ge s\kappa .\label{eq:frontier}
\end{align}
Use $\ln 0=-\infty$. A positive optimum has $\kappa>0$ and may be taken with $\kappa=\max y_c$.

By the unique optimal entries in Theorem~\ref{th:speeds}, the largest full-rate slope is $s_*$. Take $s_*\le s_1<s_2\le A$. An optimizer for $s_2$ has value strictly below $\J_a$. Mixing it with a sufficiently small positive fraction of the unconstrained optimum stays feasible at $s_1$ and strictly increases the value by concavity. Upper semicontinuity follows from compactness and upper semicontinuity of the objective. Mixing any optimum at $s<A$ with an arbitrarily small fraction of a positive, finite-valued point at slope $A$ gives right continuity. Monotonicity gives the remaining one-sided limits. At $s=A$ all sectors with $x_c>0$ must run at unit speed. The others contribute most at rest, giving Eq.~\eqref{eq:fastest}.
\end{proof}

\paragraph{Computing the frontier.}
At fixed $\kappa$ in Eq.~\eqref{eq:frontier} with $0<t<1$, the optimal products are
\[
 v_c=\min\left(t,\frac{2(1+\eta)x_c}
 {1+\sqrt{1+4\eta(1+\eta)x_c^2}}\right).
\]
Indeed, for $\eta\ge0$ these maximize $g_{x_c}(v)+\eta x_cv$ on $[0,t]$ by differentiation. Start at $\eta=0$. If the slope constraint fails, increase $\eta$ until $\sum_c w_cx_cv_c=st$. The sum increases continuously to $At$ as all responsive sectors reach the cap. The maximized value is concave in $\kappa$ because the joint objective is concave and the constraints are linear.

\paragraph{Selection from the record.}
The pointwise bound also admits a data-driven implementation. Put $\delta_N=N^{-1/4}$. If $\widehat A>s+2\delta_N$, maximize the empirical directional rate subject to $M_{\widehat p}(u)\ge s+\delta_N$. At fixed $p$ with $s<A$, the estimated slopes converge uniformly over directions with error $o_p(\delta_N)$. Continuity of $\Psi_a$ and consistency of the directional rates give power tending to one for $0<h<\Psi_a(s)$. If $\widehat A\le s+2\delta_N$, use the estimated sign on $|\widehat m_c|>\delta_N$ and zero elsewhere, abstaining for an all-zero vector. At fixed $s=A$ this recovers the direction in Eq.~\eqref{eq:fastest} with probability tending to one. In either branch require $D_a(\widehat p,u)\ge h$ before returning. The same type bound holds. No uniform support recovery is assumed for signals approaching zero with $N$.

\section{Certifying an energy decrease}\label{sec:finite}
A sign of the derivative at zero does not by itself prescribe a nonzero step. With one sector, $r>0$ and $z=\sqrt{1-r^2}$, any fixed angle in $(0,\pi]$ increases the cost for sufficiently small $r$. We first quantify what a strictly positive slope threshold buys. We then optimize a certificate for energy directly.

\begin{proposition}[A sharp finite step from a slope certificate]
\label{prop:finite-sharp}
For every $u\in[-1,1]^K$ and $0\le\theta<\pi/2$, put $M=u\cdot m$. Then
\begin{equation}
 \frac{L_u(0)-L_u(\theta)}{\lambda}
 \ge 1-\sec\theta+M\tan\theta.
 \label{eq:cone-bound}
\end{equation}
If $M>a>0$, the angle $\theta=\arcsin a$ gives a decrease strictly greater than $\lambda(1-\sqrt{1-a^2})$. This constant is sharp given only the slope threshold, even if one could optimize the angle for each state.
\end{proposition}
\begin{proof}
The $H_0$ term is invariant. In sector $c$, let $d=|u_c|$ and $X'=\sgn(u_c)X$ with either sign at zero. The contribution to the normalized decrease minus $M\tan\theta$ is the expectation of the restriction of
\[
 [\sin(d\theta)-d\tan\theta]X'-(1-\cos(d\theta))Z .
\]
Anticommutation makes the operator norm the Euclidean norm of the two coefficients. Both $d\tan\theta-\sin(d\theta)$ and $1-\cos(d\theta)$ are nonnegative and nondecreasing for $0\le d\le1$. At $d=1$ the norm is $\sec\theta-1$, proving Eq.~\eqref{eq:cone-bound}. For sharpness take a single sector with unit speed, $r>a$ and $z=\sqrt{1-r^2}$. Its largest possible normalized gain is $1-z$, which tends to the asserted value as $r\downarrow a$.
\end{proof}

\subsection{What a single readout guarantees}
Measure only the projectors $F_{cb}$. Write $\phi_c$ for the signed angle in sector $c$ and use
$U(\phi)=\exp(i\sum_c\phi_c P_cY/2)$.
Angles in $[-\pi/2,\pi/2]$ suffice below and are executable in a common time $\pi/2$ using graded speeds. Let $G_\phi(p)$ denote the smallest energy decrease in units of $\lambda$ among states having the given law $p$. Set
\[
 h(x)=1-\sqrt{1-x^2},\quad
 H_c(p)=\sqrt{w_c^2-m_c^2}.
\]
Here $H_c(p)=2\sqrt{p_{c+}p_{c-}}$ is a scalar.

\begin{theorem}[Robust energy and entropy loss]\label{th:robust}
For the balanced model,
\begin{align}
 G_\phi(p)&=\sum_c[m_c\sin\phi_c-H_c(p)(1-\cos\phi_c)],\label{eq:gphi}\\
 F(p)&=\max_{\phi}G_\phi(p)=\sum_c w_ch(r_c)\notag\\
 &=1-\sum_{cb}\sqrt{p_{cb}p_{c,-b}}.\label{eq:F}
\end{align}
An optimizer is $\phi_c=\arcsin r_c$. Moreover
\begin{equation}
 (\ln2)F(p)\le J(p)\le F(p).
 \label{eq:sandwich}
\end{equation}
For a candidate signed vector $v\in[-1,1]^K$ let $D_v=\sum_c w_c\dd(r_c\|v_c)$. Then
\begin{equation}
 0\le F(p)-G_{\arcsin v}(p)\le 2(1-e^{-D_v}).
 \label{eq:regret}
\end{equation}
\end{theorem}
\begin{proof}
Put $z_c=\tr(\rho P_cZ)$. The actual normalized gain is the expression in Eq.~\eqref{eq:gphi} with $z_c$ in place of $H_c(p)$. Anticommutation gives $z_c^2+m_c^2\le w_c^2$. All upper bounds on $z_c$ hold with equality simultaneously for the state
\[
 \rho_{\rm w}=\sum_{c:w_c>0}\frac{w_c}{V_c}P_c
 \bigl(\id+r_c X+\sqrt{1-r_c^2}\,Z\bigr).
\]
Each summand is positive by the Pauli relations and has trace $w_c$. This state gives the required probabilities and minimizes the gain for every $\phi$. Maximizing each sinusoid gives Eq.~\eqref{eq:F}. The result remains true for arbitrary sector angles.

For $0<x<1$, $f'(x)/h'(x)=\operatorname{arsinh}(y)/y$ with $y=x/\sqrt{1-x^2}$. This ratio decreases by strict concavity of $\operatorname{arsinh}$ on the positive half-line. As $f(0)=h(0)=0$, their ratio is a weighted average of the derivative ratio and decreases from one to $\ln2$. This proves Eq.~\eqref{eq:sandwich} with sharp constants.

For binary laws of means $r_c,v_c$ let $B_c$ be their Bhattacharyya coefficient. It equals the cosine of half the difference between their arcsines. The gain lost in sector $c$ is $2w_c(1-B_c^2)$. Jensen's inequality applied to the log of the square root likelihood ratio gives $B_c^2\ge\exp[-\dd(r_c\|v_c)]$. A second application to the weighted exponential proves Eq.~\eqref{eq:regret}, including endpoints by limits.
\end{proof}

Thus $F$ is the squared Hellinger distance to the sign-reversed distribution, in the convention $1-\sum_i\sqrt{p_iq_i}$. At zero tolerance take the optimal unsigned vector in Eq.~\eqref{eq:speedloss} and restore the signs of $r_c$. The same number of nonzero angle magnitudes then achieves a guaranteed gain within $2(1-e^{-(J-I_{0,L})})$ of $F$. This converts an OE loss in nats into a bound on energy in units of $\lambda$. This population bound does not rank mean gains with abstention. The angle map acts on the population optimum. It would be unsafe to substitute noisy frequencies and apply the resulting gate without validation.

\subsection{A test that returns a finite pulse}
For a requested decrease $\lambda d$ define
\begin{equation}
 \mathcal R_d(p)=\inf_{q:F(q)\le d}\KL(p\|q).
 \label{eq:energy-rate}
\end{equation}
The existence test certifies $F>d$. A named test must return angles and has risk $\sup_q\Pr_q\{\text{return }\phi,\ G_\phi(q)\le d\}$, with the event understood for the random output. For the fixed readout this risk also equals the worst probability of applying a pulse whose actual gain is at most $d$ over all underlying states. Indeed $\rho_{\rm w}$ realizes all failures simultaneously for a given law. Power is required at a specified law with $F(p)>d$.

\begin{theorem}[A common projection for detection and action]\label{th:finite}
For an interior $p$ and $0<d<F(p)$, both optimal exponents equal $\mathcal R_d(p)$. Write $q^*$ for the unique minimizer in Eq.~\eqref{eq:energy-rate}, $y_c=r_c(q^*)$ and $b_c^*=\sqrt{1-y_c^2}$. The angles $\phi_c^*=\arcsin y_c$ satisfy
\begin{equation}
 \inf_{q:G_{\phi^*}(q)\le d}\KL(p\|q)=\mathcal R_d(p).
 \label{eq:energy-half}
\end{equation}
They can be computed from a single parameter $0<\delta<1$. Define
\begin{align}
 y_c&=\frac{r_c(1-\delta^2)}
 {1+\delta\sqrt{1-(1-\delta^2)r_c^2}},\label{eq:shrink}\\
 C&=\sum_c\frac{w_c}{1-\delta b_c^*},\qquad
 w_c^*=\frac{w_c}{C(1-\delta b_c^*)}.\label{eq:wstar}
\end{align}
Choose the unique $\delta$ with $\sum_c w_c^*h(y_c)=d$ and put $q^*_{cb}=w_c^*(1+by_c)/2$. At $d=0$ both optimal exponents equal $J$, as suprema. No fixed nontrivial pulse achieves this exponent at an interior active law.
\end{theorem}
\begin{proof}
The existence converse follows from the change of measure in Theorem~\ref{th:rate}. Since $G_\phi\le F$, it also bounds every named test. The function $F$ is convex because each $H_c$ is concave. Compactness, a feasible fair law and strict convexity of $\KL(p\|\cdot)$ give a unique, strictly positive projection. The constraint is active since $F(p)>d$.

For $\delta$ from zero to one the left side of the scalar equation varies continuously from $F(p)$ to zero, with the latter value interpreted by a limit. Indeed all $y_c$ tend to zero. At any root the identities
\[
 y_c=r_c(1-\delta b_c^*),\qquad
 C^{-1}=1-\delta(1-d)
\]
follow by substitution and normalization. Hence
\begin{align}
 V(c,b)&=\frac{p_{cb}}{q^*_{cb}}
   =1+C\delta\,[T(c,b)-d],\notag\\
 T(c,b)&=1-\frac{1-by_c}{b_c^*}.\label{eq:V}
\end{align}
For any trial law $q$,
\begin{equation}
 \EE_q T\le G_{\phi^*}(q)\le F(q),
 \label{eq:tangent}
\end{equation}
with equality at $q^*$. To see the first inequality, take the tangent of the convex, homogeneous expression in Eq.~\eqref{eq:gphi} at $q^*$. The partial derivative of $H_c$ is $(1-by_c)/b_c^*$, so the tangent coefficients are $by_c-(1-b_c^*)(1-by_c)/b_c^*=T(c,b)$. Homogeneity removes the intercept. The same coefficients give the tangent of $F$.

Consequently $V$ is positive with expectation at most one whenever $G_{\phi^*}(q)\le d$. The log-sum bound is tight at $q^*$ and proves both optimality and Eq.~\eqref{eq:energy-half}. Every scalar root gives this same unique projection, and any $r_c\ne0$ then determines $\delta$ uniquely. In particular bisection by sign suffices.

To implement the result, use $\lceil\sqrt N\rceil$ pilot outcomes and add one count per cell. Abstain if the fitted $F$ is at most $d$. Otherwise compute the angles and $V$ from this fitted law, freeze them, and require the product on the remaining records to exceed $e^{N\gamma}$. Conditional on the pilot, Eq.~\eqref{eq:tangent} and Markov's inequality bound the wrong-return probability by $e^{-N\gamma}$. The unique root is continuous locally in the interior active law by compactness and the strict endpoint inequalities. The fitted log factors therefore converge to bounded values and the validation log product per original shot tends in probability to $\mathcal R_d(p)$. Every $0<\gamma<\mathcal R_d(p)$ gives power tending to one. Use the same declaration for existence.

At $d=0$ the null is conditional fairness. Compactness gives $\lim_{d\downarrow0}\mathcal R_d(p)=J(p)$, and any test for a small positive $d$ also certifies strict improvement. For any fixed nontrivial angles modulo $2\pi$, the fair law with weights $w$ has $G_\phi<0$. Mixing it slightly towards $p$ preserves failure and strictly lowers the divergence. This proves the last assertion.
\end{proof}

The factor $V$ uses the readout alone. Its validity depends on the Pauli model and the allowed angles. A different measurement that reveals the missing $Z$ quadrature changes the experiment. In particular, the commuting-state converse for slopes does not give optimality for finite energy over arbitrary collective measurements.

\subsection{A common angle cap and a finite number of magnitudes}
\label{sec:groupenergy}

Keep the fine readout and fix $0<\tau\le\pi/2$ and $1\le L\le K$. A pulse may idle any sector and use at most $L$ distinct nonzero absolute angles, each at most $\tau$. Equivalently, choose a signed partition $\varpi=(\mathcal G,\sigma)$ as in Corollary~\ref{cor:grouped} and set $\phi_c=\sigma_c\theta_G$ in each active group, with $|\theta_G|\le\tau$. Even for fixed $\varpi$, each group can reverse its common angle or set it to zero.

In the parallel unit-speed model this is equivalent to a common time budget $\tau$ and at most $L$ distinct nonzero absolute speeds, by taking $u_c=\phi_c/\tau$. This is a limit on the number of values per pulse. It allows those values to be chosen, in contrast to Eq.~\eqref{eq:alphabet}.

Let $E_{d,L}^\tau(p)$ denote the optimal pointwise exponent for returning such a pulse under the preceding risk and power requirements. Set it to zero if no allowed pulse has $G_\phi(p)>d$. For a trial law $q$ write
\begin{align*}
 M_G&=\sum_{c\in G}\sigma_c m_c(q),\qquad B_G=\sum_{c\in G}H_c(q),\\
 F_{\varpi,\tau}(q)&=\sum_G\max_{|\theta|\le\tau}
 \{M_G\sin\theta-B_G(1-\cos\theta)\},\\
 R_{\varpi,\tau}(p,d)&=\min_{q:F_{\varpi,\tau}(q)\le d}\KL(p\|q).
\end{align*}
The sum runs over active groups. By Eq.~\eqref{eq:gphi}, $F_{\varpi,\tau}$ is the best guaranteed gain for this partition. For $B_G>0$ the unique optimal $\theta_G$ is $\arctan(M_G/B_G)$ clipped to $[-\tau,\tau]$. For $B_G=0$ take $\sgn(M_G)\tau$, choosing zero at a tie.

\begin{theorem}[Naming a pulse with tied angles]\label{th:groupenergy}
For a law $p$ of full support and $d>0$,
\begin{equation}
 E_{d,L}^\tau(p)=\max_\varpi R_{\varpi,\tau}(p,d).
 \label{eq:groupenergy}
\end{equation}
For a prescribed $\varpi$ the exponent is $R_{\varpi,\tau}(p,d)$. If $F_{\varpi,\tau}(p)>d$, let $q^*$ minimize the divergence defining $R_{\varpi,\tau}(p,d)$ and let $\phi^*$ maximize the gain for $\varpi$ at $q^*$. Then
\begin{equation}
 \min_{q:G_{\phi^*}(q)\le d}\KL(p\|q)=R_{\varpi,\tau}(p,d).
 \label{eq:groupcontact}
\end{equation}
\end{theorem}
\begin{proof}
Assign each returned pulse to one representing partition, breaking ties deterministically. Since there are finitely many, one partition has return probability bounded away from zero under $p$ along a subsequence whenever power has positive lower limit. Every such return is wrong under every $q$ with $F_{\varpi,\tau}(q)\le d$. Changing measure as in Theorem~\ref{th:rate} gives the upper bound, even for data-dependent angles.

For fixed $\varpi$, $F_{\varpi,\tau}$ is a maximum of convex, positively homogeneous gains on nonnegative masses. It is continuous by compactness of the angle set and joint continuity of the gain. A positive fair law is strictly feasible. The divergence is strictly convex and tends to infinity at the boundary, giving a unique positive minimizer $q^*$. If $F_{\varpi,\tau}(p)>d$, moving towards $p$ rules out slack, so $F_{\varpi,\tau}(q^*)=d$. All $B_G$ are then positive. By uniqueness of the maximizing angles,
\[
 T=\nabla F_{\varpi,\tau}(q^*)=\nabla G_{\phi^*}(q^*).
\]
Indeed, the change in the envelope is bounded between the changes in gain at the old and new maximizers, which converge to one another by compactness and uniqueness. This also covers angles exactly at the cap. Homogeneity and convexity give $\EE_{q^*}T=d$ and $\EE_qT\le G_{\phi^*}(q)$ on the entire simplex.

The multiplier conditions for the constrained minimum, normalized by taking expectation under $q^*$, give the cellwise identity
\begin{equation}
 V=p/q^*=1+\eta(T-d),\qquad \eta>0 .
 \label{eq:groupfactor}
\end{equation}
A zero multiplier would give $q^*=p$. Thus $\EE_q V\le1$ whenever $G_{\phi^*}(q)\le d$. The log-sum bound gives Eq.~\eqref{eq:groupcontact}, with equality at $q^*$. In particular $G_{\phi^*}(p)>d$, since otherwise the left side would vanish. At a specified alternative one may therefore fix the best partition, pulse and factor before sampling.

Alternatively, fit $p$ on the smoothed pilot of Theorem~\ref{th:finite}, maximize Eq.~\eqref{eq:groupenergy} at the fit, and abstain if the maximum is zero. Freeze the fitted pulse and factor and require the validation product to exceed $e^{N\gamma}$. Conditional on the pilot the risk is at most $e^{-N\gamma}$ for every true law, including boundary laws. For each partition the projection varies continuously with the interior input law. Indeed, near $p$ comparison with the fair law keeps the minimizers away from the boundary, and every subsequential limit minimizes at $p$. Thus the fitted log factors are locally bounded, and their expectations under $p$ converge in probability to the optimal rate, regardless of ties among the finitely many partitions. The conditional law of large numbers gives power tending to one for every fixed $0<\gamma<E_{d,L}^\tau(p)$.
\end{proof}

\begin{corollary}[Strict improvement and the OE limit]\label{cor:smallgain}
For $p$ of full support with $A>0$,
\begin{equation}
 E_{0,L}^\tau(p)=\lim_{d\downarrow0}E_{d,L}^\tau(p)
 =I_{0,L}=\max_\varpi J_{\mathcal G,\sigma}.
 \label{eq:smallgain}
\end{equation}
Restricting the pulses to one fixed $\varpi$ gives $J_{\mathcal G,\sigma}$ for both the zero-target exponent and the limit. No fixed nonzero pulse attains the positive optimal exponent for strict improvement.
\end{corollary}
\begin{proof}
Since both signs of arbitrarily small angles are allowed, $F_{\varpi,\tau}(q)=0$ exactly when all active $M_G$ vanish. Projecting onto this null equalizes the two grouped sign masses in each active group, retaining group weights, conditional laws within each grouped outcome and all idle masses. The chain rule for divergence gives $R_{\varpi,\tau}(p,0)=J_{\mathcal G,\sigma}$. The finite-partition converse still applies. As $d\downarrow0$ the feasible sets decrease to this null, so compactness and lower semicontinuity give convergence of the minima. A positive-target test also certifies strict improvement. Maximizing over the finite list and using Corollary~\ref{cor:grouped} proves Eq.~\eqref{eq:smallgain}.

The pilot construction also works for any deterministic $d_N>0$ tending to zero and every fixed $0<\gamma<E_{0,L}^\tau(p)$. For each partition, any limit of the fitted projections is feasible at zero. Comparison with the positive zero-target projection of $p$ forces convergence to that projection by uniqueness. Hence the same argument for the log factors applies. A fixed nonzero pulse allowed by $\varpi$ has strictly negative gain at its zero-target projection since every $M_G=0$ and every $B_G>0$. If successful at $p$, it still fails after a slight move from the projection towards $p$, strictly lowering the divergence.
\end{proof}

For a quantitative bound put $a_d=\sqrt{2d-d^2}$ for $0<d<h(A)$. For $p$ of full support and $\arcsin a_d\le\tau$,
\begin{equation}
 I_{a_d,L}\le E_{d,L}^\tau(p)\le I_{d,L}\le I_{0,L}.
 \label{eq:energybracket}
\end{equation}
Proposition~\ref{prop:finite-sharp} converts a successful slope into a pulse of duration $\arcsin a_d$. Conversely, a successful pulse gives a slope exceeding $d$ with $u=\sin\phi/\|\sin\phi\|_\infty$ by Eq.~\eqref{eq:gphi}. Both conversions preserve the level budget and can only reduce the wrong-return event. At any positive exponent a zero pulse has vanishing return probability under $p$ and may be discarded.

When each sector can choose its own angle, let $\alpha_\tau(x)$ be $\arcsin x$ clipped to $[-\tau,\tau]$. With $s=\sin\tau$ and $k=1-\cos\tau$, singleton groups give
\begin{align}
 F_\tau(q)&=\sum_c w_c(q)h_\tau(r_c(q)),\notag\\
 h_\tau(x)&=\begin{cases}
 h(x), & |x|\le s,\\
 s|x|-k\sqrt{1-x^2}, & |x|>s,
 \end{cases}\label{eq:capgain}\\
 \mathcal R_d^\tau(p)&=\min_{q:F_\tau(q)\le d}\KL(p\|q).
 \label{eq:caprate}
\end{align}
For $p$ of full support and $d>0$, $E_{d,K}^\tau=\mathcal R_d^\tau$ by Theorem~\ref{th:groupenergy}. This singleton equality avoids a possible distinction between certifying existence and naming a partition. With a choice of tied families the two exponents can differ strictly (Proposition~\ref{prop:existencegap}). The same singleton rate holds for certifying $F_\tau>d$ by the common-null converse. Both the clipped angles and the factor in Eq.~\eqref{eq:groupfactor} use the projection computed with this cap.

\begin{corollary}[Counting the required angles]\label{cor:countangles}
For $p$ of full support and $0<d<F_\tau(p)$ let $q_\tau$ minimize Eq.~\eqref{eq:caprate} and put $\beta_c=|\alpha_\tau(r_c(q_\tau))|$. Then
\begin{equation}
 E_{d,L}^\tau(p)=\mathcal R_d^\tau(p)
 \quad\Longleftrightarrow\quad
 L\ge\#\{\beta_c:\beta_c>0\}.
 \label{eq:countangles}
\end{equation}
At $\tau=\pi/2$ the count is $\#\{|r_c(p)|:|r_c(p)|>0\}$.
\end{corollary}
\begin{proof}
With enough levels the unique maximizing pulse at $q_\tau$ is available, so Eq.~\eqref{eq:groupcontact} for singletons suffices. Otherwise every allowed pulse gives strictly less than $d$ there by full support and uniqueness. The maximum over the compact allowed set remains below $d$ after a small move towards $p$, which strictly lowers the divergence. This gives a common failing law and a strict exponent loss. For $\tau=\pi/2$, Eq.~\eqref{eq:shrink} preserves zero and is strictly increasing in magnitude at fixed $\delta$.
\end{proof}

\subsection{Tying angles versus discarding outcomes}
\label{sec:pooling}
Fix a signed partition $\varpi$ in advance. The gate imposes one angle per group in both experiments below. In one experiment the statistician sees every fine label. In the other only the group and the signed result $\sigma_c b$ survive, with a single outcome for idle sectors. Write $\bar q$ for the latter law. Its active cells have masses $(W_G\pm M_G)/2$. For a pooled observation the largest compatible missing quadrature is
\begin{align}
 \bar B_G&=\sqrt{W_G^2-M_G^2}\ \ge\ B_G,\notag\\
 \bar F_\tau(\bar q)&=\sum_G W_G h_\tau(M_G/W_G).
 \label{eq:pooled}
\end{align}
For $W_G=0$ the entire perspective term is defined to be zero by continuity. With no idle sectors omit the idle outcome. Concavity of $\sqrt{1-x^2}$ gives the inequality, with equality at constant signed means within the group. Such a split is always possible. The state in Theorem~\ref{th:robust} then realizes the bound for every pulse simultaneously. Thus the optimal pooled exponent is
\[
 \bar R_\tau(\bar p,d)=
 \min_{\bar q:\bar F_\tau(\bar q)\le d}\KL(\bar p\|\bar q)
\]
by the proof of Theorem~\ref{th:groupenergy}, with idle mass contributing zero gain.

\begin{theorem}[When fine labels help a tied pulse]\label{th:pool}
Let $p$ be interior and $0<d<F_{\varpi,\tau}(p)$. Then $R_{\varpi,\tau}(p,d)\ge\bar R_\tau(\bar p,d)$, strictly if and only if some active group satisfies
\begin{equation}
 M_G(p)\ne0,\qquad
 \#\{\sigma_c r_c(p):c\in G\}>1 .
 \label{eq:strictpool}
\end{equation}
At $d=0$ both exponents equal $J_{\mathcal G,\sigma}$.
\end{theorem}
\begin{proof}
On the fine simplex the pooled failure set $\{\bar F_\tau(\bar q)\le d\}$ contains $\{F_{\varpi,\tau}(q)\le d\}$. Its unique divergence minimizer $\tilde q$ is the pooled projection lifted with the conditional distributions of $p$ in each output cell, by the KL chain rule. Strictness is equivalent to exclusion of $\tilde q$ from the smaller set, by compactness and uniqueness. If $\bar F_\tau(\bar p)\le d$, strictness follows immediately. In this case some group must satisfy Eq.~\eqref{eq:strictpool}, since otherwise both gains agree at $p$.

Suppose the pooled constraint is active with positive multiplier. In each group the lift multiplies the two signed masses at every constituent sector by common positive constants $k_{G,+}$ and $k_{G,-}$, respectively. This multiplies all signed odds in the group by the same factor, preserving heterogeneity in either direction. Also $M_G(\tilde q)=0$ if and only if $M_G(p)=0$. For the forward implication, the two partial derivatives of $W_G h_\tau(M_G/W_G)$ at zero mean vanish. Equation~\eqref{eq:groupfactor} then gives equal rescalings. For the reverse implication, replacing a nonzero projected bias by zero at fixed group mass when the original bias is zero strictly improves the divergence and preserves feasibility.

At a nonzero projected group mean the pooled maximizing angle is nonzero. Decreasing $\bar B_G$ to $B_G$ therefore strictly improves the value at that very angle if and only if the signed biases differ. A group with zero mean contributes zero under either readout. Since $\bar F_\tau(\overline{\tilde q})=d$, this proves the criterion. The zero-target statement follows from the common equal-sign null in Corollary~\ref{cor:smallgain}.
\end{proof}

The criterion in Eq.~\eqref{eq:strictpool} uses exactly the groups with a nonzero response and a positive within-group information loss in Eq.~\eqref{eq:group-info}, applied to the chosen signs. The entropy identity there holds for arbitrary signs by the same conditional entropy expansion. For a fixed partition, pooling preserves the optimal strict-improvement exponent when angles may be reselected and made arbitrarily small. Fine labels can help even at zero target for a prescribed nonzero pulse (Sec.~\ref{sec:small}). At a positive target they can reduce the worst compatible cost of rotation. A fine-label likelihood calculation makes full use of it. No scalar entropy estimate is required.

\begin{proposition}[From lost OE to a gain interval]\label{prop:groupcurvature}
Fix the angles and signed partition in the two experiments above. Let $\rho_G=\max_{c\in G}|r_c|$. Write $\bar G_\theta$ for the pooled guarantee and put
\[
 \mathcal I_G=\sum_{c\in G}w_cf(\sigma_c r_c)
                 - W_G f(M_G/W_G).
\]
For an interior law, with $k_G=1-\cos\theta_G$,
\begin{align}
 \sum_G k_G\mathcal I_G
 &\le G_\phi(p)-\bar G_\theta(\bar p)\notag\\
 &\le\sum_G\frac{k_G\mathcal I_G}{\sqrt{1-\rho_G^2}} .
 \label{eq:curvature}
\end{align}
Here $\mathcal I_G$ is the active group's contribution to Eq.~\eqref{eq:group-info}. The constants $1$ and $1/\sqrt{1-\rho_G^2}$ are optimal as uniform curvature bounds on a nontrivial interval $[-\rho_G,\rho_G]$.
\end{proposition}
\begin{proof}
The difference equals $\sum_G k_G(\bar B_G-B_G)$. Each parenthesis is the same weighted Jensen gap as $\mathcal I_G$ with $h$ in place of $f$. On the stated interval
\[
 \frac{h''(x)}{f''(x)}=(1-x^2)^{-1/2}.
\]
Apply Jensen to the convex functions $h-f$ and $f/\sqrt{1-\rho_G^2}-h$. Two equally weighted biases approaching each other near zero or near the endpoint yield the respective limiting ratios by Taylor expansion.
\end{proof}

Thus a measured loss of OE gives an energy interval for the \emph{change in the guarantee}, in units of $\lambda$. An idle sector can lose OE without contributing to this interval. For a fixed physical state and a fixed pulse the actual energy is identical under the two descriptions. Only the compatible set of states changes. Equation~\eqref{eq:curvature} is a population statement and does not itself account for shot noise.

\paragraph{Comparison with a quadratic interval.}
Use $\Delta_G(g)=\sum_{c\in G}w_cg(\sigma_c r_c)-W_G g(M_G/W_G)$. With $V_G=\Delta_G(x^2/2)$ and $b_G=\sqrt{1-\rho_G^2}$, $1\le f''\le b_G^{-2}$ implies
\begin{equation}
 V_G\le \mathcal I_G\le\Delta_G(h)
 \le\frac{\mathcal I_G}{b_G}\le\frac{V_G}{b_G^3}.
 \label{eq:quadraticgap}
\end{equation}
The middle pair of inequalities is Proposition~\ref{prop:groupcurvature}. Multiplication by $k_G$ shows that the OE interval lies inside the quadratic curvature interval at the same bias bound. This comparison is limited to these curvature bounds. Section~\ref{sec:summary} treats a stronger use of moment information. Neither $J$ nor the loss alone determines the exact guarantee or error exponent. If the signed counts are available one can estimate the full gain function directly.

\paragraph{Even the pulse can be fixed.}
Use one active group covering all sectors and fix $\phi_c=\sigma_c\tau$, $\tau=\arcsin a$, $0<a<1$ and $d=h(a)$. Write $M=\sum_c\sigma_c m_c$. The pooled gain is $aM-d\sqrt{1-M^2}$. It exceeds $d$ precisely when $M>a$, by monotonicity for $M\ge0$ and equality at $a$. If $M(p)>a$, the pooled exponent is $\dd(M(p)\|a)$. The fixed-pulse fine exponent is
\begin{equation}
 R^{\rm fix}_\sigma(p,a)=
 \min_{q:G_{\sigma\tau}(q)\le h(a)}\KL(p\|q).
 \label{eq:fixed}
\end{equation}
The convex gain supplies the tangent factor in Eq.~\eqref{eq:groupfactor}, with a fair law strictly feasible. For full-support $p$ with $M(p)>a$, lifting the pooled projection at $M=a$ as above proves strict improvement exactly for nonconstant $\sigma_c r_c(p)$.

For equal weights and $\sigma=(1,1)$, compare $(0.6,0.6)$ with $(0.4,0.8)$. Both have the same pooled distribution and the same optimal one-speed OE drop $f(0.6)=0.192745$. At $a=0.30$, the pooled exponent is $0.054188$ for both. Keeping fine labels gives $0.054188$ and $0.056457$ for the identical prescribed pulse. Both laws permit the same physical control. The two certificates differ only in the information they retain about the missing quadrature.

Figure~\ref{fig:fixed} keeps the pooled law fixed and varies the spread. At $\epsilon=0.20$, the within-group OE loss is $0.032429$ nats. Equation~\eqref{eq:curvature} bounds the additional guaranteed gain between $0.001494$ and $0.002489$, bracketing the value $0.001923$. The corresponding quadratic curvature interval in Eq.~\eqref{eq:quadraticgap} is $[0.000921,0.004265]$ at the same $\rho_G=0.8$. The exponent increases by $0.002268$ nats per shot. The two differences measure distinct consequences of retaining the same labels.

\par\medskip\noindent\begin{minipage}{\linewidth}\captionsetup{type=figure}
\centering
\begin{tikzpicture}
\begin{axis}[paperplot,width=.92\linewidth,height=4.65cm,legend pos=north west,xmin=0,xmax=.35,xtick={0,.1,.2,.3,.35},ymin=0,ylabel={$10^3$ gain difference}]
\addplot+[ocean,solid,mark=none,thick] coordinates {(0,0) (0.01,0.004498794962) (0.02,0.01800323129) (0.03,0.04053754044) (0.04,0.07214236696) (0.05,0.1128751627) (0.06,0.1628107515) (0.07,0.2220420761) (0.08,0.2906811474) (0.09,0.3688602161) (0.1,0.4567331986) (0.11,0.5544773935) (0.12,0.6622955355) (0.13,0.7804182461) (0.14,0.9091069551) (0.15,1.048657387) (0.16,1.19940373) (0.17,1.361723645) (0.18,1.536044303) (0.19,1.722849715) (0.2,1.922689684) (0.21,2.136190836) (0.22,2.364070321) (0.23,2.607153019) (0.24,2.866393393) (0.25,3.142903608) (0.26,3.437990246) (0.27,3.753203063) (0.28,4.090400981) (0.29,4.451843405) (0.3,4.840319844) (0.31,5.25933957) (0.32,5.713419253) (0.33,6.208538699) (0.34,6.752903241) (0.35,7.358310764)};
\addlegendentry{Exact}
\addplot+[brick,dashed,mark=none,thick] coordinates {(0,0) (0.01,0.003598804525) (0.02,0.01439887733) (0.03,0.03241122328) (0.04,0.05765427475) (0.05,0.09015403) (0.06,0.1299442504) (0.07,0.1770667206) (0.08,0.2315715766) (0.09,0.2935177089) (0.1,0.3629732485) (0.11,0.4400161468) (0.12,0.5247348632) (0.13,0.6172291757) (0.14,0.7176111358) (0.15,0.8260061929) (0.16,0.94255452) (0.17,1.06741258) (0.18,1.200754987) (0.19,1.342776718) (0.2,1.493695772) (0.21,1.653756374) (0.22,1.823232871) (0.23,2.002434516) (0.24,2.191711387) (0.25,2.391461818) (0.26,2.602141815) (0.27,2.824277208) (0.28,3.058479556) (0.29,3.305467399) (0.3,3.566095304) (0.31,3.841394622) (0.32,4.13263253) (0.33,4.441400929) (0.34,4.769756865) (0.35,5.120458294)};
\addlegendentry{OE lower bound}
\addplot+[ink,densely dotted,mark=none,thick] coordinates {(0,0) (0.01,0.004541643243) (0.02,0.01835182784) (0.03,0.04173503273) (0.04,0.07503404148) (0.05,0.1186339937) (0.06,0.1729671245) (0.07,0.2385183181) (0.08,0.3158316305) (0.09,0.4055179751) (0.1,0.5082642109) (0.11,0.6248439361) (0.12,0.7561303675) (0.13,0.9031117918) (0.14,1.06691021) (0.15,1.248803982) (0.16,1.450255515) (0.17,1.672945395) (0.18,1.918814791) (0.19,2.190118631) (0.2,2.489492953) (0.21,2.820041133) (0.22,3.185445621) (0.23,3.590114642) (0.24,4.039377679) (0.25,4.539750211) (0.26,5.099298928) (0.27,5.728156065) (0.28,6.439261084) (0.29,7.249459593) (0.3,8.181183713) (0.31,9.265118659) (0.32,10.54462603) (0.33,12.0834877) (0.34,13.98040496) (0.35,16.39859067)};
\addlegendentry{OE upper bound}
\end{axis}
\end{tikzpicture}
\par\smallskip
\begin{tikzpicture}
\begin{axis}[paperplot,width=.92\linewidth,height=4.65cm,legend pos=north west,xmin=0,xmax=.35,xtick={0,.1,.2,.3,.35},ymin=0,xlabel={Spread $\epsilon$},ylabel={$10^3$ rate difference}]
\addplot+[ocean,solid,mark=none,thick] coordinates {(0,0) (0.01,0.005246086605) (0.02,0.02099545818) (0.03,0.04728155542) (0.04,0.08416046742) (0.05,0.1317114702) (0.06,0.1900378001) (0.07,0.2592676756) (0.08,0.3395555955) (0.09,0.431083942) (0.1,0.5340649301) (0.11,0.6487429551) (0.12,0.7753973998) (0.13,0.9143459838) (0.14,1.065948755) (0.15,1.230612852) (0.16,1.408798196) (0.17,1.601024325) (0.18,1.807878637) (0.19,2.030026377) (0.2,2.268222849) (0.21,2.523328436) (0.22,2.796327255) (0.23,3.088350575) (0.24,3.40070652) (0.25,3.734918272) (0.26,4.092773906) (0.27,4.476392491) (0.28,4.888313458) (0.29,5.331620074) (0.3,5.810114443) (0.31,6.328573025) (0.32,6.893133246) (0.33,7.511904234) (0.34,8.19598466) (0.35,8.9612789)};
\addlegendentry{Fine minus pooled}
\end{axis}
\end{tikzpicture}
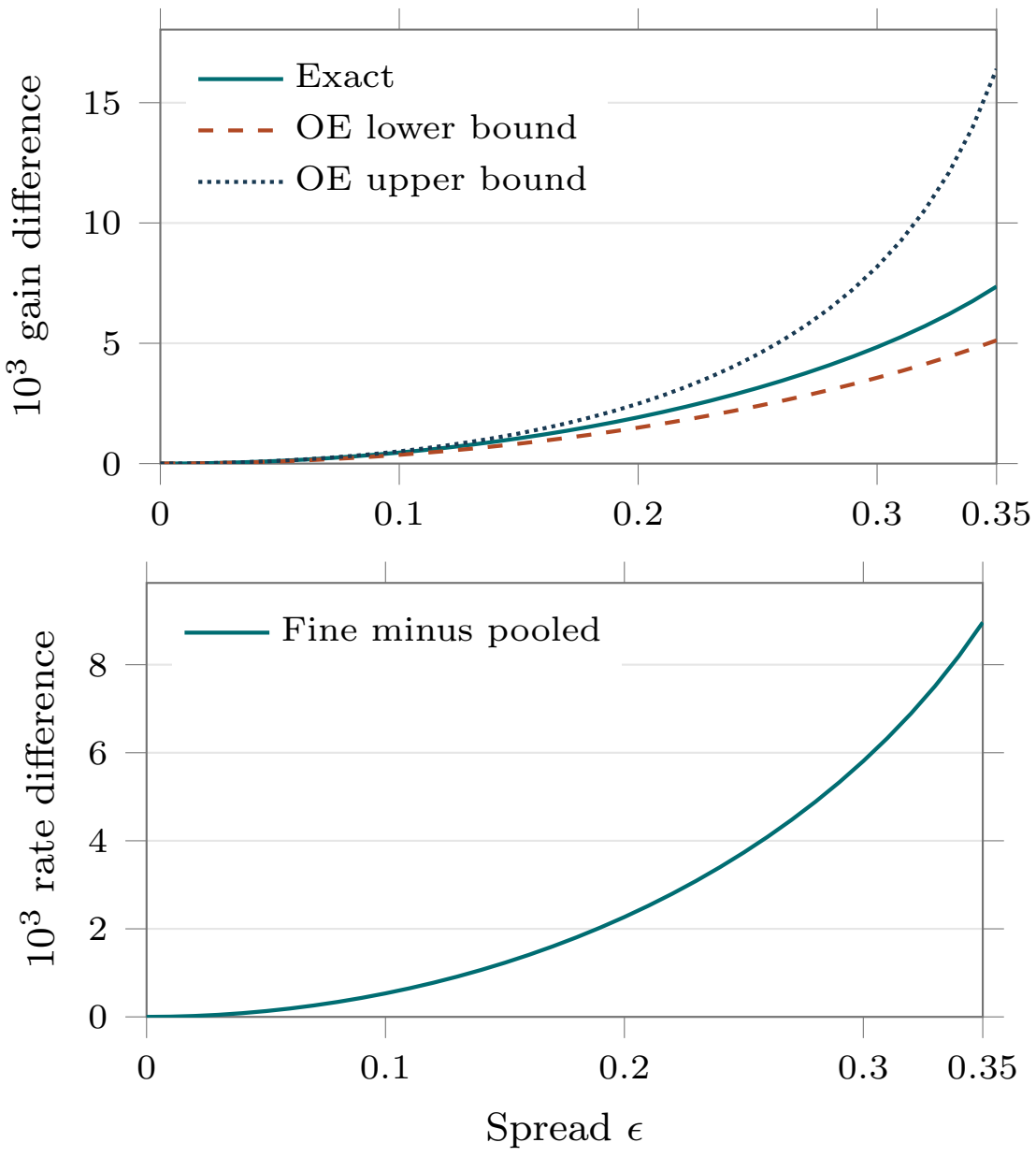
\caption{A single prescribed pulse and an unchanged pooled distribution. The equally weighted biases are $0.6\pm\epsilon$. Both sectors rotate by $\arcsin(0.30)$. Top, improvement in the worst compatible gain and the bounds from Proposition~\ref{prop:groupcurvature}. Bottom, increase in the exponent at $d=h(0.30)$, from direct constrained minimization at 36 values of $\epsilon$, joined by lines. The ordinate is scaled by $10^3$ in both panels.}
\label{fig:fixed}
\end{minipage}\par\medskip

\paragraph{A change of optimal grouping.}
Let $w=(0.7,0.3)$ and $r=(0.46,0.99)$ with one nonzero magnitude and $\tau=\pi/2$. Using both sectors with equal sign retains $0.206200$ nats, compared with $0.198500$ from the second alone and $0.076922$ from the first. Opposite signs reduce $|M|$. But the best common-angle gain $\sqrt{M^2+B^2}-B$ is $0.243813$, below a requested $d=0.25$. The second alone reaches $0.257680$, the first alone $0.078457$. Hence the OE-optimal grouping has zero exponent at this target, while idling the first sector gives a positive one. Choosing groups by channel information alone can even lose feasibility.

\subsection{Matching the largest allowed rotation}
\begin{corollary}[A strict comparison at equal cap]\label{cor:matched}
For interior $p$, $0<a<A$, $\tau=\arcsin a$ and $d=h(a)$,
\begin{equation}
 \J_a(p)\ \le\ \mathcal R_d^\tau(p)\ \le\ \mathcal R_d(p).
 \label{eq:strictcap}
\end{equation}
Both inequalities are strict if the $x_c=|r_c(p)|$ are not all equal. Otherwise all three rates coincide.
\end{corollary}
\begin{proof}
The two pieces of $h_\tau$ in Eq.~\eqref{eq:capgain} have matching first derivatives and positive second derivatives in the open pieces. Thus $F\ge F_\tau\ge h_\tau(A)$, with strict Jensen inequality for unequal magnitudes. This nests the three failure sets. At the unique slope projection of Theorem~\ref{th:rate}, the magnitudes are $(x_c-t)_+/(1-tx_c)$ with weighted mean $a$. They remain unequal if the original ones differ, since some exceed zero and the positive branch is strictly increasing. The slope projection then violates the capped gain constraint. Conversely the full energy projection in Eq.~\eqref{eq:shrink} preserves strict order. Its weighted mean of $h(|y_c|)$ equals $h(a)$, so some $|y_c|>a$. The cap strictly reduces the maximum at this law. Moving slightly towards $p$ stays feasible for the capped null and reduces the divergence. For equal magnitudes the slope projection has all magnitudes equal to $a$ and is feasible even for the full energy null.
\end{proof}

The right inequality in Eq.~\eqref{eq:strictcap} compares different angle budgets. The left one keeps the budget fixed and changes the certificate and choice of angles. Simply shortening a pulse obtained for the larger budget while retaining its old factor has no justification from Eq.~\eqref{eq:tangent}.

\section{Selecting a pulse under a level budget}\label{sec:selection}
\subsection{Certifying existence or returning a pulse}
\label{sec:existencegap}
For a single signed partition, Theorem~\ref{th:groupenergy} gives the same exponent for both tasks. When the partition is free, a false claim of existence requires every partition to fail. Write
\begin{align}
 F_L^\tau(q)&=\max_\varpi F_{\varpi,\tau}(q),\notag\\
 X_{d,L}^\tau(p)&=\min_{q:F_L^\tau(q)\le d}\KL(p\|q).
 \label{eq:existencegain}
\end{align}
Keep $0<\tau\le\pi/2$ and $1\le L\le K$.

\begin{proposition}[Cost of specifying the pulse]\label{prop:existencegap}
For $p$ of full support and $0\le d<F_L^\tau(p)$, the optimal exponent for declaring $F_L^\tau>d$ is $X_{d,L}^\tau(p)$. It is at least $E_{d,L}^\tau(p)$. Equality holds exactly when the projection $q^*$ for a partition maximizing $R_{\varpi,\tau}(p,d)$ satisfies $F_L^\tau(q^*)\le d$. Moreover,
\begin{align*}
 \lim_{d\downarrow0}X_{d,L}^\tau(p)&=X_{0,L}^\tau(p)=J(p),\\
 \lim_{d\downarrow0}E_{d,L}^\tau(p)&=E_{0,L}^\tau(p)=I_{0,L}.
\end{align*}
If the number of distinct positive $|r_c(p)|$ exceeds $L$, the existence exponent is strictly larger for all sufficiently small positive $d$.
\end{proposition}
\begin{proof}
Changing measure to any law in the common null gives the converse as in Theorem~\ref{th:rate}. For $0<\gamma<X_{d,L}^\tau(p)$, declare when $X_{d,L}^\tau(\widehat p)\ge\gamma$. Under each null law $q$, every declaring type has $\KL(\widehat p\|q)\ge\gamma$, giving risk at most $(N+1)^{2K}e^{-N\gamma}$. Compactness of the null and lower semicontinuity of divergence give lower semicontinuity of the minimum in $p$, so power tends to one.

The common null is contained in each partition's failure set. Thus its minimum dominates the largest separate minimum, which equals $E_{d,L}^\tau(p)$ by Theorem~\ref{th:groupenergy} and Corollary~\ref{cor:smallgain}. Equality requires the common minimizer to be the unique projection for every maximizing partition. Conversely, one such projection in the common null suffices.

Each sector can rotate alone through arbitrarily small angles of either sign. Hence $F_L^\tau(q)=0$ exactly when all $m_c(q)=0$. Equation~\eqref{eq:oe} gives the first zero-target value, and compactness gives convergence as the null sets decrease to this fair family. The second limit follows from Corollary~\ref{cor:smallgain}. Equation~\eqref{eq:losslessL} now gives the strict gap.
\end{proof}

For the equally weighted biases $(0.4,0.8)$ and $L=1$, the two limits are $0.225174$ and $0.192745$ nats per shot, respectively. The distinction comes from taking the intersection of the failure sets before projecting. At $\tau=\arcsin(0.30)$ and $d=0.001$ the existence and specified-pulse rates are $0.195704$ and $0.167546$. At $d=h(0.30)$ they are $0.062087$ and $0.056457$. We obtained these pairs by projecting onto the intersection for the four nontrivial signed partitions, and by maximizing their separate projection values.

\subsection{Ordered groups at a positive gain target}
\label{sec:orderedpulse}
The interval rule for slopes in Sec.~\ref{sec:speed} follows from comparing affine functions of $x_c=|r_c(p)|$. At a positive gain target, the missing quadrature changes the comparison. We use the classical ordering argument \cite{Nielsen,He} only after deriving increasing differences for the expected log of a valid gain factor.

\begin{theorem}[Ordered angles]\label{th:orderedpulse}
Let $p$ have full support, $d>0$, $0<\tau\le\pi/2$ and $1\le L\le K$. Sort the sectors by nondecreasing $x_c$. In Eq.~\eqref{eq:groupenergy} it suffices to consider an optional idle prefix followed by at most $L$ consecutive nonempty groups with $\sigma_c=\sgn r_c(p)$ on active sectors. An optimum can leave all zero biases idle, keep equal $x_c$ together and use strictly increasing positive angle magnitudes across the remaining groups.
\end{theorem}

For a positive exponent the proof in Appendix~\ref{app:orderedpulse} starts with an optimal pulse and holds its available magnitudes fixed. It constructs a valid factor for each reassignment of those magnitudes. An ordered assignment retains the optimal exponent.

If there are $n$ distinct positive $x_c$, choosing the first index of each active group in this shorter list leaves at most
\[
 \sum_{j=1}^{\min(L,n)}\binom{n}{j}
\]
nontrivial projections, in addition to the all-idle value zero. Each projection still uses the fine law. This count is polynomial in $K$ for fixed $L$ and can be exponential when $L$ grows. The reduction concerns the freely chosen angles of Sec.~\ref{sec:groupenergy} and uses the freedom to reassign each sector independently.

\paragraph{Which search is reduced?}
The ordering in Theorem~\ref{th:orderedpulse} uses the alternative $p$ to maximize the exponent for naming a pulse. It need not describe the constraints of the common null in Eq.~\eqref{eq:existencegain}. For equal weights, take $r(p)=(0.4,0.8)$, $L=1$, $\tau=\arcsin(0.30)$ and $d=0.108$. The active choices ordered by $p$ are the second sector alone and both with equal signs. At the trial law $r(q)=(0.9,0)$ with the same weights their best gains are zero and $0.101931$. Rotating only the first sector gives $0.124961$. Thus deleting this constraint would admit $q$ into the null. This demonstrates a change of feasible set, without presuming a change of the minimizing value at this particular $p$.

\subsection{The approach to zero target}\label{sec:small}
There are two different zero-target experiments. In the first, a signed partition is fixed and its angles may shrink with the number of shots. In the second, the nonzero angles themselves have already been prescribed.

\begin{proposition}[Small positive targets]\label{prop:expansion}
Fix a signed partition $\varpi$, a full-support $p$ and a cap $\tau>0$ as in Theorem~\ref{th:groupenergy}. Write $\mu_G=M_G(p)/W_G(p)$ and $J_0=J_{\mathcal G,\sigma}$. Define
\begin{align*}
 B_G^0&=\frac{B_G(p)}{\sqrt{1-\mu_G^2}},\\
 C_{\rm f}^2&=\sum_G \mu_G^2 B_G^0,\qquad
 C_{\rm p}^2=\sum_G \mu_G^2 W_G(p).
\end{align*}
For adjustable angles and $d\downarrow0$,
\begin{align}
 R_{\varpi,\tau}(p,d)&=J_0-\sqrt{2d}\,C_{\rm f}+O(d),\notag\\
 \bar R_\tau(\bar p,d)&=J_0-\sqrt{2d}\,C_{\rm p}+O(d).
 \label{eq:expansion}
\end{align}
The difference $C_{\rm p}-C_{\rm f}$ is positive precisely under Eq.~\eqref{eq:strictpool}. For $E_{d,L}^\tau(p)=\max_\varpi R_{\varpi,\tau}(p,d)$ the constant term is $I_{0,L}$ and the coefficient subtracted is the smallest $C_{\rm f}$ among its maximizing partitions.
\end{proposition}
\begin{proof}
Write $q^0$ for the zero-target projection in Corollary~\ref{cor:smallgain}. In oriented cell $b$ of group $G$, $p/q^0=1+b\mu_G$, and on idle cells this ratio is one. Rescaling the two cells of each sector gives $B_G(q^0)=B_G^0$. The supporting plane of the divergence on the simplex is therefore
\[
 \KL(p\|q)\ge J_0-\sum_G\mu_G M_G(q).
\]
Positive-target projections converge to $q^0$ by compactness and uniqueness. In a neighbourhood of this point the cap is inactive since each $B_G^0>0$. Let $e_G=\sqrt{M_G^2+B_G^2}-B_G$ there. Then $M_G^2=e_G(2B_G+e_G)$. At a projection with $\sum_G e_G\le d$, Cauchy--Schwarz gives
\[
 \sum_G\mu_G M_G\le
 \sqrt d\Big[\sum_G\mu_G^2(2B_G+e_G)\Big]^{1/2}.
\]
For $C_{\rm f}>0$, put $v=\|q-q^0\|_2$. Smoothness of $B_G$ near the positive law $q^0$ bounds the last display by $\sqrt{2d}\,C_{\rm f}+O(\sqrt d\,v+d^{3/2})$. The supporting plane can be raised by $p_{\min}v^2/2$, since the divergence Hessian has diagonal entries $p_i/q_i^2\ge p_{\min}=\min_i p_i$. Completing the square in $v$ bounds the loss from the mixed term by $O(d)$. Constants here can depend on $p$, the cap and the partition.

If $C_{\rm f}=0$ the original law already fails. Otherwise keep the group weights, the conditional laws within the oriented cells and the idle masses of $q^0$. Change the two masses of each group to $(W_G(p)\pm M_G)/2$ with $M_G=t\mu_G B_G^0/C_{\rm f}$. This path stays positive near zero and the geometric mean formula gives
\[
 B_G(t)=B_G^0\sqrt{1-M_G(t)^2/W_G(p)^2}.
\] The total best gain is $t^2/2+O(t^4)$, increasing for small $t>0$ by analyticity. Choosing it equal to $d$ gives $t=\sqrt{2d}+O(d^{3/2})$. Taylor expansion of the divergence along the path gives $J_0-t C_{\rm f}+O(t^2)$.

On the support of the pooled experiment the same calculation replaces $B_G^0$ by $W_G(p)$. Strict concavity in Eq.~\eqref{eq:pooled} gives exactly the asserted strictness condition. The final claim follows by taking a maximum over a fixed finite list.
\end{proof}

The OE discarded in each active group bounds the leading change of exponent. Put $\omega_G=\mu_G^2/\sqrt{1-\mu_G^2}$. Since $\bar B_G(p)=W_G(p)\sqrt{1-\mu_G^2}$, we have
\begin{align}
 C_{\rm p}^2-C_{\rm f}^2
 &=\sum_G\omega_G[\bar B_G(p)-B_G(p)],\notag\\
 \sum_G\omega_G\mathcal I_G
 &\le C_{\rm p}^2-C_{\rm f}^2
 \le\sum_G\frac{\omega_G\mathcal I_G}{b_G}.
 \label{eq:asymptoticOE}
\end{align}
The bounds follow from Eq.~\eqref{eq:quadraticgap}. If the lower and upper sums in Eq.~\eqref{eq:asymptoticOE} are $l$ and $u$, the coefficient difference is bounded below by $C_{\rm p}-\sqrt{C_{\rm p}^2-l}$ and above by $C_{\rm p}-\sqrt{\max(0,C_{\rm p}^2-u)}$. Neither expression requires $C_{\rm f}$. A group with zero signed mean carries zero weight here, however heterogeneous its sectors.

For two equally weighted biases $(0.4,0.8)$ in one positive group, $C_{\rm p}-C_{\rm f}=0.015863$. At $\tau=\arcsin(0.30)$ and $d=10^{-6}$ the computed difference of rates divided by $\sqrt{2d}$ is $0.015816$. The zero limit of the rate difference coexists with a strictly positive leading coefficient.

\paragraph{A prescribed nonzero pulse at zero target.}
Take a full-support $p$ and one group covering all sectors with $\phi_c=\sigma_c\theta$, $0<\theta\le\pi/2$. Write $m=M_G(p)$ and $s=\sin(\theta/2)$. The pooled guarantee has the sign of $m\cos(\theta/2)-\sqrt{1-m^2}\sin(\theta/2)$. The fine exponent is the projection onto $G_\phi\le0$ by the tangent argument of Eq.~\eqref{eq:fixed}, now with target zero. A fair law is strictly feasible.

\emph{If $m>s$, the fine exponent strictly exceeds the pooled exponent $\dd(m\|s)$ precisely when the oriented biases are nonconstant.} To see this write $p^\sigma_{cb}=p_{c,\sigma_c b}$. The divergence chain rule gives a unique lift minimizing the divergence under the pooled constraint. It preserves the sector law conditional on $b$,
\[
 \widetilde q^\sigma_{cb}=p^\sigma_{cb}\frac{1+bs}{1+bm}.
\]
The positive-to-negative odds in every sector are multiplied by the same factor $(1+s)(1-m)/[(1-s)(1+m)]$. Hence unequal oriented biases remain unequal. In this case strict concavity gives $B_G(\widetilde q)<\sqrt{1-s^2}$, so the unique pooled minimizer still has strictly positive fine gain. Compactness then gives a strict exponent gap. For constant oriented biases the lift is feasible and equality holds.

\emph{If $m\le s$, the pooled exponent is zero.} The fine exponent is positive exactly when $G_\phi(p)>0$. At $m=s$ any heterogeneity suffices. Below the boundary, equal weights and $\theta=\arcsin(0.30)$ give examples of both possibilities. Oriented biases $(-0.40,0.68)$ give pooled and fine guarantees $-0.003607$ and $0.004006$. For $(0.05,0.10)$ both are negative and both exponents vanish.

For $(0.4,0.8)$ and $\theta=\arcsin(0.30)$, $s=0.151758$. Pooling gives $0.112631$ and fine labels give $0.115867$ nats per shot. Both are below the adjustable-angle value $0.192745$. Thus the equality at $d=0$ in Theorem~\ref{th:pool} concerns angles that may be chosen anew and made arbitrarily small.

\section{Which summaries certify a finite pulse?}\label{sec:summary}
There is no information gain over retaining the signed counts. We ask a different operational question. If an observer keeps only specified population summaries, which comparisons of a fixed pulse with a target remain decidable for \emph{every} law sharing those summaries? The nonlinear part of the guarantee supplies a precise test of sufficiency.

Consider a tied group of positive weight $W$. Let $S_c=\sigma_c r_c$ under the conditional weights $w_c/W$ and write $\mu=\EE S_c$, $U=S_c^2$. For an available bound $|S_c|\le\rho<1$ put $R_*=\rho^2$ and
\begin{align*}
 P(u)&=f(\sqrt u), & D(u)&=h(\sqrt u),\\
 q&=\EE U, & j&=\EE P(U).
\end{align*}
Thus $W[j-f(\mu)]$ is the group's OE loss. For this section $q$ denotes a scalar moment. The group's contribution to the fine guarantee, divided by $W$, is
\begin{equation}
 \mu\sin\theta-(1-\cos\theta)[1-\EE D(U)].
 \label{eq:momentgain}
\end{equation}
The measured linear response supplies the first term. The second contains the part of the cost that the measurement leaves unresolved.

\paragraph{Classical channel interpretation.}
For the fair binary channel in Sec.~\ref{sec:quant}, restricted to this group and retaining its fine labels, the posterior input mean given output $(c,b)$ is $b r_c$. Its squared value has law $U$. Consequently $j$ is mutual information in nats, $q$ is the second moment of the posterior mean and $1-\EE D(U)$ is the Bhattacharyya parameter, obtained by summing the geometric means of the two conditional output laws. These are functions of the Blackwell measure \cite{Blackwell}. The corresponding classical inequalities are part of the moment and divergence literature \cite{Dette,GSS}. Theorem~\ref{th:robust} supplies the physical step in Eq.~\eqref{eq:momentgain}. It identifies the Bhattacharyya parameter with the largest compatible missing quadrature and constructs a state that realizes it for every angle. Thus bounding this parameter answers a question about an executable operation.

\begin{proposition}[Bounds from two retained summaries]\label{prop:moments}
Let $0<q<R_*<1$. With the second moment alone,
\begin{equation}
 D(q)\le \EE D(U)\le q D(R_*)/R_* .
 \label{eq:qrange}
\end{equation}
For $P(q)<j<qP(R_*)/R_*$ there are unique $0<s<q<t<R_*$ satisfying
\begin{align}
 \frac{qP(t)}{t}&=j,\notag\\
 \frac{(R_*-q)P(s)+(q-s)P(R_*)}{R_*-s}&=j.
 \label{eq:momentnodes}
\end{align}
Then
\begin{align}
 \frac{qD(t)}{t}\le\EE D(U)
 \le\frac{(R_*-q)D(s)+(q-s)D(R_*)}{R_*-s}.
 \label{eq:twosummary}
\end{align}
Both endpoints strictly improve Eq.~\eqref{eq:qrange}. They are sharp over laws of $U$ on $[0,R_*]$ with the specified $q,j$. Boundary values follow by continuity.
\end{proposition}
\begin{proof}
Jensen and the chord from zero to $R_*$ give Eq.~\eqref{eq:qrange} and the analogous range for $j$. Strict convexity of $P$ makes the first expression in Eq.~\eqref{eq:momentnodes} strictly increasing in $t$ and the second strictly decreasing in $s$. The two extremal candidates place mass on $\{0,t\}$ and on $\{s,R_*\}$, with weights fixed by $q$.

We give the interpolation argument to specify which end of the interval each candidate realizes. This is the principal representation method for moment spaces \cite{Dette}. The ratio $D''/P''$ is strictly increasing. Indeed, if $P_n,D_n$ denote coefficients of $u^n$, then
\[
 P_n=\frac{1}{2n(2n-1)},\qquad
 D_n=\frac{\binom{2n}{n}}{4^n(2n-1)} .
\]
The ratio $D_n/P_n$ increases by the factor $(2n+1)/(2n)$ at each step. For $u>0$, $D''/P''$ is the average of these ratios with weights proportional to $n(n-1)P_n u^{n-2}$ for $n\ge2$. Its derivative with respect to $\ln u$ is their strictly positive covariance with $n-2$. Continuity covers zero.

Interpolate $D$ by $a+b u+cP(u)$ with equality at zero and tangency at $t$. Strict convexity of $P$ makes the coefficients unique. The residual $e=D-a-bu-cP$ has $e(0)=e(t)=e'(t)=0$. Rolle's theorem forces a zero of $e''$ in $(0,t)$. The ratio just proved shows that it is the only one and $e''$ changes from negative to positive. Thus $e$ is positive near $t$ on both sides and has no further zeros, again by Rolle's theorem. This is the lower interpolant. Tangency at $s$ and interpolation at $R_*$ similarly give a residual that is nonpositive, with its inflection in $(s,R_*)$. Taking expectations proves both bounds. The two candidate laws attain them. Neither law is constant or supported on the two outer endpoints, giving strict improvement. At the boundary of the feasible moment region strict convexity forces one of these degenerate cases.
\end{proof}

The bounds remain valid if the signed mean $\mu$ or individual sector weights are specified. Such constraints can make an endpoint unattainable. For instance, with arbitrary splitting into signs an extremal law can realize $\mu$ exactly if $|\mu|\le\EE\sqrt U$, by choosing a common sign probability. Fixed label weights can restrict the splitting further. We claim sharpness for the stated moment class only. The inequalities apply to population summaries. Substituting noisy pilot estimates does not produce a confidence guarantee.

\subsection{Using the measured mean magnitude as well}
\label{sec:knownA}
A comparison with a second moment can be made stronger. Give both observers the same mean magnitude $a_1=\EE X$, where $X=|S_c|$ in this subsection. For one group covering the readout, $a_1=A$. Even though $\mu$ is already used in the linear term of Eq.~\eqref{eq:momentgain}, imposing $a_1$ in its nonlinear term is an additional constraint on the law of $U$. For aligned responses $\mu=a_1$. We now optimize over arbitrary magnitude laws with free sign splitting. There is no fixed sector count in this optimization.

\begin{proposition}[Sharp intervals with a known mean magnitude]\label{prop:knownA}
Suppose $0<a_1<\rho<1$ and $a_1^2<q<a_1\rho$. Put
\[
 s_0=\frac{\rho a_1-q}{\rho-a_1},\qquad t_0=\frac{q}{a_1}.
\]
For laws on $[0,\rho]$ with $\EE X=a_1$ and $\EE X^2=q$, the unique minimizer and maximizer of $\EE g(X)$, for either $g=f$ or $g=h$, are the laws on $\{0,t_0\}$ and $\{s_0,\rho\}$, respectively. In particular the same two laws extremize the entropy and the guarantee at a fixed nonzero angle and fixed $\mu$.

Now fix $j=\EE f(X)$ strictly between these extrema. The unique minimizer of $\EE h(X)$ is supported on two interior points $\ell,u$, where
\[
 0<\ell<s_0,\qquad u=\frac{q-a_1\ell}{a_1-\ell}.
\]
The unique maximizer is supported on $\{0,z,\rho\}$ with $s_0<z<t_0$. In each case the first two moments determine the weights at the proposed nodes, and the entropy equation determines the remaining node. These bounds are sharp with free splitting into signs at any specified $|\mu|\le a_1$.
\end{proposition}
\begin{proof}
The argument specializes classical principal representations \cite{Dette}. On $(0,\rho)$,
\[
 f'''(x)=\frac{2x}{(1-x^2)^2},\qquad
 h'''(x)=\frac{3x}{(1-x^2)^{5/2}}.
\]
For either function, interpolate by a quadratic through zero and tangent at $t_0$. The Hermite remainder has the sign of $x(x-t_0)^2$. Tangency at $s_0$ and interpolation at $\rho$ give the sign of $(x-s_0)^2(x-\rho)$. Taking expectations proves the first claim, including uniqueness because the signs are strict off the nodes. The masses at the larger nodes are $a_1/t_0$ and $(a_1-s_0)/(\rho-s_0)$.

For the two interior nodes use mass $(a_1-\ell)/(u-\ell)$ at $u$. As $\ell$ runs from zero to $s_0$, $u$ runs from $t_0$ to $\rho$. For the three nodes the masses at $z$ and $\rho$ are
\[
 \frac{\rho a_1-q}{z(\rho-z)},\qquad
 \frac{q-a_1 z}{\rho(\rho-z)}.
\]
The remaining mass at zero is $(\rho-a_1)(z-s_0)/(\rho z)$. These paths are continuous and connect the same two endpoint laws in opposite order. Hence each contains a solution of the entropy equation. Two different solutions on the same path would give a signed measure on at most four points annihilating $1,x,x^2,f$. The evaluation vectors are independent. For four points this follows from Rolle's theorem and $f'''>0$ in the interior, and for fewer points from the polynomial terms.

To determine the order of the bounds, interpolate $h$ by $a+b x+c x^2+e f(x)$. Use double contact at $\ell,u$ for the first law, or contact at $0,\rho$ and double contact at $z$ for the second. The same Rolle argument with repeated nodes gives a unique interpolant. For the residual $r$,
\[
 r'''(x)=f'''(x)\left[\frac{3}{2\sqrt{1-x^2}}-e\right].
\]
The four zeros counted with multiplicity force a zero of $r'''$ in the interior. It changes sign exactly once from negative to positive. Thus $r''$ has two zeros, is negative between them and positive outside. In the first construction both zeros of $r''$ lie between $\ell$ and $u$, since $r'$ vanishes there and at an intermediate point. Both contacts are minima of $r$. In the second construction the zeros of $r''$ straddle $z$, which is a maximum. An additional zero of $r$ in either construction would force a second interior zero of $r'''$. Hence the residual is nonnegative in the first case and nonpositive in the second, with equality only at the nodes. Integrate to conclude. Independently assigning the positive sign with probability $(1+\mu/a_1)/2$ realizes the signed mean without changing the magnitude law.
\end{proof}

The boundary $q=a_1^2$ forces a constant magnitude, and $q=a_1\rho$ forces endpoint support. At an extremal entropy the first part of Proposition~\ref{prop:knownA} already fixes the law. Individual label weights or a requirement that the actual maximum equal $\rho$ can impose further restrictions. The interval using $a_1,q$ and that using $q,j$ need not be nested. The joint interval lies in both.

\paragraph{Which signed means are feasible?}
With only $q,j$ fixed, call the mean magnitudes of the two endpoint laws in Proposition~\ref{prop:moments} $m_-$ and $m_+$, in that order. They also minimize and maximize $\EE\sqrt U$. Indeed, $P''$ is positive and increasing by its series. Thus
\[
 \frac{(\sqrt u)''}{P''(u)}=-\frac{1}{4u^{3/2}P''(u)}
\]
is strictly increasing for $u>0$. The interpolation proof applies unchanged, requiring only continuity at zero. With free sign splitting the class is nonempty exactly when $|\mu|\le m_+$. The upper endpoint then remains sharp. The lower one survives if $|\mu|\le m_-$. Otherwise a constrained minimum exists by compactness and must have $\EE X=|\mu|$. With slack one could mix in a little of the unique unconstrained minimizer and improve. Use Proposition~\ref{prop:knownA} at $a_1=|\mu|$ for this endpoint.

Four freely weighted sectors suffice for any one extremizer above. Assign the required positive response $(a_1+\mu)/2$ successively from the masses $p_i x_i$ at the at most three nodes. Only the last contributing atom may need to be split. At zero mean magnitude all responses vanish.

\paragraph{Why the number of labels matters.}
With just two sectors, take signed responses $(0.45,-0.30)$ with weights $(2/3,1/3)$ and cap $0.5$. Then $(\mu,a_1,q)=(0.2,0.4,0.165)$ is interior in the magnitude moments. Both signs are necessary. The positive weight $w$ must satisfy
\[
 \frac{0.09}{w}+\frac{0.01}{1-w}=0.165,
 \quad w\in\{2/3,9/11\}.
\]
The second root would require magnitude $0.55$. Thus even if the two weights are allowed to vary, the law is unique. The reconstruction error is already zero without entropy.

\paragraph{When does the entropy decide the target?}
Keep $\mu,a_1,q,\rho$ fixed as in Proposition~\ref{prop:knownA}, with $|\mu|\le a_1$, free splitting and $0<\theta\le\pi/2$. Write $g_-(j)$ and $g_+(j)$ for the sharp lower and upper values of Eq.~\eqref{eq:momentgain} at entropy $j\in[j_{\min},j_{\max}]$. Each is continuous and strictly increasing. Indeed, traverse the two paths in the proof with $\ell$ increasing from $0$ to $s_0$ and $z$ decreasing from $t_0$ to $s_0$, respectively. Both the entropy and the expectation of $h$ are injective on each path by the four-point argument there, which works for either third derivative. Both increase between the endpoint laws. The paths have distinct supports in the interior, so uniqueness gives $g_-<g_+$ there. They coincide at both ends.

For a target $d$ strictly between the common endpoint values, let
\[
 j_{\rm f}=g_+^{-1}(d),\qquad j_{\rm s}=g_-^{-1}(d).
\]
Then $j_{\rm f}<j_{\rm s}$. No compatible law has a guarantee strictly above $d$ for $j\le j_{\rm f}$. Some do and others do not for $j_{\rm f}<j\le j_{\rm s}$. All do for $j>j_{\rm s}$. Equality at the second threshold still permits a law whose guarantee is exactly $d$. Here $d$ is per unit group weight.

The midpoint of a sharp interval minimizes absolute error at a given summary. Section~\ref{sec:orderOE} compares the worst such errors against higher moments. We first determine how much ambiguity can survive at small fixed sector counts.

\subsection{How much ambiguity can survive?}
\label{sec:five}
\paragraph{An entropy is insufficient on its own.}
Use six equally weighted sectors with positive orientation. In preparation A use three copies each of $0.4,0.8$. In B use four copies of $0.6-z$ and two of $0.6+2z$. Choose the unique $0<z<0.2$ satisfying
\[
 \frac{2f(0.6-z)+f(0.6+2z)}{3}
 =\frac{f(0.4)+f(0.8)}{2}.
\]
The left side increases strictly by convexity and brackets the right side at the endpoints. Numerically $z=0.13384762537532$. Both laws have $\mu=0.6$, $J=0.225174$ and pooled OE drop $0.192745$. Yet $B_G$ is $0.758258$ and $0.755502$, respectively. At the same prescribed $\theta=\arcsin(0.30)$ the guarantees are $0.145074$ and $0.145201$. With target $h(0.30)$ Eq.~\eqref{eq:fixed} gives $0.056457$ and $0.056607$ nats per shot. Even the full and pooled entropies together leave a decision-relevant ambiguity.

\begin{proposition}[A minimal equal-weight ambiguity]\label{prop:five}
Take one group covering $K$ equal-weight sectors with nonnegative oriented biases and a common prescribed angle. Suppose $K$, the \emph{actual} maximum magnitude, $A$, $Q$ and $J$ are known. For $K\le4$ these data determine the guarantee. At $K=5$ they can leave even the sign of $G_\phi-d$ undetermined. If only a common upper bound on the magnitudes is supplied in place of the actual maximum, the minimum number for such an ambiguity is four. The minimum counts concern the existence of a common nonzero pulse and a separating target. When a maximum is given, only its value is supplied, without its sector identity.
\end{proposition}
\begin{proof}
First consider an ordered triple $x\le y\le z$ with prescribed sum $S$ and sum of squares $T$. Its last two entries are
\begin{equation}
 y,z=\frac{S-x\mp\sqrt{2(T-x^2)-(S-x)^2}}{2}.
 \label{eq:triple}
\end{equation}
Between any two distinct feasible first entries, the radicand increases since its derivative is $2(S-3x)$. The condition $x\le y$ persists because $S-3x$ decreases while the square root increases. In the open interval $x<y<z$, with
\[
 y'=-\frac{z-x}{z-y},\qquad z'=\frac{y-x}{z-y}.
\]
Thus $z$ stays below its upper endpoint value. The derivative of $f(x)+f(y)+f(z)$ equals
\[
 (y-x)\left[\frac{f'(z)-f'(y)}{z-y}
             -\frac{f'(y)-f'(x)}{y-x}\right]>0
\]
by strict convexity of $f'$ on $[0,1)$. Continuity handles repeated entries and an endpoint at one. Removing one known maximum leaves at most three entries when $K\le4$. The first two power sums suffice for at most two entries, and for three the entropy fixes the remaining freedom.

For five labels compare
\begin{align*}
 \mathbf x_1&=(0.01,0.48,0.60,0.94,0.96),\\
 \mathbf x_2&=(0.15,x,y,z,0.96).
\end{align*}
Use Eq.~\eqref{eq:triple} with $S=1.88$ and $T=1.4516$. On $[0.2089,0.2090]$ we have $0.15<x<y<z<0.96$. Both vectors have $A=\mu=0.598$ and $Q=0.47914$ identically. Let $\Delta(x)=J_2-J_1$. Outward rational bounds at the endpoints give
\begin{align*}
 -5.11&<10^6\Delta(0.2089)<-5.10,\\
 18.4&<10^6\Delta(0.2090)<18.6 .
\end{align*}
Hence there is a unique root in the bracket. It is approximately $0.208921631336275$ and the common $J$ is approximately $0.293279620188808$. The equality refers to the root, independent of rounding.

For $\theta=\arcsin(0.30)$ and $d=0.14897$, Eq.~\eqref{eq:momentgain} gives, throughout the bracket,
\[
 G_2<0.148941<d<0.149014<G_1 .
\]
For reproducibility, square roots were enclosed by integer square roots on a grid of mesh $10^{-50}$. For positive log arguments write $v=2^k u$ with $1\le u\le2$. For $t=(u-1)/(u+1)$ use
\[
 0\le\ln u-2\sum_{i=0}^{49}\frac{t^{2i+1}}{2i+1}
 \le \frac{2t^{101}}{101(1-t^2)} .
\]
Use the same bound for $\ln2$ and propagate endpoints with outward rounding. The supplied integer and rational calculation also brackets the root to width $10^{-30}$.

With only an upper bound the triple argument applies directly for $K\le3$. For $K=4$, remove the shared $0.96$ from both five-sector lists and renormalize. The remaining lists have common $A=0.5075$, $Q=0.368525$, and $J\simeq0.217822508416$, but different maxima. Put $b=0.30(0.96)-0.28h(0.30)$, the contribution at the deleted magnitude before weighting. The map $v\mapsto(5v-b)/4$ sends $G_2,d,G_1$ to the two new guarantees and their separating target in the same strict order. Numerically these are
\[
 0.1173844981<0.1174367559<0.1174926028 .
\]
\end{proof}

For the five original sectors the guarantees at the root are approximately $0.14901468$ and $0.14892819$. Using $Q,J$ alone for the nonlinear term gives the outer interval $[0.14877848,0.14910523]$ to eight decimals. Its endpoint laws have mean magnitudes $0.53055388$ and $0.64690461$. The lower one cannot realize $\mu=0.598$. Enforcing that signed mean with free sign splitting gives the sharp interval $[0.14882163,0.14910523]$ before fixing the mean magnitude. Adding $A$ in Proposition~\ref{prop:knownA} narrows it to $[0.14882163,0.14907155]$ with free sign splitting over laws bounded by $0.96$. The two explicit five-sector vectors show that ambiguity survives even with the prescribed five weights and actual maximum.

For a physical realization take $H=-Z$, label probabilities $1/5$ and conditional qubit states $(\id+x_c X)/2$, with $X$ now the Pauli operator. Both preparations have zero $Z$ component and realized gain $0.1794$. The exponents for certifying the prescribed pulse against all compatible states are positive for the first law and zero for the second. Other pulses could succeed. The example distinguishes a guarantee from the gain on the particular preparation.

\paragraph{Four equal weights can realize the entire endpoint gap.}
The preceding deletion gives distinct guarantees. Can equal weights even realize \emph{both sharp endpoints} of Proposition~\ref{prop:knownA} at an interior entropy? The following construction does so for every $0<\rho<1$. Set $b=\rho/2$, $-1/2\le t\le1/2$, and
\begin{align*}
 y&=b(1+t),\\
 x,z&=b\bigl[1+(t\mp\sqrt{2+t^2})/2\bigr].
\end{align*}
Compare $(0,y,y,\rho)$ with $(x,x,z,z)$. In the open parameter interval $0<x<y<z<\rho$. Four times the difference of the mean values of a function $k$ is
\[
 L_t k=k(0)-2k(x)+2k(y)-2k(z)+k(\rho).
\]
Direct substitution gives $L_t k=0$ for $k=1,X,X^2$. Put $\eta=(1-t/\sqrt{2+t^2})/2$. Then $x'=b\eta$, $z'=b(1-\eta)$, and $y=\eta x+(1-\eta)z$. Hence
\[
 \frac{1}{2b}\frac{d L_t f}{dt}
 = f'(y)-\eta f'(x)-(1-\eta) f'(z)<0
\]
by strict convexity. At the two ends the differences are negatives of each other. Thus a unique interior $t$ matches the entropy. Each law has positive variance and assigns mass to the interior, so the moment pair is interior. Their common entropy is interior by uniqueness at the extremes. The supports and positive weights identify the upper and lower laws of Proposition~\ref{prop:knownA}, respectively. Indeed, the moment equations force each support into its stated node range. The gap is strict at any nonzero allowed angle.

For $\rho=0.96$ the root is $t\simeq0.234130129287$. At $\theta=\arcsin(0.30)$ the two guarantees are $0.127563314$ and $0.127326836$. Appending $\rho$ to each list fixes the actual maximum and gives $0.157071246$ and $0.156882064$. The original five-label construction above has the additional feature that every magnitude is positive and distinct within each preparation.

The alternating cuts also exist by the Hobby--Rice theorem \cite{HobbyRice} applied to $1,2x,f'(x)$. Indeed, integration on the four successive intervals with alternating signs gives $-L_t k$ for the derivative of $k$. The two polynomial equations imply $x+z=y+\rho/2$ and $x^2+z^2=y^2+\rho^2/2$. Solving them with ordered cuts gives exactly the parametrization above, with $-1/2<t<1/2$ from $x>0$ and $z<\rho$. The strict derivative test then fixes the cuts.

\begin{proposition}[Largest equal-weight gap]\label{prop:maxgap}
Fix $0<\rho<1$ and $0<\theta\le\pi/2$. Among pairs of nonnegative four-entry lists with equal weights, cap $\rho$ and matching $A,Q,J$, the lists above maximize the absolute difference of guarantees. The common summaries may vary between pairs. The maximizer is unique up to permutations and exchange. For five entries with actual maximum $\rho$, the largest difference is $4/5$ as large.
\end{proposition}
\begin{proof}
For two empirical distribution functions write $D_K=K(F_1-F_2)$, extended by zero off $[0,\rho]$. It is integer-valued, with total variation at most $2K$ including endpoint jumps. Integration by parts gives
\[
 \int_0^\rho D_K(v)\,s(v)\,dv=0,
 \qquad s\in\{1,2v,f'(v)\}.
\]
A nonzero $D_K$ must have at least three sign changes, ignoring intervals of zeros. Otherwise match its sign by a constant, a line or $f'$ minus its secant through two separating points, reversing the overall sign if needed. Strict convexity of $f'$ contradicts orthogonality. Pick a peak in absolute value from each successive run of like sign. The variation from zero through the peaks and back is twice the sum of their magnitudes. Hence $K\ge4$, and $|D_4|\le1$.

Interpolate $h'$ at the three cuts $x,y,z$ by $\alpha+\beta v+\gamma f'(v)$, uniquely by strict convexity. The residual $r$ satisfies
\[
 r''=f'''\left(h'''/f'''-\gamma\right).
\]
Here $r''$ has at most one interior zero, so the three zeros of $r$ are simple and exhaustive by Rolle's theorem. Put $c_\theta=1-\cos\theta$. Since the linear response agrees,
\[
 |G_1-G_2|
 =\frac{c_\theta}{4}\left|\int_0^\rho D_4 r\right|
 \le\frac{c_\theta}{4}\int_0^\rho |r|.
\]
The constructed lists give the consecutive values $+1,-1,+1,-1$, attaining equality. Equality forces the same staircase up to sign almost everywhere, hence also at jumps by right continuity. Its eight units of variation exhaust both lists, leaving no common mass. Removing one copy of the common maximum from each five-entry list reduces the problem to four entries. Appending it back scales the difference by $4/5$.
\end{proof}

For $\rho=0.96$, $\sin\theta=0.30$ the absolute residual integral is $0.02053618652$. The maximal \emph{full} gaps are $0.00023647829$ and $0.00018918263$. These optimize over matched pairs. Below we keep the first two moments fixed and measure half-widths.

\paragraph{Why equal weights matter.}
The appended lists also give two three-sector preparations with the \emph{same} known weights $(1,2,2)/5$. Use $(0,y,\rho)$ and $(\rho,x,z)$, respectively. The value of the maximum is known, but the label attaining it is unspecified. With at most two sectors, the difference of two magnitude laws has at most four support points. Annihilating $1,X,X^2,f$ forces it to vanish by the four-point argument of Proposition~\ref{prop:knownA}. Three therefore suffice and are necessary in this unequal-weight setting.

\subsection{Entropy versus higher moments}
\label{sec:orderOE}
For a magnitude law $\nu$ let $G(\nu)$ be Eq.~\eqref{eq:momentgain} at a fixed angle $0<\theta\le\pi/2$. Fix the baseline data
\[
 |\mu|\le a_1,\quad 0<a_1<\rho<1,\quad a_1^2<q<a_1\rho.
\]
Let $\mathcal D$ contain all laws on $[0,\rho]$ with mean $a_1$ and second moment $q$, with free sign splitting. We compare one additional exact expectation $y_T(\nu)=\int T\,d\nu$. Write $M_p=\EE X^p$ for a moment of the \emph{magnitude}. Thus $M_3$ averages $|S_c|^3$. Use subscript $J$ for $T=f$, $p$ for $T(x)=x^p$ and $0$ for no extra scalar. Define
\begin{align*}
 I_T(\nu)&=\{G(\lambda):\lambda\in\mathcal D,\ 
                  y_T(\lambda)=y_T(\nu)\},\\
 R_T&=\inf_{\psi}\sup_{\nu\in\mathcal D}
         |G(\nu)-\psi(y_T(\nu))|.
\end{align*}
The infimum allows every reconstruction rule. Baseline data are available to each rule. For $R_0$ the rule is constant.

\begin{theorem}[Ordered gain intervals]\label{th:rank}
For $2<p<r\le4$ and every $\nu\in\mathcal D$,
\begin{align}
 I_J(\nu)&\subseteq I_r(\nu)\subseteq I_p(\nu)
                \subseteq I_0,\label{eq:nested}\\
 0&<R_J<R_r<R_p<R_0.\label{eq:ranks}
\end{align}
At either baseline extremizer the three refined intervals coincide in a singleton strictly contained in $I_0$. Elsewhere every inclusion is proper, although adjacent intervals may share an endpoint. For each refinement the largest width occurs at a unique interior summary. Exactly one affine rule attains the unrestricted minimax error.
\end{theorem}

\begin{proof}
Denote the two paths in Proposition~\ref{prop:knownA} by $L_\ell$ and $U_z$, respectively, oriented from $\{0,t_0\}$ to $\{s_0,\rho\}$. The variable $\ell$ increases and $z$ decreases along these paths. For $T$ as above, $\EE T$ increases strictly along both by the same four-point argument since $T'''>0$ in the interior. Every intermediate value selects exactly one law on each path.

More generally, if $k'''/T'''$ is strictly increasing on $(0,\rho)$, the two selected laws uniquely minimize and maximize $\EE k$ at fixed $\EE T$. Here the functions are continuous on the closed interval and three times continuously differentiable inside. The interpolation proof of Proposition~\ref{prop:knownA} applies with residual third derivative $T'''(k'''/T'''-e)$. All repeated nodes are interior. In the order
\[
 x^p,\quad x^r,\quad f,\quad h
\]
each successive ratio increases strictly. The first is proportional to $x^{r-p}$, and
\begin{align*}
 \frac{f'''}{(x^r)'''}&=\frac{2x^{4-r}}{r(r-1)(r-2)(1-x^2)^2},\\
 \frac{h'''}{f'''}&=\frac{3}{2\sqrt{1-x^2}}.
\end{align*}
All ratios are positive, so the order holds also for nonadjacent pairs. Even if $2<p<3$, no third derivative is needed at zero. Only continuity is required at that endpoint.

Take successive summaries $T,S$. Write $L,U$ for the laws matching $\nu$ in $T$. Then
\[
 y_S(L)\le y_S(\nu)\le y_S(U).
\]
On each path $G$ increases strictly with $y_S$. Moreover $L$ is itself the lower optimizer at $y_S(L)$ and $U$ the upper one at $y_S(U)$. Thus the lower endpoint for $S$ at $\nu$ is at least $G(L)$, and its upper endpoint is at most $G(U)$. At an interior $T$ value the respective equalities require $\nu=L$ and $\nu=U$, which cannot hold together. This proves proper inclusion. At the two extreme laws all refined widths vanish. The baseline interval is nondegenerate and no single refinement value is shared by both of its endpoints.

Write $g_-^T(y),g_+^T(y)$ for the two continuous endpoints. Every intermediate gain is attained by mixing, and the midpoint is optimal at each $y$ by the triangle inequality. Hence
\[
 R_T=\tfrac12\max_y[g_+^T(y)-g_-^T(y)].
\]
In particular $R_0$ is half the full range of $G$. Each refined maximum is positive and interior. Apply the proper inclusions at a law attaining the smaller maximum to obtain Eq.~\eqref{eq:ranks}.

Mixing proves concavity of $g_+^T$ and convexity of $g_-^T$. The latter is strict. Two distinct lower laws have disjoint supports because both nodes increase with $\ell$ and $s_0<t_0$. Their mixture cannot be the unique two-node minimizer at the intermediate value. The width is therefore strictly concave with a unique maximizer $y_*$. Each interpolant gives a supporting line with slope $c_\theta e$, where $e$ multiplies $T$ and $c_\theta=1-\cos\theta$. The coefficients vary continuously in the interior by nonsingularity. At neighboring values the supporting slopes bound the secant slope, proving differentiability. At $y_*$ the two slopes agree, say at $m$.

The parallel supporting lines enclose every gain and differ by $2R_T$. Their midline
\begin{equation}
 \widehat G_T(y)=
 \tfrac12(g_-^T(y_*)+g_+^T(y_*))+m(y-y_*)
 \label{eq:affine}
\end{equation}
has worst error $R_T$. Any optimal affine rule must pass through this same midpoint. Its upper error line touches $g_+^T$ there from above, fixing the slope by differentiability.
\end{proof}

Equation~\eqref{eq:nested} orders intervals for one physical functional. The summaries do not determine one another. For example, two distinct path laws matched in $T$ differ in $S$. Two path laws matched in $S$ cannot also agree in $T$ by the same argument. For $W<1$ multiply the errors by $W$. If only the extra scalar has deterministic error at most $\epsilon$, Eq.~\eqref{eq:affine} gives error at most $R_T+|m|\epsilon$. This does not calibrate jointly estimated inputs.

\paragraph{Combining the third and fourth moments.}
Consider a single score $\EE T$ for any polynomial of degree at most four whose third derivative has a fixed nonzero sign in the open interval. Reverse the score if necessary so that $T'''(x)=a+b x>0$ there. Then $a\ge0$ and
\[
 \frac{f'''(x)}{T'''(x)}
 =\frac{2x}{a+b x}\frac{1}{(1-x^2)^2}
\]
increases strictly. The first factor is positive and nondecreasing. The proof therefore gives $I_J(\nu)\subseteq I_T(\nu)$ and $R_J<R_T$. This covers every nontrivial nonnegative linear combination of $M_3$ and $M_4$. A sign change of $T'''$ falls outside this argument.

\paragraph{What the entropy constrains.}
For one common angle, the linear term of Eq.~\eqref{eq:momentgain} is fixed. The remaining uncertainty is in $\EE h(X)$. Near zero,
\begin{align*}
 f(x)&=\tfrac12x^2+\tfrac1{12}x^4+\tfrac1{30}x^6+O(x^8),\\
 h(x)&=\tfrac12x^2+\tfrac18x^4+\tfrac1{16}x^6+O(x^8).
\end{align*}
Keeping $M_4$ fixes the quartic term but leaves $x^6/16$ as the leading residual. Using $J$ with $q$ instead gives
\[
 h(x)-\tfrac32 f(x)+\tfrac14 x^2
      =\tfrac1{80}x^6+O(x^8).
\]
The entropy therefore constrains part of the higher-order cost even at the first order beyond the quartic approximation. The coefficient ratio is not an error ratio. The derivative comparison in Theorem~\ref{th:rank} controls the full functions up to the cap. A third moment supplied alongside $M_4$ changes which higher moments remain feasible.

The task matters. Keeping $\EE h(X)$ itself would give zero uncertainty for this guarantee. The following comparisons concern the value of retaining entropy or moments of the response for the same pulse. They impose no common bit precision, estimator variance or sampling law for the summaries.

\paragraph{Even the first four moments together.}
Set $\rho=0.96$, $\mu=a_1=0.48$, $q=0.3456$ and $\sin\theta=0.30$. All responses are aligned. Let $R_{34}$ be the minimax error with $M_3,M_4$ supplied jointly in addition to the baseline. Equation~\eqref{eq:ranks} compares one scalar at a time and does not settle this comparison.

\begin{proposition}[A decision missed by four moments]\label{prop:joint}
For these parameters, two equal-weight five-sector preparations agree in every polynomial moment through degree four, but their sharp entropy intervals lie on opposite sides of $d=0.10850$. Moreover
\[
 R_J<0.000108<0.00023626<R_{34}.
\]
\end{proposition}
\begin{proof}
Put $v_i=\rho(1-\cos(i\pi/5))/2$ for $i=0,\ldots,5$. Use the two lists
\begin{align*}
 E&=(v_0,v_2,v_2,v_4,v_4),\\
 O&=(v_1,v_1,v_3,v_3,v_5).
\end{align*}
For every polynomial $P$ of degree at most four, the ten-point sum of $(-1)^iP(\rho(1-\cos(i\pi/5))/2)$ vanishes. Its Fourier modes have frequencies $5+k$ with $|k|\le4$, none divisible by ten. Folding at $i=5$ gives equality of the two averages. Equivalently, the signed masses are proportional to the alternating barycentric weights on a cosine grid \cite{Berrut}. The common first four moments are
\[
 (0.48,\ 0.3456,\ 0.27648,\ 0.2322432).
\]
The common information includes only a bound on the maximum. For $H=-Z$, give each listed label probability $1/5$ and prepare the conditional qubit state
\[
 \tfrac12(\id+v_i X+\sqrt{1-v_i^2}\,Z)
\]
with $X,Z$ now Pauli operators. Its Bloch vector has unit length. The same rotation about $Y$ in every sector attains the respective guaranteed gains on these two preparations by Theorem~\ref{th:robust}.

Write $j(\lambda)=\EE_\lambda f$. Two rational node choices suffice for strict decisions.
\begin{align*}
 j(E)&<0.202590<j(U_{0.59}),\\
 j(O)&>0.205912>j(L_{0.19}),\\
 G(U_{0.59})&<0.10845,\qquad G(L_{0.19})>0.10853 .
\end{align*}
Monotonicity of the respective upper and lower paths gives the assertion. Direct substitution gives $G(E)<0.108268153$ and $G(O)>0.108740685$, so half their difference exceeds $0.00023626$. No function of the shared four moments can do better on both.

For a bound on $R_J$ independent of the computed optimum, take the lower tangent at $\ell=0.19164$ and the upper tangent at $z=0.53656$. At either node $w$ on a path $\lambda_w$, the tangent has slope $(dG/dw)/(dj/dw)$ and passes through $(j,G)$ there. Half their vertical separation at $j_{\min}$ and $j_{\max}$ is less than $0.00010700$ and $0.00010703$, respectively. Their difference is affine, so these two checks bound the entire width. Appendix~\ref{app:scalar} describes interval checks of the strict comparisons.
\end{proof}

For the specified moments and cap, even the best nonlinear reconstruction from the two higher moments has a larger worst-case absolute error than reconstruction from $J$. This statement compares worst cases over $\mathcal D$. It gives neither a pointwise inclusion of the two types of gain interval nor a ranking at a fixed shot budget. We next quantify the error and examine both directions of decision reversal.

\subsection{Keeping both higher moments}
\label{sec:jointrecovery}
Let $I_{34}$ and $R_{34}$ use the vector $Y=(M_3,M_4)$ in place of $y_T$ in the definitions above. When we restrict the model to $K$ equal weights, we will say so explicitly. In that case we only use the extreme attainable values, since the intermediate values need not follow by mixing.

\begin{theorem}[Joint recovery at a fixed baseline]\label{th:score}
Under the baseline assumptions of Theorem~\ref{th:rank}, with arbitrary magnitude laws and free sign splitting,
\begin{align}
 0<R_{34}&<R_4,\notag\\
 R_{34}&=\min_{(\alpha,\beta)\ne(0,0)}
 R_{\alpha X^3+\beta X^4}.
 \label{eq:onescore}
\end{align}
The minimum permits signed coefficients chosen for that baseline. Every minimizing score has a third derivative that changes sign in $(0,\rho)$. An affine function of one such score attains the optimum.
\end{theorem}

\begin{proof}
For each $Y$, the midpoint of its attainable gains achieves the smallest maximum error on that set. Thus $2R_{34}$ is the largest gain difference between two laws with equal $Y$. This maximum exists by compactness.

We first record why the interior assumption matters. One can place small positive masses at any prescribed finite set of interior nodes. After their removal and renormalization the residual first two moments still satisfy the strict feasibility inequalities, so a residual law exists. Place such masses at six distinct nodes. Their fifth divided-difference weights annihilate monomials through degree four. A sufficiently small perturbation in either direction by those weights preserves positivity and changes the guarantee, since
\begin{equation}
 h^{(5)}(x)=\frac{15x(3+4x^2)}{(1-x^2)^{9/2}}>0
 \quad(0<x<\rho).
 \label{eq:fifth}
\end{equation}
This proves $R_{34}>0$.

If $R_{34}=R_4$, a maximizing pair must also realize the maximum width at a common $M_4$. Its members are the distinct lower and upper path laws for that value. If their third moments agreed, those same two laws would be the unique extremes of $M_4$ at fixed $M_3$, by the ratio argument of Theorem~\ref{th:rank}. Their fourth moments would then be different. This proves the strict upper bound.

Affine optimality for a scalar linear functional on a convex model is classical in optimal recovery \cite{Foucart}. Here the following argument identifies the score. Form the compact convex set
\[
 \mathcal C=\{(Y(\nu),G(\nu)):\nu\in\mathcal D\}.
\]
The projection of $\mathcal C$ onto the first two coordinates has interior. Indeed, use five distinct nodes with positive masses as above. Perturbing their masses with moments of degrees zero to two fixed varies the last two moments independently by invertibility of the Vandermonde matrix.

The highest point on the vertical axis in $\mathcal C-\mathcal C$ is $(0,0,2R_{34})$. A supporting normal there must have positive last component. A negative component would exclude the origin, and a zero component would contradict interiority of the projected origin. Normalize the normal to $(-\alpha,-\beta,1)$. Then the range of
\[
 G-\alpha M_3-\beta M_4
\]
has length $2R_{34}$. Its midpoint supplies the intercept. The two coefficients cannot both vanish since $R_{34}<R_4<R_0$. Conversely, knowing both moments permits any estimator based on their linear combination. This proves Eq.~\eqref{eq:onescore}.

Finally, if the third derivative of a nonzero score $T$ does not change sign, orient it as $T'''=a+bx>0$ in the interior. If $a=0$ the score is proportional to $X^4$. If $a>0$, the ratio $24x/(a+bx)$ increases strictly. Applying the interval argument to $T,X^4,h$ gives $R_T>R_4$. Neither case can attain $R_{34}$.
\end{proof}

For the baseline of Proposition~\ref{prop:joint}, the certified radii are
\begin{align}
 10^6R_J&\simeq107.007560,\notag\\
 10^6R_{34}&\simeq240.247607,\qquad
 R_{34}/R_J\simeq2.245146 .
 \label{eq:jointnum}
\end{align}
Appendix~\ref{app:jointcert} gives matching upper and lower certificates. Thus at this baseline $J$ reduces the minimax error by $55.46\%$ even relative to the best signed cubic--quartic score. This conclusion also applies to every other nonzero allowed angle at these same magnitude moments and cap. Changing $\theta$ multiplies all radii by the same relative factor in $1-\cos\theta$. Changing the signed mean at fixed feasible magnitude data only translates the gain. Our certificate for the comparison with $J$ is specific to the stated $(a_1,q,\rho)$.

\paragraph{When does the five-sector example attain the maximum?}
The pair in Proposition~\ref{prop:joint} gives $98.34\%$ of the worst joint error in $\mathcal D$. It is exactly extremal under the equal-weight restriction.

\begin{proposition}[Sharp four-moment ambiguity]\label{prop:fourmax}
At the baseline of Proposition~\ref{prop:joint},
\begin{equation}
 I_{34}(E)=I_{34}(O)=[G(E),G(O)].
 \label{eq:exacteo}
\end{equation}
The same interval is filled even if both laws must have five equal weights. More generally, use the same cosine construction with any $0<\rho<1$ and $0<\theta\le\pi/2$. Among equal-weight lists of aligned responses matching all four moments, five entries are necessary for different guarantees. With five entries, $E,O$ uniquely maximize the full gap up to exchange and permutations, even when the common moments vary between pairs. If both lists must attain $\rho$, six entries are necessary and sufficient, and the maximum at six is $5/6$ of the five-entry gap.
\end{proposition}
\begin{proof}
Interpolate $h$ by a quartic at the three distinct nodes of $E$, with double contact at its two interior nodes. The error has the sign of $x(x-v_2)^2(x-v_4)^2$ by Eq.~\eqref{eq:fifth}. The corresponding interpolant at $O$ has error of the opposite sign because its simple node is $\rho$. Expectations of the interpolants are fixed by the four moments. The two lists attain the bounds, and mixing fills the interval in $\mathcal D$.

For five equal weights, let $T_5(\cos v)=\cos(5v)$. The five roots, counted with multiplicity, of
\[
 T_5(1-2x/\rho)=s,\qquad -1\le s\le1 ,
\]
run continuously from $O$ to $E$. For $|s|<1$ there is one root between each pair of consecutive $v_i$. Only the constant coefficient varies, so Newton's identities keep the first four power sums fixed. Continuity of $G$ fills the interval.

For minimality and optimality let $D_K=K(F_1-F_2)$ as in Proposition~\ref{prop:maxgap}. Integration by parts gives orthogonality to all cubics. If a nonzero $D_K$ had fewer than four sign changes, a polynomial of degree at most three with simple roots at the separating cuts could be oriented to match its sign. This is impossible. The variation bound therefore gives $K\ge5$ and $|D_5|\le1$.

Let $p_3$ interpolate $h'$ at $v_1,\ldots,v_4$. The residual has the sign of $\prod_{i=1}^4(x-v_i)$ by Eq.~\eqref{eq:fifth}. Hence
\[
 |\Delta G|\le\frac{1-\cos\theta}{5}
     \int_0^\rho |h'(x)-p_3(x)|\,dx .
\]
For $E,O$ the staircase takes the successive values $+1,-1,+1,-1,+1$, attaining equality. Equality forces this staircase up to sign, and its ten units of variation exhaust both lists. Deleting a shared maximum and appending it back proves the last claim.
\end{proof}

\subsection{Reversing the decision at the same target}
\label{sec:reverse}
A sufficient test for strict success is that the lowest compatible guarantee exceeds $d$. Failure is certain if the highest is at most $d$. We now keep the parameters of Proposition~\ref{prop:joint}, including $d=0.10850$. In particular the common information specifies a cap, not the attained maximum. The lists below are physically realized by the same prescription for conditional pure states used there.

\begin{proposition}[Opposite decisions at equal entropy]\label{prop:reverse}
With five known equal weights there are two aligned preparations $A_*,B_*$ with identical first two moments and identical $J$ for which the first four moments uniquely determine their respective guarantees, with
\[
 G(A_*)<d<G(B_*).
\]
Over arbitrary magnitude laws there is another pair $L_*,U_*$ with the same property. For the latter pair one signed combination of $M_3,M_4$ already suffices.
\end{proposition}

\begin{proof}
\emph{Five equal weights.}
Write $b=0.625$, $n=0.575$ and define
\begin{align*}
 m&=(2.4-t)/4,\\
 s^2&=(1.728-t^2)/4-m^2,\\
 w^2&=(1.728-2b^2)/2-n^2 .
\end{align*}
Take positive square roots and set $\ell=m-s$, $u=m+s$. The lists
\begin{align*}
 A(t)&=(\ell,\ell,t,u,u),\\
 B_*&=(0,n-w,b,b,n+w)
\end{align*}
have sum $2.4$ and sum of squares $1.728$. For $0.38\le t\le0.40$, we have $0<\ell<t<u<\rho$. For $k=f,h$, differentiating both moment constraints gives
\begin{align*}
 5\frac{d}{dt}\EE_{A(t)} k(X)
  &= k'(t)-\frac{u-t}{u-\ell}k'(\ell)\\
  &\phantom{={}}-\frac{t-\ell}{u-\ell}k'(u)<0.
\end{align*}
Indeed, $k'$ is strictly convex. The entropy at the left endpoint exceeds $0.20483$ and at the right endpoint is below $0.20424$, while $0.20442<J(B_*)<0.20444$. The unique entropy match $A_*=A(t_*)$ satisfies
\[
 .39356470264782<t_*<.39356470264783 .
\]
Moreover $G(A_*)\le G(A(0.38))<0.108471$ and $G(B_*)>0.108577$.

Different moments alone would not prove decidability. For a five-entry list let $P$ be the monic polynomial with those roots. Newton's identities fix every coefficient except the constant from the first four moments. Any rival polynomial is $P+\delta$. Its derivative is unchanged. If all five roots are real, the values at the four ordered derivative roots have signs $\ge0,\le0,\ge0,\le0$, by interlacing with multiplicities.

For $A_*$ the first and last critical points are $\ell,u$, both double roots of $P$. Thus $\delta\ge0$ and $\delta\le0$. For $B_*$ the third critical point is the double root $b$, forcing $\delta\ge0$. Nonnegative roots of a monic quintic require $P(0)+\delta\le0$, and $P(0)=0$. Again $\delta=0$.

\emph{Arbitrary weights.}
Take the paths $L_\ell,U_z$ in the proof of Theorem~\ref{th:rank}. Set
\[
 u=\frac{q-a_1\ell}{a_1-\ell},\qquad z=\ell+u-\rho/2 .
\]
For $0.180\le\ell\le0.181$ both paths are feasible. As $\ell$ increases, $u,z$ increase and $J(L_\ell)-J(U_z)$ increases strictly. Its endpoint values are below $-0.0000816$ and above $0.0001915$, respectively. At the unique zero, write $L_*=L_\ell$, $U_*=U_z$. Monotonicity and the right endpoint give
\[
 G(L_*)<0.108405<d<0.108596<G(U_*).
\]
To show that one score suffices, fix these matched nodes and put
\begin{align*}
 T(x)&=x(\rho-x)(x-z)^2,\\
 P(x)&=(x-\ell)^2(x-u)^2 .
\end{align*}
Both functions are nonnegative on the support. Their sum has degree at most two since $\rho+2z=2(\ell+u)$. Thus $\EE(T+P)$ is fixed. At $U_*$, $\EE T=0$ forces support on $\{0,z,\rho\}$. At $L_*$, the score forces $\EE P=0$ and hence support on $\{\ell,u\}$. The baseline fixes all remaining weights. Up to known terms the score is $(\rho+2z)M_3-M_4$. Its third derivative changes sign at $(\rho+2z)/4$. Thus the fixed-sign hypothesis in the comparison with $J$ is essential.
\end{proof}

Figure~\ref{fig:reversal} and Table~\ref{tab:witness} compare all six preparations. At $A_*,B_*$, dropping the known five-equal-weight restriction reopens the decision for the joint moments. The second construction shows that the reverse decision survives unrestricted weights with different preparations. In both models $E,O$ show the other direction. In the five-equal-weight class the joint minimax error at this baseline is exactly $[G(O)-G(E)]/2$ by Proposition~\ref{prop:fourmax}. The corresponding entropy error is at most $R_J$ because restricting the model cannot make reconstruction harder. These are opposite answers to the same physical question under different information, even though the worst-case errors in Eq.~\eqref{eq:jointnum} are strictly ordered.

\section{Finite-record comparisons}

\subsection{Two matched preparations}
Let $H=-Z$ on a target qubit and resolve twelve orthogonal spectator labels. For each of three magnitudes $x$, include four conditional states
\begin{equation}
 \tau_{x,\epsilon,\delta}=
 \frac{\id+\epsilon x X+\delta\sqrt{1-x^2}\,Y}{2},
 \quad \epsilon,\delta=\pm1 .
 \label{eq:match}
\end{equation}
Prepare a classical mixture with weight $1/12$ for each label and its conditional qubit. We use upright $\mathrm L,\mathrm R$ for the two preparations and italic $L$ for the level budget. Compare the triples
\begin{align*}
 \mathrm{L}&=(0,0.72,0.72),&
 \mathrm{R}&=(0.24,0.24,0.96).
\end{align*}
Repeated magnitudes occupy distinct labels. Both joint states have twelve nonzero eigenvalues $1/12$. Both target marginals are maximally mixed, and dephasing the target in the energy basis gives $\id/24$. Thus $C_Z=\ln 2$ and all energy populations agree. The sector weights, $A=0.48$, $Q=0.3456$, the squared Euclidean gradient norm $Q/12$, and the optimized energy gain $0.48$ agree as well. The unconditional slope vanishes.

\par\medskip\noindent\begin{minipage}{\linewidth}\captionsetup{type=table}
\centering\footnotesize
\caption{Optimal pointwise exponents in nats per preparation. S, T and G certify a slope using signs, ternary and graded controls. For $a>0$, H validates the fixed aligned sign pulse, C optimizes under the same cap $\tau=\arcsin a$, and D allows up to $\pi/2$. The last three certify $d=h(a)$. At zero we give the strict-improvement limit for D. The prescription $\tau=\arcsin a$ would force zero action there.}\label{tab:rates}
\setlength{\tabcolsep}{1.8pt}
\begin{tabular}{@{}ccrrrrrr@{}}
\toprule
Law & $a$ & S & T & G & H & C & D\\
\midrule
$\mathrm{L}$ & 0 & .120090 & .192122 & .192122 & --- & --- & .192122\\
$\mathrm{R}$ & 0 & .120090 & .198369 & .217758 & --- & --- & .217758\\
$\mathrm{L}$ & .10 & .076954 & .126244 & .126244 & .078688 & .136852 & .137951\\
$\mathrm{R}$ & .10 & .076954 & .108254 & .127643 & .079884 & .156105 & .163186\\
$\mathrm{L}$ & .30 & .018676 & .032108 & .032108 & .021235 & .053097 & .055441\\
$\mathrm{R}$ & .30 & .018676 & .018676 & .018676 & .023077 & .059177 & .077020\\
$\mathrm{L}$ & .40 & .003915 & .006848 & .006848 & .005579 & .024625 & .026893\\
$\mathrm{R}$ & .40 & .003915 & .003915 & .003915 & .006884 & .026091 & .044722\\
\bottomrule
\end{tabular}
\end{minipage}\par\medskip

The best quadratic threshold exponent at zero tolerance is $0.184456$ for both laws. Their robust gains $F$ are $0.204017$ and $0.259485$. Table~\ref{tab:rates} separates three effects. First, $\mathrm{L}$ needs only on/off selection at every active tolerance. For $\mathrm{R}$ the ternary optimum at zero tolerance uses just the largest magnitude. Full evidence needs the speed ratios $(1/4,1/4,1)$ with the appropriate signs. Its slope is $0.36$, compared with $0.48$ at maximum speed. Enforcing $s=0.40$ and $0.44$ lowers the best rate from $0.217758$ to $0.196589$ and $0.151545$ respectively (Fig.~\ref{fig:frontier}).

Second, for $\mathrm{R}$ the sign control suffices at $a\ge0.24/(1-0.48\cdot0.24)\simeq0.271248$ within the active range. Thus the ordering of the two graded rates reverses (Fig.~\ref{fig:margin}). Neither of the two largest tolerances in Table~\ref{tab:rates} demonstrates a benefit of continuous speeds over ternary control. Third, the direct gain criterion can favor $\mathrm{R}$ even where the slope criterion favors $\mathrm{L}$. Indeed $F\ge h(A)$ by Jensen's inequality, so the null $F\le h(a)$ is contained in $A\le a$.

At $a=0.30$, one speed attains the full slope rate on $\mathrm{R}$. For the same state, both C and D require two nonzero angle magnitudes for their respective full energy rates by Corollary~\ref{cor:countangles}. H and S use the very same aligned angles. The difference between their rates is solely the use of the fine labels in validation. Repeated aligned magnitudes in this table may be collapsed for the singleton projections by convexity and symmetry within equal-magnitude classes. We keep all twelve labels in the shot experiments.

\paragraph{A decision that the second moment leaves open.}
Orient the sectors by their known signs $\epsilon$ and prescribe the same magnitude $\theta=\arcsin(0.30)$ in all sectors. Here we ask a population question at $d=0.108$, independently of the choice $d=h(a)$ used in the shot comparisons. Use the common bound $\rho=0.96$. The signed group mean, $Q$, $A$, weights and sign convention coincide. From Eq.~\eqref{eq:qrange} the common interval for $G_\phi$ is $[0.106739,0.110376]$. A stronger observer imposes the known mean magnitude $A$ as well. Proposition~\ref{prop:knownA} gives $t_0=0.72$ and $s_0=0.24$. The sharp common interval is then $[0.107336,0.109891]$ to six decimals. The two preparations themselves attain its endpoints, even with the twelve specified weights. The maximum of $\mathrm L$ is $0.72$, so $0.96$ here is a shared support bound. No function of these shared data can decide the strict inequality for both laws.

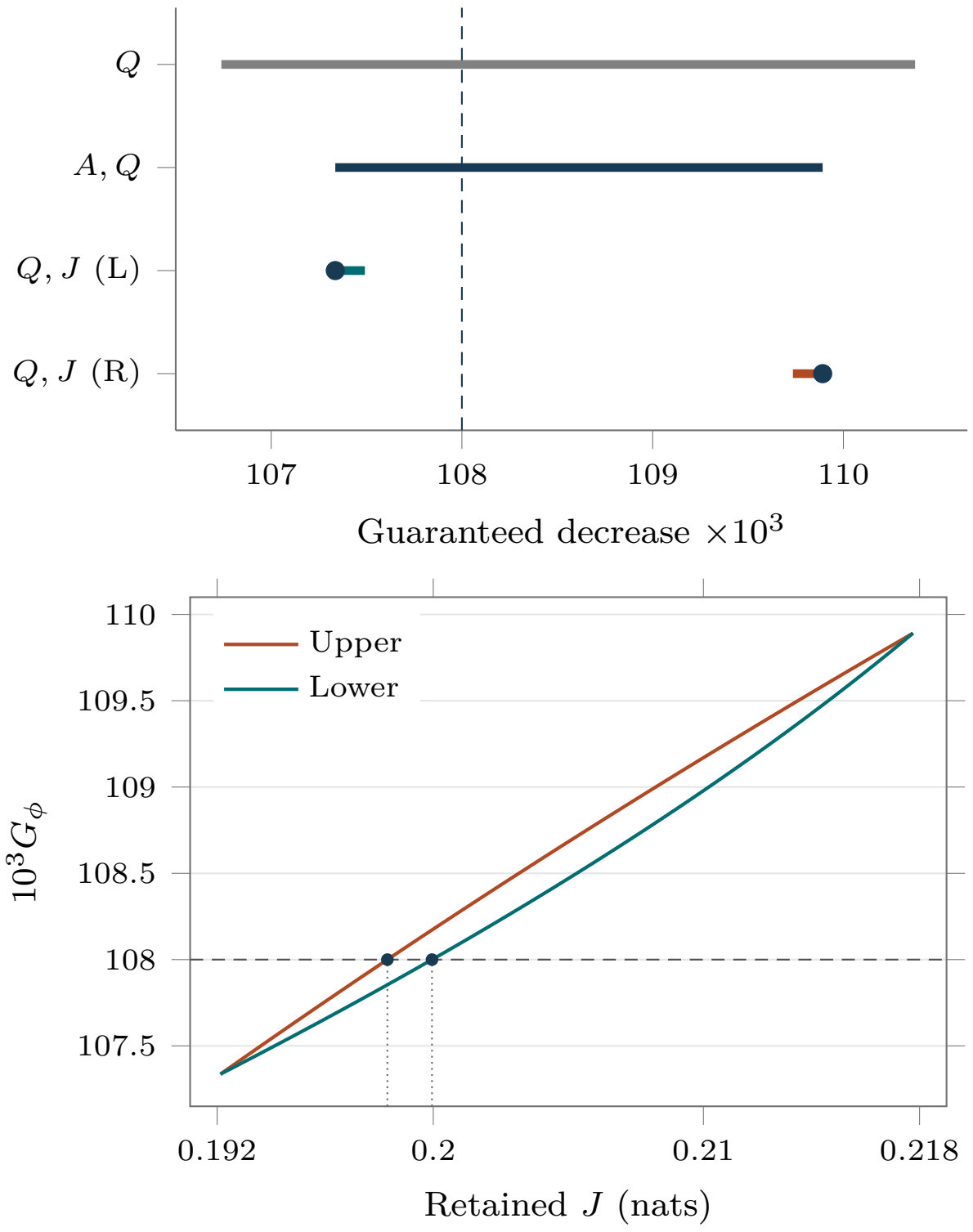
\begin{figure}[!htbp]
\centering
\begin{tikzpicture}
\begin{axis}[paperplot,height=5.00cm,width=.98\linewidth,xmin=106.50,xmax=110.65,
xminorticks=false,xtick={107,108,109,110},xlabel={Guaranteed decrease $\times 10^3$},
ymin=.45,ymax=4.55,ytick={1,2,3,4},yticklabels={{$Q,J$ (R)},{$Q,J$ (L)},{$A,Q$},{$Q$}},ymajorgrids=false,
axis y line*=left,axis x line*=bottom,clip=false]
\addplot[ink,densely dashed,mark=none] coordinates {(108,.45) (108,4.55)};
\addplot[black!50,line width=2.0pt,mark=none] coordinates {(106.7391199,4) (110.3756170,4)};
\addplot[ink,line width=2.0pt,mark=none] coordinates {(107.3364008,3) (109.8912758,3)};
\addplot[ocean,line width=2.0pt,mark=none] coordinates {(107.3364008,2) (107.4916220,2)};
\addplot[only marks,mark=*,mark size=2.0pt,ink] coordinates {(107.3364008,2)};
\addplot[brick,line width=2.0pt,mark=none] coordinates {(109.7352124,1) (109.8912758,1)};
\addplot[only marks,mark=*,mark size=2.0pt,ink] coordinates {(109.8912758,1)};
\end{axis}
\end{tikzpicture}
\par\smallskip
\begin{tikzpicture}
\begin{axis}[paperplot,width=.945\linewidth,height=5.7cm,
xlabel={Retained $J$ (nats)},ylabel={$10^3 G_\phi$},
xmin=.191,xmax=.219,ymin=107.15,ymax=110.10,xtick={.192,.20,.21,.218},
xticklabel style={/pgf/number format/fixed,/pgf/number format/precision=3},
ytick={107.5,108,108.5,109,109.5,110},legend pos=north west]
\addplot[black!68,densely dashed,mark=none,forget plot] coordinates {(.191,108) (.219,108)};
\addplot[black!58,densely dotted,mark=none,forget plot] coordinates {(0.1983018497,107.15) (0.1983018497,108)};
\addplot[black!58,densely dotted,mark=none,forget plot] coordinates {(0.1999537437,107.15) (0.1999537437,108)};
\addplot[brick,thick,mark=none] coordinates {(0.1921224637,107.33640078) (0.1924429086,107.37164989) (0.1927633535,107.40680540) (0.1930837985,107.44186765) (0.1934042434,107.47683703) (0.1937246883,107.51171389) (0.1940451333,107.54649858) (0.1943655782,107.58119148) (0.1946860231,107.61579294) (0.1950064681,107.65030331) (0.1953269130,107.68472296) (0.1956473579,107.71905224) (0.1959678029,107.75329151) (0.1962882478,107.78744112) (0.1966086927,107.82150142) (0.1969291377,107.85547279) (0.1972495826,107.88935555) (0.1975700276,107.92315008) (0.1978904725,107.95685673) (0.1982109174,107.99047584) (0.1983018497,108.00000000) (0.1985313624,108.02400778) (0.1988518073,108.05745290) (0.1991722522,108.09081155) (0.1994926972,108.12408409) (0.1998131421,108.15727088) (0.1999537437,108.17180527) (0.2001335870,108.19037227) (0.2004540320,108.22338862) (0.2007744769,108.25632028) (0.2010949218,108.28916763) (0.2014153668,108.32193101) (0.2017358117,108.35461079) (0.2020562566,108.38720733) (0.2023767016,108.41972100) (0.2026971465,108.45215216) (0.2030175914,108.48450119) (0.2033380364,108.51676846) (0.2036584813,108.54895433) (0.2039789262,108.58105919) (0.2042993712,108.61308341) (0.2046198161,108.64502738) (0.2049402610,108.67689148) (0.2052607060,108.70867609) (0.2055811509,108.74038163) (0.2059015958,108.77200847) (0.2062220408,108.80355703) (0.2065424857,108.83502770) (0.2068629307,108.86642091) (0.2071833756,108.89773706) (0.2075038205,108.92897658) (0.2078242655,108.96013991) (0.2081447104,108.99122746) (0.2084651553,109.02223970) (0.2087856003,109.05317707) (0.2091060452,109.08404003) (0.2094264901,109.11482905) (0.2097469351,109.14554461) (0.2100673800,109.17618719) (0.2103878249,109.20675730) (0.2107082699,109.23725545) (0.2110287148,109.26768216) (0.2113491597,109.29803798) (0.2116696047,109.32832344) (0.2119900496,109.35853913) (0.2123104945,109.38868563) (0.2126309395,109.41876355) (0.2129513844,109.44877350) (0.2132718293,109.47871613) (0.2135922743,109.50859212) (0.2139127192,109.53840215) (0.2142331641,109.56814695) (0.2145536091,109.59782726) (0.2148740540,109.62744387) (0.2151944989,109.65699760) (0.2155149439,109.68648929) (0.2158353888,109.71591986) (0.2161558338,109.74529022) (0.2164762787,109.77460139) (0.2167967236,109.80385439) (0.2171171686,109.83305034) (0.2174376135,109.86219040) (0.2177580584,109.89127582)};
\addlegendentry{Upper}
\addplot[ocean,thick,mark=none] coordinates {(0.1921224637,107.33640078) (0.1924429086,107.36227094) (0.1927633535,107.38823795) (0.1930837985,107.41430354) (0.1934042434,107.44046945) (0.1937246883,107.46673735) (0.1940451333,107.49310892) (0.1943655782,107.51958585) (0.1946860231,107.54616977) (0.1950064681,107.57286236) (0.1953269130,107.59966525) (0.1956473579,107.62658012) (0.1959678029,107.65360863) (0.1962882478,107.68075244) (0.1966086927,107.70801325) (0.1969291377,107.73539275) (0.1972495826,107.76289267) (0.1975700276,107.79051472) (0.1978904725,107.81826068) (0.1982109174,107.84613231) (0.1983018497,107.85406455) (0.1985313624,107.87413143) (0.1988518073,107.90225986) (0.1991722522,107.93051947) (0.1994926972,107.95891214) (0.1998131421,107.98743980) (0.1999537437,108.00000000) (0.2001335870,108.01610442) (0.2004540320,108.04490800) (0.2007744769,108.07385256) (0.2010949218,108.10294020) (0.2014153668,108.13217303) (0.2017358117,108.16155324) (0.2020562566,108.19108303) (0.2023767016,108.22076469) (0.2026971465,108.25060053) (0.2030175914,108.28059294) (0.2033380364,108.31074436) (0.2036584813,108.34105728) (0.2039789262,108.37153428) (0.2042993712,108.40217798) (0.2046198161,108.43299109) (0.2049402610,108.46397640) (0.2052607060,108.49513674) (0.2055811509,108.52647506) (0.2059015958,108.55799438) (0.2062220408,108.58969780) (0.2065424857,108.62158854) (0.2068629307,108.65366987) (0.2071833756,108.68594521) (0.2075038205,108.71841807) (0.2078242655,108.75109205) (0.2081447104,108.78397090) (0.2084651553,108.81705847) (0.2087856003,108.85035876) (0.2091060452,108.88387589) (0.2094264901,108.91761413) (0.2097469351,108.95157789) (0.2100673800,108.98577175) (0.2103878249,109.02020047) (0.2107082699,109.05486894) (0.2110287148,109.08978229) (0.2113491597,109.12494582) (0.2116696047,109.16036503) (0.2119900496,109.19604566) (0.2123104945,109.23199366) (0.2126309395,109.26821524) (0.2129513844,109.30471687) (0.2132718293,109.34150530) (0.2135922743,109.37858757) (0.2139127192,109.41597103) (0.2142331641,109.45366337) (0.2145536091,109.49167263) (0.2148740540,109.53000724) (0.2151944989,109.56867602) (0.2155149439,109.60768824) (0.2158353888,109.64705364) (0.2161558338,109.68678245) (0.2164762787,109.72688543) (0.2167967236,109.76737394) (0.2171171686,109.80825995) (0.2174376135,109.84955612) (0.2177580584,109.89127582)};
\addlegendentry{Lower}
\addplot[ink,only marks,mark=*,mark size=1.25pt,forget plot] coordinates {(0.1983018497,108) (0.1999537437,108)};
\end{axis}
\end{tikzpicture}
\caption{One prescribed pulse. Top, all rows use $\mu=0.48$ in the linear term and the support cap $0.96$. Labels list the constraints on the nonlinear cost. The $Q$ and $Q,J$ rows optimize over laws of $U$. The $A,Q$ row also enforces $\EE\sqrt U=A$. Dots show the full-law guarantees. Adding $A$ to the $Q,J$ rows reduces each to its dot in this example. Fixed weights can further constrain other examples. Bottom, sharp bounds as $J$ varies with both $A,Q$ fixed and weights free. Dots locate the two target crossings. Dashed lines mark $d=0.108$. Both panels describe population uncertainty.}
\label{fig:moments}
\end{figure}

Retaining $J=0.192122$ or $0.217758$, respectively, and using Eq.~\eqref{eq:twosummary} gives
\begin{align*}
 \mathrm L:\ & [0.107336,0.107492],\\
 \mathrm R:\ & [0.109735,0.109891].
\end{align*}
The intervals decide the question without access to individual bias magnitudes (Fig.~\ref{fig:moments}). For these two entropy values, imposing $A$ as well collapses each interval to its corresponding endpoint. Indeed, their entropies are the unique minimum and maximum over the magnitude laws with the shared $A,Q$ and support cap. The fixed-pulse exponent at $d=0.108$ is zero for $\mathrm L$ and $2.225825\times10^{-5}$ nats per shot for $\mathrm R$, computed by projecting onto $G_\phi\le0.108$. A decision that is unambiguous at the population level can still be expensive to verify. The realized decrease on the prepared states is $0.144$ for \emph{both}, since all their $Z$ components vanish. The separation concerns the guarantee over states compatible with the fixed readout.

We can quantify what $J$ contributes throughout the family with $\mu=A=0.48$, $Q=0.3456$, $\rho=0.96$ and free sign splitting over arbitrary magnitude laws. For $d=0.108$ the two entropy thresholds in nats are
\begin{align*}
 j_{\rm f}&\simeq0.19830184966,&
 j_{\rm s}&\simeq0.19995374373.
\end{align*}
The laws can disagree about strict success exactly for $j_{\rm f}<J\le j_{\rm s}$. The worst-case absolute errors are $R_0\simeq0.00127743752$ and $R_J\simeq0.00010700756$. The latter occurs at $j\simeq0.20587323309$. The factor $R_0/R_J\simeq11.94$ is specific to this moment pair and support cap. It quantifies reconstruction of a guarantee from exact summaries, with no implication for the number of shots.

For this family the optimal affine rule from Eq.~\eqref{eq:affine} is approximately
\[
 \widehat G_J(j)=0.0883639436702+0.0985959213443\,j .
\]
The fourth-moment error is $3.743$ times the entropy error, versus $4.993$ for the third moment. Joint retention reduces the factor to $2.245$ (Appendix~\ref{app:jointcert}). With the other inputs exact, even a deterministic entropy error of $0.0029$ nats leaves the affine error bound below the exact fourth-moment minimax error. Figure~\ref{fig:nesting} and Table~\ref{tab:risk} show the comparison. The same separation of population decisions may be costly to observe. At 80\% acceptance and 5\% maximum false acceptance, certifying this fixed pulse on R requires at least 85,652 shots (Table~\ref{tab:cost}).

This decision persists away from the extremizers. Mix each magnitude distribution with $5\%$ of the other, retaining $A,Q$ and the support bound. The resulting laws can each use 60 equal-weight magnitude labels. To retain four sign copies per label one can expand them as in Eq.~\eqref{eq:match}. The intervals using $Q,J$ are approximately $[0.107440,0.107616]$ and $[0.109593,0.109775]$. With $A,Q,J$ the sharp intervals for unrestricted weights are $[0.107440,0.107477]$ and $[0.109727,0.109775]$ to six decimals. Both comparisons still decide the target.

\paragraph{A fourth speed level.} For a test with four distinct magnitudes, take $0.12$, $0.34$, $0.62$ and $0.84$ with equal weight, expanding the signs as in Eq.~\eqref{eq:match}. In order of increasing speed count $L$, we obtain the following rates.
{\small\setlength{\arraycolsep}{3pt}
\[
\begin{array}{c|rrrr}
a & L=1 & L=2 & L=3 & L=4\\ \hline
0 & .148683&.163640&.170068&.171872\\
.10 &.090530&.097944&.099749&.099749
\end{array}
\]}
Clipping eliminates the need for a fourth level at $a=0.10$.

\par\medskip\noindent\begin{minipage}{\linewidth}\captionsetup{type=figure}
\centering
\begin{tikzpicture}
\begin{axis}[paperplot,xlabel={Required operating slope $s$},ylabel={Rate (nats/shot)},xmin=.32,xmax=.48,ymin=.03,ymax=.23,xtick={.32,.36,.40,.44,.48},legend style={at={(0.5,1.02)},anchor=south,legend columns=3}]
\addplot+[ocean,solid,mark=none,thick] coordinates {(0.32,0.217758058) (0.322,0.217758058) (0.324,0.217758058) (0.326,0.217758058) (0.328,0.217758058) (0.33,0.217758058) (0.332,0.217758058) (0.334,0.217758058) (0.336,0.217758058) (0.338,0.217758058) (0.34,0.217758058) (0.342,0.217758058) (0.344,0.217758058) (0.346,0.217758058) (0.348,0.217758058) (0.35,0.217758058) (0.352,0.217758058) (0.354,0.217758058) (0.356,0.217758058) (0.358,0.217758058) (0.36,0.217758058) (0.362,0.217707502) (0.364,0.217555228) (0.366,0.217300301) (0.368,0.216941751) (0.37,0.216478583) (0.372,0.215909795) (0.374,0.215234393) (0.376,0.214451414) (0.378,0.213559958) (0.38,0.212559227) (0.382,0.211448572) (0.384,0.210227559) (0.386,0.208896043) (0.388,0.207454275) (0.39,0.205903022) (0.392,0.204243719) (0.394,0.20247865) (0.396,0.200611152) (0.398,0.19864584) (0.4,0.196588815) (0.402,0.194447826) (0.404,0.192232338) (0.406,0.189953419) (0.408,0.18762344) (0.41,0.185255558) (0.412,0.182863078) (0.414,0.180458788) (0.416,0.178054411) (0.418,0.175660239) (0.42,0.173284961) (0.422,0.170935672) (0.424,0.168617992) (0.426,0.166336239) (0.428,0.164093628) (0.43,0.161892465) (0.432,0.159734313) (0.434,0.157620143) (0.436,0.155550454) (0.438,0.153525376) (0.44,0.15154475) (0.442,0.149608191) (0.444,0.147715145) (0.446,0.145864928) (0.448,0.144056756) (0.45,0.142289776) (0.452,0.140563087) (0.454,0.138875751) (0.456,0.137226813) (0.458,0.135615304) (0.46,0.134040258) (0.462,0.13250071) (0.464,0.130995706) (0.466,0.129524305) (0.468,0.128085583) (0.47,0.126678634) (0.472,0.125302573) (0.474,0.123956536) (0.476,0.122639681) (0.478,0.121351189) (0.48,0.120090263)};
\addlegendentry{$a=0$}
\addplot+[brick,dashed,mark=none,thick] coordinates {(0.32,0.127643011) (0.322,0.127643011) (0.324,0.127643011) (0.326,0.127643011) (0.328,0.127643011) (0.33,0.127643011) (0.332,0.127643011) (0.334,0.127643011) (0.336,0.127643011) (0.338,0.127643011) (0.34,0.127643011) (0.342,0.127643011) (0.344,0.127643011) (0.346,0.127643011) (0.348,0.127643011) (0.35,0.127643011) (0.352,0.127643011) (0.354,0.127643011) (0.356,0.127643011) (0.358,0.127643011) (0.36,0.127643011) (0.362,0.127642975) (0.364,0.127596324) (0.366,0.12746178) (0.368,0.127240053) (0.37,0.126932119) (0.372,0.126539277) (0.374,0.126063209) (0.376,0.12550605) (0.378,0.124870458) (0.38,0.124159673) (0.382,0.123377576) (0.384,0.122528712) (0.386,0.121618287) (0.388,0.120652111) (0.39,0.119636498) (0.392,0.118578112) (0.394,0.11748378) (0.396,0.116360284) (0.398,0.115214173) (0.4,0.114051596) (0.402,0.112878184) (0.404,0.11169898) (0.406,0.110518408) (0.408,0.109340291) (0.41,0.108167874) (0.412,0.107003883) (0.414,0.105850574) (0.416,0.104709794) (0.418,0.103583032) (0.42,0.102471477) (0.422,0.101376056) (0.424,0.100297478) (0.426,0.099236268) (0.428,0.098192796) (0.43,0.097167303) (0.432,0.0961599224) (0.434,0.0951706978) (0.436,0.0941995987) (0.438,0.0932465332) (0.44,0.0923113593) (0.442,0.0913938937) (0.444,0.0904939196) (0.446,0.0896111934) (0.448,0.08874545) (0.45,0.0878964077) (0.452,0.0870637718) (0.454,0.086247238) (0.456,0.0854464953) (0.458,0.084661228) (0.46,0.0838911181) (0.462,0.0831358465) (0.464,0.0823950946) (0.466,0.0816685456) (0.468,0.0809558851) (0.47,0.0802568019) (0.472,0.079570989) (0.474,0.0788981439) (0.476,0.0782379687) (0.478,0.0775901712) (0.48,0.0769544644)};
\addlegendentry{$a=0.10$}
\addplot+[ink,densely dotted,mark=none,thick] coordinates {(0.32,0.0537719388) (0.322,0.0537719388) (0.324,0.0537719388) (0.326,0.0537719388) (0.328,0.0537719388) (0.33,0.0537719388) (0.332,0.0537719388) (0.334,0.0537719388) (0.336,0.0537719388) (0.338,0.0537719388) (0.34,0.0537719388) (0.342,0.0537719388) (0.344,0.0537719388) (0.346,0.0537719388) (0.348,0.0537719388) (0.35,0.0537719388) (0.352,0.0537719388) (0.354,0.0537719388) (0.356,0.0537719388) (0.358,0.0537719388) (0.36,0.0537719388) (0.362,0.0537719388) (0.364,0.0537719388) (0.366,0.0537719388) (0.368,0.0537719388) (0.37,0.0537719388) (0.372,0.0537719388) (0.374,0.0537719388) (0.376,0.0537719388) (0.378,0.0537718851) (0.38,0.0537557025) (0.382,0.0537123238) (0.384,0.0536440776) (0.386,0.0535531913) (0.388,0.0534417787) (0.39,0.053311833) (0.392,0.0531652223) (0.394,0.0530036885) (0.396,0.0528288485) (0.398,0.0526421974) (0.4,0.0524451124) (0.402,0.0522388591) (0.404,0.0520245968) (0.406,0.0518033853) (0.408,0.0515761915) (0.41,0.0513438958) (0.412,0.0511072989) (0.414,0.0508671273) (0.416,0.05062404) (0.418,0.0503786333) (0.42,0.0501314468) (0.422,0.0498829675) (0.424,0.0496336348) (0.426,0.0493838446) (0.428,0.049133953) (0.43,0.04888428) (0.432,0.0486351125) (0.434,0.0483867075) (0.436,0.0481392946) (0.438,0.0478930788) (0.44,0.0476482423) (0.442,0.047404947) (0.444,0.047163336) (0.446,0.0469235355) (0.448,0.0466856565) (0.45,0.0464497959) (0.452,0.0462160379) (0.454,0.0459844553) (0.456,0.0457551106) (0.458,0.0455280565) (0.46,0.0453033376) (0.462,0.0450809903) (0.464,0.0448610443) (0.466,0.0446435227) (0.468,0.0444284432) (0.47,0.044215818) (0.472,0.0440056548) (0.474,0.0437979569) (0.476,0.043592724) (0.478,0.0433899522) (0.48,0.0431896347)};
\addlegendentry{$a=0.20$}
\end{axis}
\end{tikzpicture}
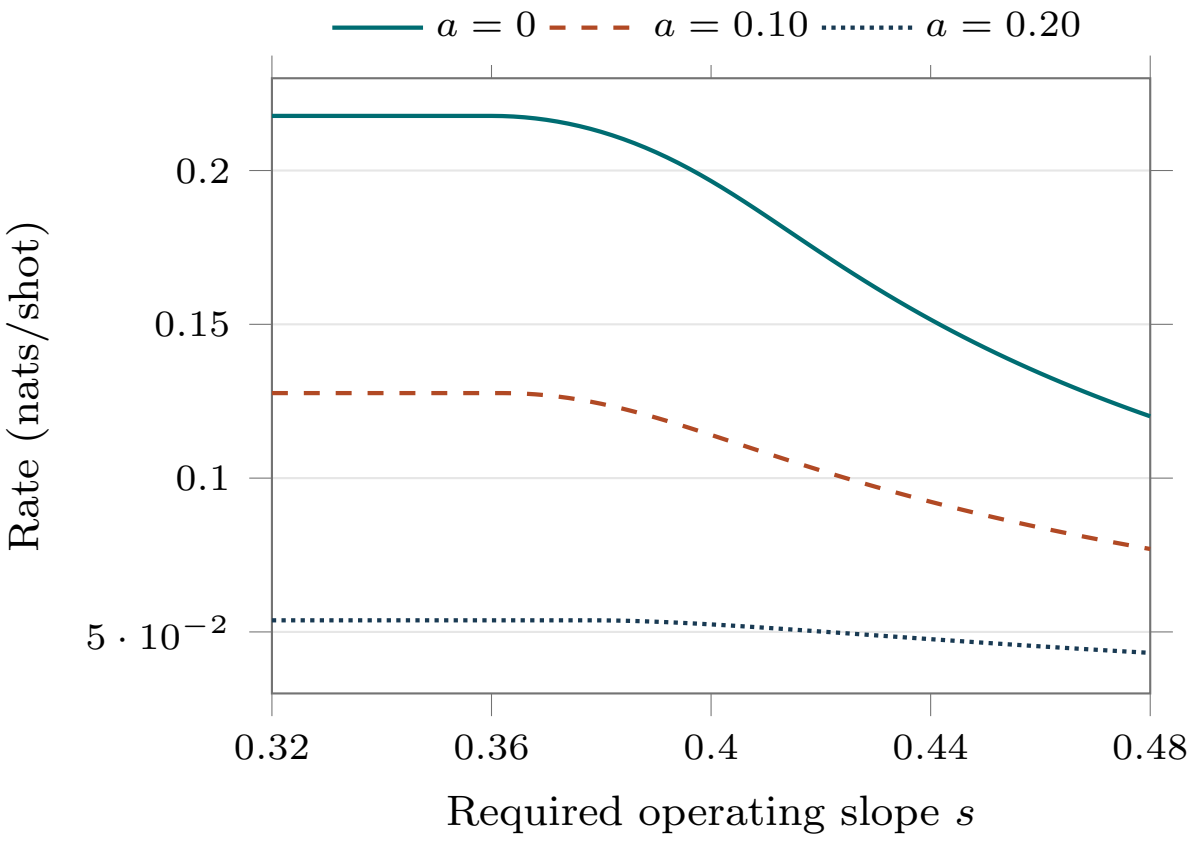
\caption{Best exponent at a required operating slope for preparation $\mathrm{R}$. The target $s$ concerns performance at the chosen state. The tolerance $a$ defines a wrong recommendation under any state. Raising $s$ first leaves the rate unchanged, then forces a loss.}\label{fig:frontier}
\end{minipage}\par\medskip

\par\medskip\noindent\begin{minipage}{\linewidth}\captionsetup{type=figure}
\centering
\begin{tikzpicture}
\begin{axis}[paperplot,xlabel={Required slope $a$},ylabel={Exponent (nats/shot)},xmin=0,xmax=.48,ymin=0,ymax=.23,xtick={0,.1,.2,.3,.4},legend pos=north east]
\addplot+[ocean,solid,mark=none,thick] coordinates {(0,0.192122464) (0.006,0.187824772) (0.012,0.183571595) (0.018,0.179362791) (0.024,0.175198231) (0.03,0.171077799) (0.036,0.167001392) (0.042,0.162968918) (0.048,0.158980302) (0.054,0.155035477) (0.06,0.151134394) (0.066,0.147277014) (0.072,0.143463312) (0.078,0.139693277) (0.084,0.13596691) (0.09,0.132284228) (0.096,0.128645259) (0.102,0.125050045) (0.108,0.121498644) (0.114,0.117991127) (0.12,0.114527577) (0.126,0.111108095) (0.132,0.107732793) (0.138,0.104401799) (0.144,0.101115257) (0.15,0.097873323) (0.156,0.0946761704) (0.162,0.0915239868) (0.168,0.0884169753) (0.174,0.0853553544) (0.18,0.0823393586) (0.186,0.0793692379) (0.192,0.0764452587) (0.198,0.0735677033) (0.204,0.0707368706) (0.21,0.067953076) (0.216,0.0652166515) (0.222,0.0625279464) (0.228,0.0598873265) (0.234,0.0572951752) (0.24,0.0547518933) (0.246,0.052257899) (0.252,0.0498136283) (0.258,0.0474195349) (0.264,0.0450760906) (0.27,0.0427837854) (0.276,0.0405431274) (0.282,0.0383546432) (0.288,0.0362188778) (0.294,0.0341363951) (0.3,0.0321077776) (0.306,0.0301336265) (0.312,0.0282145624) (0.318,0.0263512248) (0.324,0.0245442724) (0.33,0.0227943835) (0.336,0.0211022558) (0.342,0.0194686065) (0.348,0.0178941731) (0.354,0.0163797127) (0.36,0.0149260027) (0.366,0.0135338411) (0.372,0.0122040463) (0.378,0.010937458) (0.384,0.00973493679) (0.39,0.00859736509) (0.396,0.00752564723) (0.402,0.00652071003) (0.408,0.0055835032) (0.414,0.00471499997) (0.42,0.00391619765) (0.426,0.00318811836) (0.432,0.00253180979) (0.438,0.00194834602) (0.444,0.00143882848) (0.45,0.00100438697) (0.456,0.000646180785) (0.462,0.000365399957) (0.468,0.000163266592) (0.474,4.10363425e-05) (0.48,0)};
\addlegendentry{$\mathrm{L}$}
\addplot+[brick,dashed,mark=none,thick] coordinates {(0,0.217758058) (0.006,0.212018867) (0.012,0.206321254) (0.018,0.200665187) (0.024,0.195050679) (0.03,0.189477792) (0.036,0.183946639) (0.042,0.178457392) (0.048,0.173010291) (0.054,0.167605649) (0.06,0.16224386) (0.066,0.156925415) (0.072,0.151650914) (0.078,0.146421079) (0.084,0.141236775) (0.09,0.136099031) (0.096,0.131009069) (0.102,0.125968336) (0.108,0.120978537) (0.114,0.116041689) (0.12,0.111160169) (0.126,0.106336783) (0.132,0.10157484) (0.138,0.0968782375) (0.144,0.0922515621) (0.15,0.0877001912) (0.156,0.0832303953) (0.162,0.0788494245) (0.168,0.0745655559) (0.174,0.0703880727) (0.18,0.0663271414) (0.186,0.062393559) (0.192,0.0585983659) (0.198,0.0549523576) (0.204,0.0514655649) (0.21,0.0481467937) (0.216,0.0450033016) (0.222,0.0420406476) (0.228,0.0392627073) (0.234,0.0366718114) (0.24,0.0342689564) (0.246,0.0320540417) (0.252,0.0300261015) (0.258,0.0281835136) (0.264,0.0265241769) (0.27,0.0250456579) (0.276,0.0237005371) (0.282,0.0223927427) (0.288,0.0211193145) (0.294,0.0198804091) (0.3,0.0186761931) (0.306,0.0175068434) (0.312,0.0163725471) (0.318,0.0152735022) (0.324,0.0142099176) (0.33,0.0131820135) (0.336,0.0121900215) (0.342,0.0112341853) (0.348,0.0103147606) (0.354,0.00943201586) (0.36,0.0085862323) (0.366,0.00777770456) (0.372,0.007006741) (0.378,0.00627366413) (0.384,0.00557881112) (0.39,0.00492253421) (0.396,0.00430520129) (0.402,0.00372719636) (0.408,0.00318892017) (0.414,0.00269079074) (0.42,0.00223324405) (0.426,0.00181673465) (0.432,0.00144173638) (0.438,0.00110874311) (0.444,0.00081826951) (0.45,0.000570851865) (0.456,0.000367048948) (0.462,0.000207442939) (0.468,9.26403927e-05) (0.474,2.32732644e-05) (0.48,0)};
\addlegendentry{$\mathrm{R}$}
\addplot+[black!68,densely dotted,mark=none,thick] coordinates {(0,0.120090263) (0.006,0.117228229) (0.012,0.114401992) (0.018,0.111611356) (0.024,0.108856134) (0.03,0.106136144) (0.036,0.103451213) (0.042,0.100801176) (0.048,0.0981858734) (0.054,0.0956051549) (0.06,0.0930588764) (0.066,0.090546901) (0.072,0.0880690991) (0.078,0.0856253482) (0.084,0.0832155329) (0.09,0.0808395449) (0.096,0.0784972828) (0.102,0.0761886523) (0.108,0.0739135661) (0.114,0.0716719441) (0.12,0.0694637129) (0.126,0.0672888063) (0.132,0.0651471651) (0.138,0.0630387372) (0.144,0.0609634774) (0.15,0.0589213477) (0.156,0.0569123174) (0.162,0.0549363626) (0.168,0.0529934669) (0.174,0.051083621) (0.18,0.049206823) (0.186,0.0473630784) (0.192,0.0455524) (0.198,0.0437748081) (0.204,0.0420303309) (0.21,0.040319004) (0.216,0.0386408709) (0.222,0.0369959827) (0.228,0.035384399) (0.234,0.033806187) (0.24,0.0322614224) (0.246,0.0307501892) (0.252,0.0292725799) (0.258,0.0278286956) (0.264,0.0264186463) (0.27,0.0250425507) (0.276,0.0237005371) (0.282,0.0223927427) (0.288,0.0211193145) (0.294,0.0198804091) (0.3,0.0186761931) (0.306,0.0175068434) (0.312,0.0163725471) (0.318,0.0152735022) (0.324,0.0142099176) (0.33,0.0131820135) (0.336,0.0121900215) (0.342,0.0112341853) (0.348,0.0103147606) (0.354,0.00943201586) (0.36,0.0085862323) (0.366,0.00777770456) (0.372,0.007006741) (0.378,0.00627366413) (0.384,0.00557881112) (0.39,0.00492253421) (0.396,0.00430520129) (0.402,0.00372719636) (0.408,0.00318892017) (0.414,0.00269079074) (0.42,0.00223324405) (0.426,0.00181673465) (0.432,0.00144173638) (0.438,0.00110874311) (0.444,0.00081826951) (0.45,0.000570851865) (0.456,0.000367048948) (0.462,0.000207442939) (0.468,9.26403927e-05) (0.474,2.32732644e-05) (0.48,0)};
\addlegendentry{Sign}
\draw[gray,densely dotted] (axis cs:.10582656,0) -- (axis cs:.10582656,.124);
\end{axis}
\end{tikzpicture}
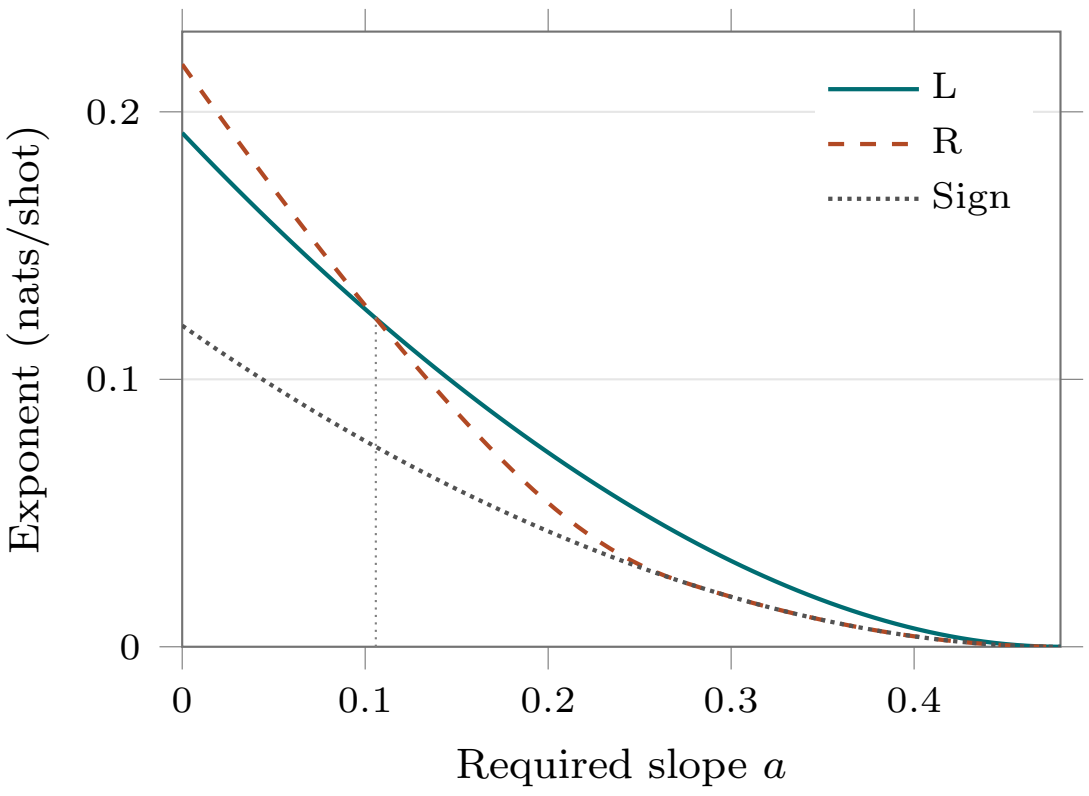
\caption{The evidence for descent as the required slope increases. The dotted vertical line marks a crossing near $0.10583$. For $\mathrm{R}$ the sign and existence rates coincide once $a\ge(0.48-0.24)/(1-0.48\cdot0.24)$.}
\label{fig:margin}
\end{minipage}\par\medskip

\paragraph{Matching higher moments.} A fixed list of power moments also has limits. For any $m\ge1$ take $m+2$ equally spaced magnitudes $x_j=x_0+j\delta$ strictly in $(0,1)$. Separate the positive and negative parts of $(-1)^j\binom{m+1}{j}$ and normalize each by $2^m$. The resulting laws agree on every polynomial of degree at most $m$. Their expectations of \emph{both} $f$ and $h$ differ. The finite difference integrates the derivative of order $m+1$ over a cube of side $\delta$, and the positive even-power series of both functions give strictly positive derivatives of every positive order on $(0,1)$. After sign alignment the linear terms agree, so the guarantees differ for every fixed nonzero angle in the allowed range. To match the first $m$ moments of $U=X^2$ as well as the mean magnitude, use order $2m+1$. Repeating labels with the integer multiplicities and using Eq.~\eqref{eq:match} gives equal label weights and matched spectra. The dimension grows with $m$. A sufficiently rich moment list can determine a fixed finite support.

\subsection{Tests with a specified error budget}
The type bound can be conservative. At zero tolerance, let $N_{c+},N_{c-}$ denote accumulated counts and $N_c$ their sum. The integrated likelihood ratio
\begin{equation}
 E_N=2^N\prod_c
 \frac{\mathrm B(N_{c+}+1/2,N_{c-}+1/2)}
 {\mathrm B(1/2,1/2)}
 \label{eq:kt}
\end{equation}
mixes the within-sector coin probabilities independently with a Jeffreys prior \cite{KT}. For each fixed choice of coins the likelihood ratio has conditional mean one under fair signs, even given the next sector. Mixing preserves the martingale property. Thus $\Pr_0(\sup_N E_N\ge1/\alpha)\le\alpha$ by the nonnegative martingale maximal inequality \cite{Safe}. For fixed $K$, Stirling's formula gives $\ln E_N=N\widehat J-O(K\ln(N+1))$. This avoids treating a positive plug-in entropy drop as evidence by itself. The validity of repeated looks concerns additional shots for the test, not reuse of the same error budget across many optimization iterates.

For a finite horizon one may instead condition on all $N_c$ and simulate fair signs. We compare $\widehat A,\widehat Q,\widehat J$ using exactly the same outcomes, 99 null replicates and exchangeable random tie-breaking. Rejecting in the top five of the 100 scores has exact conditional size $0.05$. In code, all scores are multiplied by $N$ and rounded to eleven decimal places before ties are broken. The conditional test is fixed-horizon. Equation~\eqref{eq:kt} serves a different purpose.

\begin{figure}[!tbp]
\centering
\begin{tikzpicture}
\begin{axis}[paperplot,xlabel={Shots},ylabel={Power difference (pp)},xmin=10,xmax=133,ymin=-1.55,ymax=2.35,xtick={16,32,48,64,96,128},legend pos=north east]
\addplot+[ocean,mark=*,thick,error bars/.cd,y dir=both,y explicit] coordinates {(16,0) +- (0,0.05544272) (32,-0.68) +- (0,0.439659) (48,-0.86) +- (0,0.4714754) (64,-0.94) +- (0,0.3339433) (96,-0.14) +- (0,0.1299668) (128,0) +- (0,0)};
\addlegendentry{$\mathrm{L}$}
\addplot+[brick,mark=square*,dashed,thick,error bars/.cd,y dir=both,y explicit] coordinates {(16,0.02) +- (0,0.06790092) (32,0.8) +- (0,0.4395038) (48,1.58) +- (0,0.4499951) (64,0.92) +- (0,0.2869577) (96,0.02) +- (0,0.06790092) (128,0) +- (0,0)};
\addlegendentry{$\mathrm{R}$}
\draw[black!45] (axis cs:10,0) -- (axis cs:133,0);
\end{axis}
\end{tikzpicture}
\caption{Fixed-shot power of the entropy test minus the quadratic test in percentage points. Each marker uses 5,000 matched trials. Bars show $1.96$ paired Monte Carlo standard errors. Neither statistic dominates at finite size.}
\label{fig:power}
\end{figure}
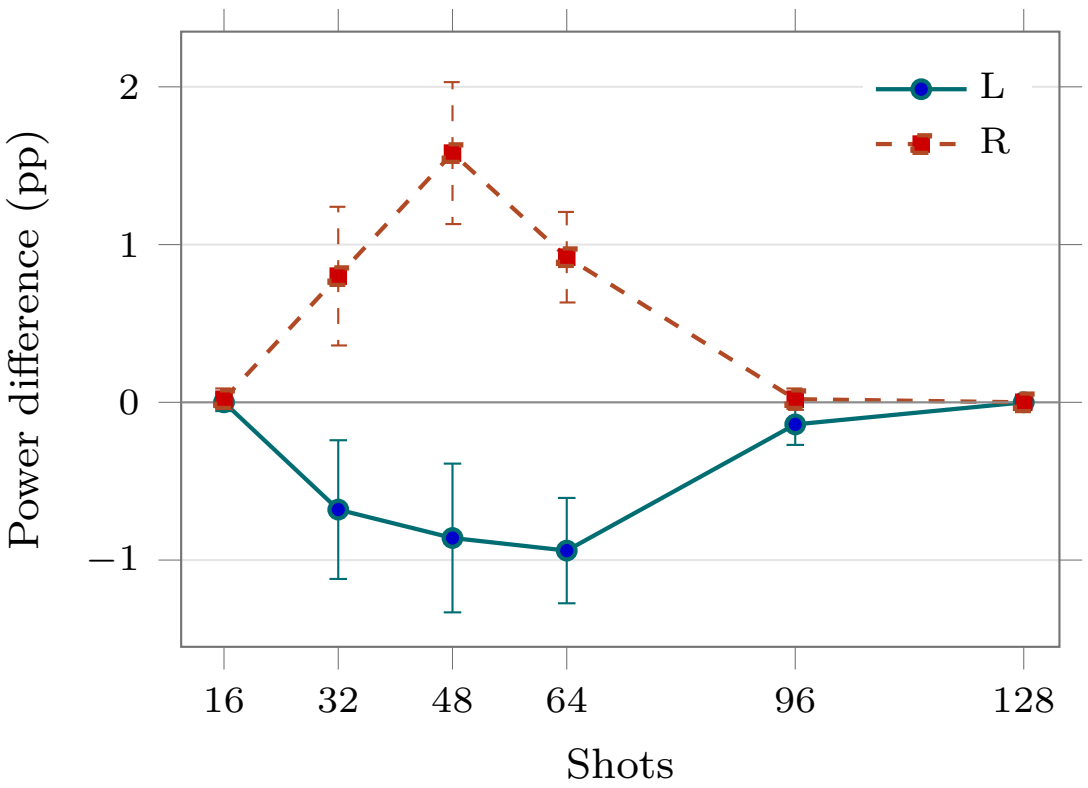

For 48 shots, the observed rejection rates in the order $(\widehat A,\widehat Q,\widehat J)$ were $(0.7978,0.8266,0.8180)$ under $\mathrm{L}$ and $(0.7668,0.8488,0.8646)$ under $\mathrm{R}$. The paired entropy-minus-quadratic differences were $-0.0086\pm0.0024$ and $0.0158\pm0.0023$ (one standard error). Across six budgets from 16 to 128 shots, the simulated sizes for the three randomized tests ranged from 0.0458 to 0.0530. The mixture test at a single look and threshold 20 rejected in 0.4974 and 0.5154 of the 48-shot trials. Its optional-stopping guarantee comes with a finite-sample cost.

\paragraph{Equal-size likelihood comparison.}
The fixed threshold $20$ reserves validity under repeated inspection. To isolate the score, we also rank the logarithm of Eq.~\eqref{eq:kt} against the same 99 conditional replicates, using the same rounding and tie variables. Table~\ref{tab:kt} uses a fresh stream. At 48 shots the difference between the GLR and this recalibrated mixture is $-0.745\pm0.089$ percentage points for $\mathrm{L}$ and $+0.395\pm0.077$ for $\mathrm{R}$ (paired standard errors). The likelihood ordering that optimizes a pointwise asymptotic exponent gives neither uniform finite-shot power superiority nor a free option to stop early.
\begin{table}[!htbp]
\centering\small
\caption{Rejection fractions in 20,000 independent batches per law at 48 shots. The first three columns after the law are calibrated to conditional size $0.05$. KT denotes the Jeffreys mixture. The last column is a single look at its anytime threshold.}\label{tab:kt}
\begin{tabular}{@{}lrrrr@{}}
\toprule
Law & $Q$ & $J$ (GLR) & KT ranked & KT $\ge20$\\
\midrule
Fair & .04930 & .05025 & .04995 & .00405\\
$\mathrm{L}$ & .82555 & .81605 & .82350 & .49550\\
$\mathrm{R}$ & .85170 & .86645 & .86250 & .51845\\
\bottomrule
\end{tabular}
\end{table}

\section{A reflection-resolved Ising experiment}\label{sec:ising}
We now implement the readout in an interacting model without diagonalizing the Hamiltonian for the response measurement. For even $n\ge4$ take the periodic chain
\begin{equation}
 H=-\sum_{j=0}^{n-1}Z_jZ_{j+1}-\sum_{j=0}^{n-1}X_j,
 \qquad Z_n=Z_0 .
 \label{eq:ising}
\end{equation}
Let $R$ reflect site $j$ to $-j\bmod n$. It fixes site 0. Take $P_\pm=(\id\pm R)/2$ and the logical Pauli triple $(X,Y,Z)=(Y_0,Z_0,X_0)$. In Eq.~\eqref{eq:model}, $H_0=H+X_0$ commutes with $Z_0$ and $R$, and $\lambda=1$. The actual generators are $P_\pm Z_0/2$. At $n=4$, $R$ swaps sites 1 and 3. A singlet/triplet measurement on the pair and a $Y_0$ measurement suffice. For larger even rings, the product of the disjoint swap eigenvalues gives reflection parity. This readout can require entangling gates between distant sites. A coherent controlled rotation can be implemented by computing parity into an ancilla, rotating conditionally, and uncomputing. No intermediate projective measurement is part of the pulse.

The protocol tests an appended gate family. For example, the two signs can agree, giving a rotation on site 0 alone, or disagree, giving a generator proportional to $RZ_0$. An input invariant under global spin flip has both responses zero because spin flip reverses $Y_0$ and preserves reflection. This symmetry obstruction is distinct from small random gradients.

The two signed masses are $(\langle Y_0\rangle\pm\langle RY_0\rangle)/2$. Thus $A=\max(|\langle Y_0\rangle|,|\langle RY_0\rangle|)$. The joint readout also gives $w_\pm=(1\pm\langle R\rangle)/2$. A grouped measurement of these compatible gradient observables with the weights has exactly the same information as the entropy calculation.

\paragraph{Resource accounting.}
For four sites, Bell decoding on sites 1 and 3 takes one CNOT and a Hadamard. It distinguishes the singlet from the three symmetric states. A $Y_0$ basis change completes the joint readout in one setting. For a coherent rotation, decode the pair, apply a uniformly controlled $Z_0$ rotation conditioned on its two bits, and undo the decoding. A cyclic Gray-code decomposition \cite{Mottonen} uses four CNOTs and four one-qubit rotations for the middle operation. Thus six CNOTs suffice for any of the resolved policies, without an ancilla, compared with none for a common local rotation. These are upper bounds with arbitrary pair connectivity, excluding preparation. Routing, readout infidelity and continuous angle precision are uncharged.

\paragraph{A second physical constraint.}
On the same four-site ring replace $H$ by $H_{\rm loc}=H+X_1+X_3$. The two neighboring $Z$ operators are now conserved. Use their four joint projectors as sectors. Then $H_{\rm loc}+X_0$ commutes with $P_c Z_0$. The three local measurements $Z_1,Z_3,Y_0$ require a single setting and no entangling readout gates. The coherent multiplexed pulse needs at most four CNOTs. We evaluate this second task on the same initial states, without reinterpreting any training trajectory as optimization of $H_{\rm loc}$.

\subsection{A size check with an exact reference}
For a complex Haar state the fine probabilities have Dirichlet parameters $V_c/2,V_c/2$ per sector, by normalized independent complex Gaussians. The sector weights and conditional proportions are independent. The beta moment derivative gives
\begin{equation}
 \EE J=\sum_c\frac{V_c}{2^n}
 \left[\ln2+\psi(V_c/2+1)-\psi(V_c+1)\right],
 \label{eq:haar}
\end{equation}
where $\psi$ is the digamma function. For reflection $V_\pm=(2^n\pm2^{n/2+1})/2$, since reflected bit strings have $n/2+1$ independent bits. Hence $\EE J\sim 2^{-n}$ for these two sectors. This is a reference ensemble result.

\par\medskip\noindent\begin{minipage}{\linewidth}\captionsetup{type=figure}
\centering
\begin{tikzpicture}
\begin{axis}[paperplot,xlabel={Qubits $n$},ylabel={Mean $J$ (nats)},ymode=log,xmin=3.5,xmax=12.5,ymin=.00014,ymax=.10,xtick={4,6,8,10,12},legend pos=south west]
\addplot+[ocean,mark=*,thick,error bars/.cd,y dir=both,y explicit] coordinates {(4,0.057027043) +- (0,0.0046396612) (6,0.033458106) +- (0,0.0035272542) (8,0.031594635) +- (0,0.0039351002) (10,0.027646543) +- (0,0.0036538666) (12,0.029616942) +- (0,0.0040369478) };
\addlegendentry{Four layers}
\addplot+[brick,mark=square*,only marks,error bars/.cd,y dir=both,y explicit] coordinates {(4,0.060505055) +- (0,0.004659471) (6,0.015806158) +- (0,0.0013791871) (8,0.0036827821) +- (0,0.0003294071) (10,0.0010820907) +- (0,8.5523153e-05) (12,0.00024670647) +- (0,2.2188192e-05) };
\addlegendentry{Haar simulation}
\addplot+[black!65,mark=none,dashed,thick] coordinates {(4,0.0574058386) (6,0.0153647546) (8,0.00389074952) (10,0.000975605088) (12,0.000244080962)};
\addlegendentry{Haar formula}
\end{axis}
\end{tikzpicture}
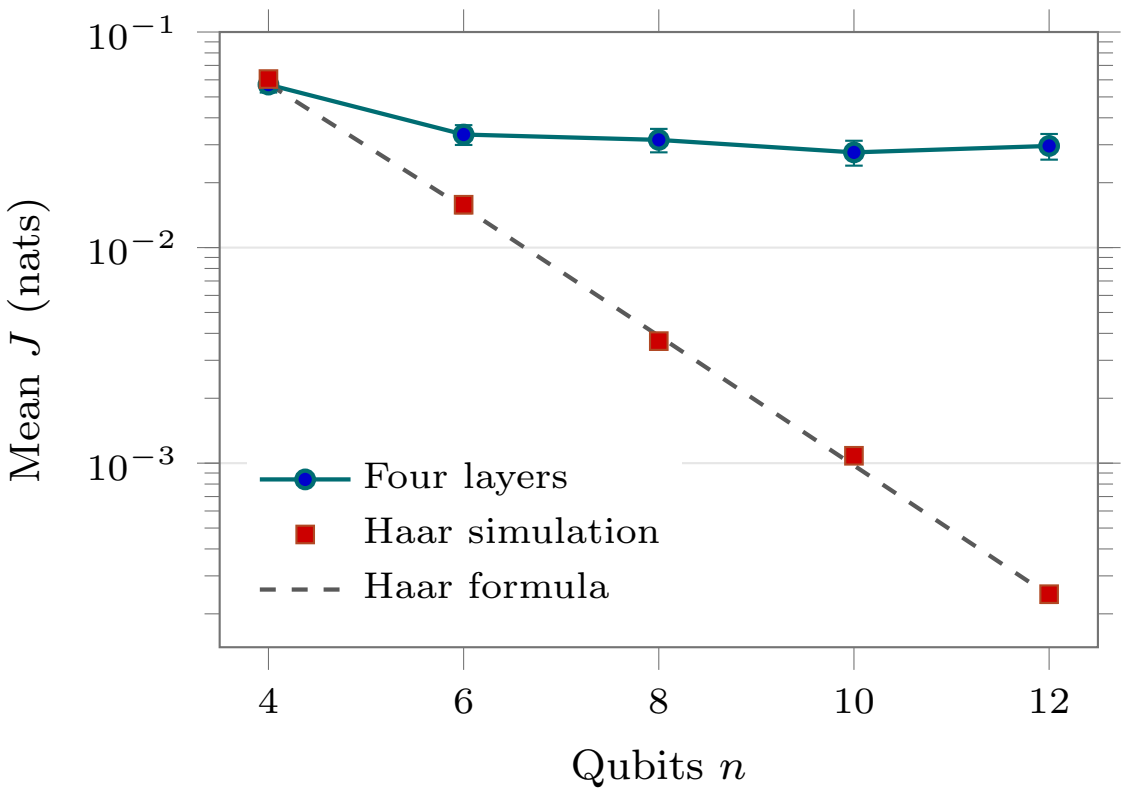
\caption{Response entropy at initialization. Each mean uses 512 states. Error bars are $1.96$ standard errors of the mean over states. The dashed line is Eq.~\eqref{eq:haar}. Four rotation layers use the sequential CNOT chains specified in the text.}
\label{fig:sizes}
\end{minipage}\par\medskip

For comparison initialize $\ket{+}^{\otimes n}$, then repeat four times the following operations in time order. Apply $R_x$ and then $R_y$ to each qubit with independent angles uniform on $[-\pi,\pi)$. Apply CNOTs $0\to1,1\to2,\ldots,n-2\to n-1$ sequentially without a closing gate. There are $8n$ angles. The Ising cost is periodic even though the entangling chain is open. The physical depth of a sequential chain grows with $n$.

At $n=4$ the sample means were $0.05703$ (circuit) and $0.06051$ (Haar), versus an exact Haar value of $0.05741$. At $n=12$ the respective estimates were $0.02962$ and $0.000247$, versus $0.000244$. Figure~\ref{fig:sizes} compares initialization ensembles. Five sizes do not establish a scaling law for the circuit or an optimizer.

\subsection{Training protocol}

For $n=4$ we run 150 full-gradient Adam updates \cite{adam} with learning rate $0.01$, moments $(0.9,0.999)$, bias correction, zero initial moments and stabilizer $10^{-8}$ outside the square root. Index $k=0$ denotes the initial state. We use 240 clean initializations. The first 50 are also trained with a terminal channel, and one initialization is scanned over 30 equally spaced mixing parameters. The 320 trajectories use 240 distinct initial parameter vectors. All features at a checkpoint refer to the same parameters before the next update. We use $R_\mu(\theta)=\exp(-i\theta\sigma_\mu/2)$ with $\sigma_\mu$ the indicated Pauli matrix.

The four initial $R_x$ rotations on $\ket{+}$ contribute only a global phase. We use 32 parameter slots for reproducibility. The effective norm is defined on the remaining 28. Removing them leaves the reported norms unchanged to numerical precision. Appendix~\ref{app:channel} specifies the terminal channel and the comparisons that use it. All experiments in Sec.~\ref{sec:compare} use states before any such channel.

\subsection{One setting, equal shots and an angle cap}\label{sec:compare}
Use $N/4$ pilot shots with one extra count per cell to fit the law. Freeze the candidate pulse and its test before looking at the remaining $3N/4$ validation shots. All rules see the same two batches. Ties in pilot signs favor $+1$. A fitted null gives abstention. For the ring, take $a=0.05$, $\tau=\arcsin a\simeq0.050021$ radians and $d=h(a)\simeq0.00125078$.

\paragraph{Slope certificates.}
S uses $u_c=\sgn\widehat m_c$ and $t=(\widehat A-a)_+/(1-a\widehat A)$. T searches the sorted active prefixes in descending order of fitted magnitudes using Eq.~\eqref{eq:ternary}. G uses Eq.~\eqref{eq:root}. Each uses the factor in Eq.~\eqref{eq:e} and proposes $\phi=\tau u$. Proposition~\ref{prop:finite-sharp} makes a correct slope certificate sufficient for the common gain target.

\paragraph{Energy certificates.}
H uses exactly the same candidate $\phi_c=\tau\sgn\widehat m_c$ as S. The S factor depends only on the pooled validation sign. H retains the sector labels for the fixed-pulse test in Eq.~\eqref{eq:fixed}. Its fitted feasibility criterion also uses the resolved law. Thus this comparison changes the certificate, including whether abstention is forced, while holding the candidate map fixed. C selects angles and a factor jointly from the capped projection in Eq.~\eqref{eq:caprate}. D uses Theorem~\ref{th:finite} and may exceed $\tau$. Section~\ref{app:implement} gives the numerical equations.

In each case require a validation product at least 20. Conditional on the pilot, the probability of returning a failing recommendation is at most $0.05$ by Markov's inequality. For S, T and G a failure of the common target implies a slope failure. The guarantee is for each procedure individually. Selecting a winner using validation results needs its own risk control. A fixed pilot fraction evaluates finite budgets, whereas the exponent proofs allow a vanishing fraction.

\paragraph{Outcomes.}
Write $T_{\rm ret}$ for return and $\Delta_\phi$ for the actual normalized energy decrease on the state, computed only for scoring. We compare
\begin{align*}
 P_*&=\Pr(T_{\rm ret},\,G_\phi>d),\\
 \bar D&=\EE[\mathbf1_{T_{\rm ret}}\Delta_\phi],\qquad
 \bar G=\EE[\mathbf1_{T_{\rm ret}}G_\phi].
\end{align*}
Abstention earns zero. Both means include failed returns, even negative gains. Decisions never use the hidden $z_c$. The diagnostic budget excludes the fresh state on which a successful recommendation would be applied and any measurement of that output. In the parallel unit-speed model the shortest common pulse duration is $\|\phi\|_\infty$. Scaling every angle by its reciprocal gives a feasible speed vector when this norm is positive. This duration is a model quantity, distinct from a clock time on a digital processor.

\par\medskip\noindent\begin{minipage}{\linewidth}\captionsetup{type=table}
\centering\small
\caption{Shared records with $N=2048$ and 61,440 trials per row. Inputs are ring updates or the local task at initialization. The count $e$ is the number of returns failing the common target. The last column gives the mean maximum absolute angle in radians conditional on return. Only D may exceed the common cap.}\label{tab:control}
\setlength{\tabcolsep}{3pt}
\begin{tabular}{@{}lcrrrrr@{}}
\toprule
Input & Rule & $P_*$ & $e$ & $10^3\bar G$ & $10^3\bar D$ & Angle\\
\midrule
0 & S & .77596 & 0 & 10.398 & 11.313 & .05002\\
 & T & .78864 & 0 & 10.020 & 10.794 & .05002\\
 & G & .79292 & 0 & 9.654 & 10.330 & .05002\\
 & H & .77643 & 0 & 10.400 & 11.316 & .05002\\
 & C & .82163 & 1 & 9.157 & 9.718 & .05002\\
 & D & .83102 & 1 & 12.001 & 12.948 & .07469\\
\midrule
60 & S & .48192 & 0 & 5.246 & 5.536 & .05002\\
 & T & .48055 & 0 & 5.174 & 5.454 & .05002\\
 & G & .48218 & 0 & 5.035 & 5.293 & .05002\\
 & H & .48226 & 1 & 5.248 & 5.538 & .05002\\
 & C & .52438 & 1 & 4.537 & 4.722 & .05002\\
 & D & .58682 & 2 & 6.333 & 6.678 & .10613\\
\midrule
120 & S & .17627 & 6 & 1.354 & 1.467 & .05002\\
 & T & .17585 & 6 & 1.351 & 1.463 & .05002\\
 & G & .17596 & 6 & 1.350 & 1.463 & .05002\\
 & H & .17625 & 6 & 1.354 & 1.467 & .05002\\
 & C & .17796 & 6 & 1.269 & 1.365 & .05002\\
 & D & .20501 & 9 & 1.525 & 1.647 & .13733\\
\midrule
loc. & S & .94442 & 0 & 16.789 & 17.846 & .05002\\
 & T & .95342 & 0 & 15.894 & 16.668 & .05002\\
 & G & .95671 & 0 & 14.964 & 15.578 & .05002\\
 & H & .94465 & 0 & 16.791 & 17.848 & .05002\\
 & C & .96527 & 0 & 14.105 & 14.614 & .05002\\
 & D & .96737 & 0 & 19.389 & 20.384 & .07718\\
\bottomrule
\end{tabular}
\end{minipage}\par\medskip

\par\medskip\noindent\begin{minipage}{\linewidth}\captionsetup{type=table}
\centering\small
\caption{Paired differences in common success (percentage points) and actual gain, with one standard error. We first average 256 repetitions for each of 240 independent initializations, then compute the sample standard deviation of paired differences divided by $\sqrt{240}$. The last two rows use the initial ring with 512 shots or a second draw stream at 2048 shots.}\label{tab:pairs}
\setlength{\tabcolsep}{3pt}
\begin{tabular}{@{}lcrr@{}}
\toprule
Input & Pair & $100\Delta P_*$ & $10^3\Delta\bar D$\\
\midrule
0 & $G-T$ & $+0.428\pm0.089$ & $-0.464\pm0.068$\\
 & $G-S$ & $+1.696\pm0.495$ & $-0.983\pm0.101$\\
 & $H-S$ & $+0.047\pm0.014$ & $+0.003\pm0.001$\\
 & $C-H$ & $+4.520\pm0.857$ & $-1.598\pm0.131$\\
 & $C-G$ & $+2.871\pm0.607$ & $-0.612\pm0.070$\\
 & $D-C$ & $+0.939\pm0.208$ & $+3.230\pm0.188$\\
 & $D-G$ & $+3.810\pm0.785$ & $+2.619\pm0.192$\\
\midrule
60 & $C-G$ & $+4.220\pm0.853$ & $-0.571\pm0.079$\\
120 & $C-G$ & $+0.200\pm0.141$ & $-0.097\pm0.020$\\
loc. & $C-G$ & $+0.856\pm0.203$ & $-0.964\pm0.050$\\
512 & $C-G$ & $+3.532\pm0.459$ & $-0.337\pm0.056$\\
repeat & $C-G$ & $+2.804\pm0.591$ & $-0.612\pm0.070$\\
\bottomrule
\end{tabular}
\end{minipage}\par\medskip

\paragraph{Where the ordering changes.}
At initialization G improves on T by $0.428$ percentage points for the common target (Tables~\ref{tab:control} and~\ref{tab:pairs}). For their own slope targets the difference is $0.430\pm0.089$ points. One T return misses the slope but meets the energy goal. The column \texttt{own\_wrong} in \texttt{angles.csv} reports the failure frequency for each individual criterion. Mean slope multiplied by the indicator of a correct slope return is $0.22612$, $0.21583$ and $0.20642$ for S, T and G. Retaining more evidence can cost slope when it reduces the speed on a weak sector with the correct sign.

At the same angle cap, C improves on G by $2.871\pm0.607$ points in $P_*$. Its mean gain is lower. To see why, factor $\bar D$ into return probability and conditional mean gain. Per return the latter is $0.013027$ for G and $0.011827$ for C. The higher return frequency does not compensate for the smaller conditional gain. These conditional means describe different selected samples. Both the choice of pulse and the statistical objective change between G and C.

Relaxing the cap and refitting the pulse and factor gives D. Its maximum angle exceeded $\tau$ by more than $10^{-10}$ on 51,047 of 51,059 initial returns. The average was $0.074691$ radians, about $1.49$ times the cap. The gain difference relative to G is now positive. The D--C comparison includes the response of the optimizer to the enlarged feasible set. Neither a pure timing effect nor a hardware speedup can be inferred. The second random stream reuses the same states. It checks shot variability alone.

\paragraph{A fixed candidate on different states.}
At initialization H improves on S by only $0.047\pm0.014$ points and has almost the same mean gain. At update 120 its difference is $-0.0016\pm0.0043$ points. A strict population separation need not translate into an appreciable finite-shot gain.

The matched preparations offer a more discriminating test. On each law we use 15,000 independent batches. At $a=0$, $N=64$ the correct slope return fractions for S, T and G are $(0.3337,0.4729,0.5041)$ on $\mathrm{L}$ and $(0.3123,0.4697,0.5122)$ on $\mathrm{R}$. No finite angle is inferred. At $a=0.30$, $N=512$, the common success fractions are
\[
\setlength{\arraycolsep}{2.5pt}
\begin{array}{c|rrrrrr}
 &\mathrm S&\mathrm T&\mathrm G&\mathrm H&\mathrm C&\mathrm D\\\hline
 \mathrm{L}&.8078&.8430&.8552&.8284&.9543&.9534\\
 \mathrm{R}&.4021&.4208&.4296&.4877&.9513&.9909
\end{array}
\]
The paired H minus S improvements are $2.06\pm0.12$ and $8.56\pm0.23$ percentage points, respectively, using independent batches as the units. The three slope exponents on $\mathrm{R}$ coincide at this tolerance, but estimation and selection from the pilot affect their finite-sample performance. On $\mathrm{L}$ even the order of the C and D point estimates differs from their exponent ordering.

\subsection{Crossing pulse selection with validation}
\label{sec:crossed}
G and C differ in two decisions. The pilot chooses both a pulse and a rule for validating it. To separate those decisions we keep the trial, angle cap, pilot fit, validation counts and common target unchanged. A candidate that its source procedure would discard at the pilot stage stays discarded.

\begin{center}
\small
\begin{tabular}{@{}lcc@{}}
\toprule
&\multicolumn{2}{c}{Validation criterion}\\
Candidate & Slope & Energy\\
\midrule
Graded, $\phi_{\rm G}$ & G & GE\\
Capped, $\phi_{\rm C}$ & CS & C\\
\bottomrule
\end{tabular}
\end{center}

GE certifies the particular $\phi_{\rm G}$ by projecting onto $G_{\phi_{\rm G}}\le d$. CS sets $u=\phi_{\rm C}/\tau$ and fits the slope factor for this direction alone. In particular CS never refits $u$ to improve the slope. Section~\ref{app:crossed} gives both calculations. The tests obey the same conditional error bound as the parent procedures. All four use the fine records. We score them by the same success criterion $G_\phi>d$, regardless of what each statistic tests.

\par\medskip\noindent\begin{minipage}{\linewidth}
\centering\captionsetup{type=table}
\caption{Crossed comparisons at initialization on the ring, with $N=2048$. Entries give paired means and one standard error. The interaction is $(\mathrm C-\mathrm{CS})-(\mathrm{GE}-\mathrm G)$ within each initialization. The unit in the middle column is a percentage point.}
\label{tab:crossed}
\small\setlength{\tabcolsep}{4pt}
\begin{tabular}{@{}lrr@{}}
\toprule
Contrast & $\Delta P_*$ (pp) & $10^3\Delta\bar D$\\
\midrule
GE $-$ G & $+1.699\pm0.317$ & $+0.077\pm0.013$\\
C $-$ GE & $+1.172\pm0.325$ & $-0.689\pm0.065$\\
C $-$ CS & $+3.957\pm0.622$ & $+0.172\pm0.024$\\
CS $-$ G & $-1.086\pm0.248$ & $-0.783\pm0.065$\\
Interaction & $+2.257\pm0.379$ & $+0.094\pm0.014$\\
\bottomrule
\end{tabular}
\end{minipage}\par\medskip

The two paths in Table~\ref{tab:crossed} give the same net comparison. Keeping the graded pulse and changing its validation increased both $P_*$ and $\bar D$. Moving from GE to C then increased $P_*$ further but lowered $\bar D$ by $0.000689$. Along the other path, moving from G to CS lowered both quantities and changing CS to C raised both. Thus, at initialization, the smaller mean gain arose on changing the candidate. The effect of changing the test depended on which candidate it tested. In the second draw stream the two successive changes in $10^3\bar D$ from G through GE to C were $+0.079$ and $-0.691$.

\paragraph{Where the mean gain changes.}
Compare C and GE, which both validate the energy of the proposed pulse. Let $I_{\rm C},I_{\rm GE}$ indicate returns and $D_{\rm C},D_{\rm GE}$ be the corresponding realized decreases before multiplying by the indicators. Set unused values to zero. Trial by trial,
\begin{align}
 I_{\rm C} D_{\rm C}-I_{\rm GE}D_{\rm GE}
 &= I_{\rm C}I_{\rm GE}(D_{\rm C}-D_{\rm GE})\notag\\
 &\quad+ I_{\rm C}(1-I_{\rm GE})D_{\rm C}\notag\\
 &\quad- (1-I_{\rm C})I_{\rm GE}D_{\rm GE}.
 \label{eq:parts}
\end{align}
Each term on the right is averaged over \emph{all} trials. The first compares two returned pulses on identical records. The others count the gains added or lost when just one is returned.

\par\medskip\noindent\begin{minipage}{\linewidth}
\centering\captionsetup{type=table}
\caption{Contributions to $10^3(\bar D_{\rm C}-\bar D_{\rm GE})$ at ring initialization, $N=2048$. Each stream has $240\times256$ trials. Standard errors use paired initialization means. The total uses the within-trial sum before computing the standard error.}
\label{tab:parts}
\footnotesize\setlength{\tabcolsep}{2.2pt}
\begin{tabular}{@{}lrr@{}}
\toprule
Return event & Trials & Contribution $\pm$ SE\\
\midrule
\multicolumn{3}{@{}l}{\emph{Stream 357121}}\\
Both & 49,494 & $-0.73077\pm0.06247$\\
C only & 988 & $+0.06878\pm0.01150$\\
GE only & 267 & $-0.02711\pm0.00440$\\
Neither & 10,691 & $0$\\
Total & 61,440 & $-0.68910\pm0.06510$\\
\midrule
\multicolumn{3}{@{}l}{\emph{Stream 780193}}\\
Both & 49,556 & $-0.72910\pm0.06235$\\
C only & 951 & $+0.06569\pm0.01154$\\
GE only & 274 & $-0.02758\pm0.00418$\\
Neither & 10,659 & $0$\\
Total & 61,440 & $-0.69098\pm0.06523$\\
\bottomrule
\end{tabular}
\end{minipage}\par\medskip

In the first stream C gave 720 more adequate returns than GE. The two exclusive events contributed a net $+0.00004167$ to mean gain. They partly offset the $-0.00073077$ from joint returns. Both candidates were eligible on 59,066 of the 61,440 pilots. Trials outside that set contributed only $+0.00000114$, already included in the exclusive terms. This is an accounting identity. Conditioning on returns selects trials and cannot identify a causal effect in a randomly chosen subpopulation.

The two streams reuse the same 240 initial states. Averaging the two streams within each state before taking paired errors gives a change of $+1.138\pm0.320$ percentage points in $P_*$ and $-0.690\pm0.065$ in $10^3\bar D$ for C relative to GE. These errors describe variation across initializations with measurement noise, without counting the streams as independent draws of states.

\paragraph{Which physical term accounts for the joint-return difference?}
Use signed angles in the laboratory frame. Let $I$ be the indicator that both C and GE return. Write $\delta s_c=\sin\phi_{{\rm C},c}-\sin\phi_{{\rm GE},c}$ and define $\delta k_c$ by the same difference of cosines. On the ring $m_c=\tr(\rho P_cY_0)$ and $z_c=\tr(\rho P_cX_0)$. The actual and worst-compatible joint contributions satisfy
\begin{align*}
 \Delta_{\rm joint}^{D}
 &=\sum_c\EE[I(m_c\delta s_c+z_c\delta k_c)],\\
 \Delta_{\rm joint}^{G}
 &=\sum_c\EE[I(m_c\delta s_c+H_c(p)\delta k_c)] .
\end{align*}
These are differences of gains, evaluated with the same return indicators. Each expectation is over \emph{all} trials. The exact state is used only for scoring in simulation.

At initialization with $N=2048$, the paired contributions below are multiplied by $10^3$ after averaging the two streams within each state.
\begin{center}
\small
\begin{tabular}{@{}lr@{}}
\toprule
Response term & Mean $\pm$ standard error\\
\midrule
Sine, even reflection & $-0.66409\pm0.06246$\\
Sine, odd reflection & $-0.06517\pm0.00819$\\
Sine, combined & $-0.72926\pm0.06182$\\
Cosine, actual & $-0.00068\pm0.00344$\\
Cosine, worst compatible & $+0.12339\pm0.00947$\\
\bottomrule
\end{tabular}
\end{center}
The sine term, principally the even sector, accounts for almost the entire actual joint contribution of $-0.72993\pm0.06238$. The mean differences $ \EE[I(|\phi_{{\rm C},c}|-|\phi_{{\rm GE},c}|)]$ were $-4.346$ and $-1.375$ milliradians for even and odd sectors. Replacing the hidden quadrature by its compatible upper bound offsets part of the sine deficit and gives $-0.60586\pm0.05358$ for the joint difference of guarantees. For actual gain, the exclusive events add $+0.03989\pm0.01168$, leaving $-0.69004\pm0.06511$ overall. We aggregate before taking standard errors to preserve the covariance of the terms. No extra measurement is available to the policies.

\paragraph{Equal maxima allow unequal pulses.}
In 28,935 of the 99,050 joint returns, GE drove both sectors to the cap while C drove only one to it. These $29.2\%$ of joint returns accounted for $58.1\%$ of the joint gain deficit (Table~\ref{tab:sat}). The contrast persisted across many initial states. Of 68 starts with improved adequacy, 34 had lower mean gain. Appendix~\ref{app:saturation} gives the paired uncertainty and the additional inputs.

\paragraph{Scope of the comparison.}
A change of validation is isolated only within a row of the design, where the candidate and its pilot eligibility are fixed. For the additional comparison H versus S, the fitted criteria can differ. In all 24 positive-target cases across the two draw streams, no H return came from a pilot rejected by S. Requiring S eligibility for H would thus leave these results unchanged.

The sign of a candidate effect can change with the state. At $a=0.30$ and $N=512$, the GE-to-C changes in $10^3\bar D$ were $-10.624\pm0.256$ and $+20.633\pm0.443$ for preparations $\mathrm L$ and $\mathrm R$. The corresponding changes in $P_*$ were $+3.447\pm0.184$ and $+28.073\pm0.368$ percentage points. These are paired descriptive comparisons. The per-rule risk guarantee does not authorize selecting a test after observing its validation result.

\subsection{What finite samples can establish}
For each of the 240 clean runs at updates $0,60,120$, we draw 256 independent multinomial records at each budget and apply Eq.~\eqref{eq:kt} at a single look with threshold 20. For the fair control, keep the sector counts and resample the signs. Table~\ref{tab:shots} reports the fraction of shot batches yielding evidence for a nonzero response. These are simulated measurement outcomes from exact probabilities. Gate synthesis and hardware errors are outside the model.
\par\medskip\noindent\begin{minipage}{\linewidth}
\centering
\captionsetup{type=table}\caption{Declaration probability at three shot budgets. Parentheses give standard errors across the 240 per-seed rates in the last displayed digits. No fair-control rejection fraction exceeded 0.0011.}\label{tab:shots}
\small
\begin{tabular}{@{}lrrr@{}}
\toprule
Update & 128 & 512 & 2048\\
\midrule
0   & .382(23)& .736(24)& .897(17)\\
60  & .166(17)& .450(26)& .733(25)\\
120 & .030(6)& .134(16)& .380(27)\\
\bottomrule
\end{tabular}
\end{minipage}\par\medskip

We then matched the conditional size of all three fixed-horizon tests. For $N=32,128,512$ we enumerated all sector counts and both within-sector binomial counts. Given sector counts, we randomized at the critical score to give size $0.05$ under fair signs, then averaged the rejection probabilities under the true state law. We used the same score rounding as in Fig.~\ref{fig:power}. At step 60 and $N=128$, mean powers over 240 runs for $\widehat A,\widehat Q,\widehat J$ were $0.38161,0.42362,0.42068$. The paired difference of the last two, entropy minus quadratic, was $-0.00294$ with standard error $0.00104$ over initializations. Across all nine comparisons the absolute difference of their mean powers was below $0.003$. A strict exponent advantage can therefore coexist with very similar finite-shot performance.

\subsection{Independent validation of a pulse}
A separate experiment asks whether the extra sector label helps implement a pulse. We compare independent signs across the two sectors to a single sign shared by both. Both receive the same training samples. With $N$ preparations, use $N/4$ joint shots to estimate $m$ by signed frequencies and $N/4$ separate shots for $z$. Align the signs with the empirical masses (use $+1$ on ties), pooling the two masses first for the shared sign. Choose the angle maximizing the empirical right side of Eq.~\eqref{eq:gain}, with zero angle on a double zero.

The remaining $N/2$ preparations validate the selected pulse. For $t>0$ the dimensionless gain is $2\sin(t/2)$ times the expectation of
\begin{equation}
 B_{s,t}=\cos(t/2)\sum_c s_cP_c X-\sin(t/2) Z.
 \label{eq:pulse}
\end{equation}
This is a binary observable by anticommutation. Given the training data, an exact one-sided binomial test of a fair sign at level $0.05$ bounds the probability of applying a nonimproving pulse by $0.05$. At zero angle we abstain. This validation uses a new measurement setting chosen after training. The fixed-readout exponents do not apply to this enlarged experiment.

\par\medskip\noindent\begin{minipage}{\linewidth}\captionsetup{type=table}\centering\small
\caption{Mean energy decrease including zero for abstention, at $N=2048$ shots per method. The last column gives a paired 95\% interval for resolved minus pooled control.}\label{tab:intervention}
\begin{tabular}{@{}rrrl@{}}
\toprule
Step & Pooled & Resolved & Difference interval \\
\midrule
0&.23815&.28356&$[.02759,.06539]$\\
60&.03008&.04341&$[.00657,.02177]$\\
120&.00706&.00749&$[.00014,.00078]$\\
\bottomrule
\end{tabular}
\end{minipage}\par\medskip

We used the last 80 clean seeds with 512 sampling repetitions per checkpoint and budgets $512,2048,8192$. Table~\ref{tab:intervention} shows the middle budget. Intervals resample paired per-seed means 4,000 times. At step 120 and 512 shots, the difference was $0.000121$ with interval $[-0.000025,0.000299]$. The largest empirical frequency of applying a nonimproving pulse across settings was below $0.009$. These estimates use the exact energy to score a selected action, never to select it. They compare access to control signs at equal shot count, without accounting for different gate costs. Neither procedure uses the scalar $J$ to choose signs. The experiment measures the value of resolution and does not establish that an entropy-based optimizer wins.

\subsection{Current response and future training}
An appended gate may lower the present energy even when the optimizer makes little progress in its existing coordinates. On held-out trajectories, adding $J$ to a baseline containing energy, history, gradient and state features changed the area under the receiver operating characteristic curve by $-0.00021$ (paired 95\% interval $[-0.00106,0.00070]$). With $A,Q$ already included, the change was $-0.00026$ ($[-0.00078,0.00018]$). Appendix~\ref{app:forecast} specifies the label, all nine models and their calibration. We found no incremental forecasting benefit in that test.

\section{Discussion}
A control constraint acts on the coefficients assigned to pairs of outcomes. It does not require the experimenter to erase the labels. At zero target with adjustable angles, optimizing the retained OE drop is exactly mutual-information quantization on this restricted class. Ordinary output counting gives a different feasible set. At positive targets the optimum still admits interval groups, but the reason is the increasing difference of an optimized log factor. A channel quantizer that maximizes information can even select a physically infeasible grouping for the requested decrease.

There are two distinct costs of a limited actuator. Specifying a pulse can cost evidence even when the existence of some pulse is easy to establish. In addition, pooling the records of sectors tied to the same angle can enlarge the set of compatible states. The first cost is visible at zero target. The second vanishes in the optimal zero-target exponent when arbitrarily small angles can be chosen anew. A fixed nonzero pulse can already expose it at zero target.

At finite angle the relevant unknown is the energetic cost of the unresolved Pauli component. Anticommutation converts that cost into a Bhattacharyya parameter, for which different summaries constrain different parts of the compatible set. Equation~\eqref{eq:asymptoticOE} bounds the leading price of pooling. With a prescribed angle, the entropy drop constrains the guarantee at least as tightly as either individual higher moment. Joint moments can isolate a small support that entropy fails to identify. Conversely, moving mass while matching all four moments can change the unresolved cost enough to reverse a decision that entropy settles. Figures~\ref{fig:nesting} and~\ref{fig:reversal} separate these effects.

A user who keeps one real number in addition to the baseline and cares about worst absolute error at the example baseline gains from retaining $J$, even against a signed score optimized over all cubic and quartic coefficients. A user deciding on a particular preparation can prefer the joint moments at that same baseline. Knowing the number and weights of the sectors can change the answer again. With full records, the signed group masses and geometric-mean sums $B_G$ already suffice. These conclusions concern recovery of a population guarantee. The cost of certifying it from samples depends on the full failure set and can be large near a target (Table~\ref{tab:cost}).

An optimal exponent, the frequency of adequate returns and the average realized gain describe different objectives. At initialization on the ring, changing both candidate and certificate at equal budgets increased the return frequency at the common goal but reduced mean gain. The decrease was concentrated in trials where both candidates were returned under the same energy criterion. The sector decomposition traces it chiefly to the signed sine response of the even reflection sector. Extra returns partly offset it. Validation of the energy guarantee increased both means for either frozen candidate rule in that experiment. The matched preparations show why this observation cannot be extrapolated to the choice of pulse on a different state.

The empirical differences need perspective. Across the 240 clean runs the median gap $J-f(A)$ decreased from $0.00369$ at initialization to $0.000115$ nats at the final checkpoint. The corresponding median losses relative to the full exponent for ternary selection were $0.00131$ and $0.0000381$. For quadratic thresholding they were $0.000170$ and $0.00000251$. A strict rate gap can have little effect on test power in this regime. The matched states isolate a larger separation than is typical late in training.

Appendix~\ref{app:pools} also shows why growing the number of sectors changes the sample scale. The gate family, quadrature, independent sampling and ideal implementation are essential. The number of distinct speeds does not count routing or precision costs. The gain bound relies on a single unresolved Pauli quadrature. Allowing a second setting, changing the generator, or retaining a coherent quantum memory can change the decision problem. A future comparison on hardware would have to calibrate state preparation, readout and controlled rotations separately and count their costs over the optimization. No conclusion about polynomial trainability follows from the present fixed-state certificates.

\section*{Acknowledgments}
This work was supported by the 2026 Youth Research Project of Shangrao Normal
College (Grant No.~2026SRSYQNKY011) and the Shangrao Sci-Tech Program Project (Grant No.~2026C006).

\section*{Code availability}
The scripts used to create the data can be found at \cite{Xiang2026}.

\appendix

\section{Detecting a response versus learning signs}\label{app:pools}
The fixed-$K$ exponents can be misleading when most sectors are unseen. A simple family gives explicit sample scales. Suppose $w_c=1/K$ and $r_c=\epsilon s_c$ with unknown $s_c\in\{-1,1\}$, $0<\epsilon\le1$. The null has the same weights with all signs fair. Commuting lifts realize this family, so the bounds below are also quantum worst-case bounds.

\begin{proposition}[Growing pools]\label{prop:pool}
For fixed positive type-I and worst-case type-II errors summing to less than one, the sample complexity of detection is of order $\sqrt K/\epsilon^2$ shots. Obtaining a sign control whose expected slope is a fixed positive fraction of $\lambda\epsilon$ uniformly over the family has sample complexity of order $K/\epsilon^2$ shots.
\end{proposition}
\begin{proof}
The detection argument specializes the paired perturbations used for sparse uniformity testing \cite{Paninski}. Average the $N$-shot laws over independent fair $s_c$. For the resulting mixture $M$ and null $P_0$, expansion of the likelihood-ratio second moment gives
\begin{align*}
 1+\chi^2(M\|P_0)&=\EE_{s,s'}\left(1+\frac{\epsilon^2}{K}s\cdot s'\right)^N\\
 &\le \cosh(N\epsilon^2/K)^K\\
 &\le\exp(N^2\epsilon^4/(2K)).
\end{align*}
Total variation is at most half the square root of the chi-squared divergence. For the upper bound use
$T_N=\sum_{i<j}\mathbf1_{C_i=C_j} B_i B_j$.
Its alternative mean is $\binom N2\epsilon^2/K$ and its null mean is zero. Disjoint pairs are independent and overlapping products have expectation $\epsilon^2/K^2$, so the variance is at most $\binom N2/K+6\binom N3\epsilon^2/K^2$. Threshold at half the alternative mean and apply Chebyshev's inequality.

For the learning converse, let $S$ be the uniform sign vector and $D_N$ the record. The information in the record is at most $N f(\epsilon)\le N\epsilon^2$ by comparison with the fair null and the series for $f$. For any returned signs $\widehat S$ of mean normalized overlap $\gamma>0$,
\begin{align*}
 I(S;D_N)&\ge I(S;\widehat S)\\
 &\ge K\{\ln2-h_2((1-\gamma)/2)\}=K f(\gamma),
\end{align*}
by subadditivity of the entropy of the error bits and concavity of binary entropy $h_2$. Conversely, conditional on $N_c$, majority voting errs with probability at most $e^{-N_c\epsilon^2/2}$. Averaging the binomial count bounds the error by $\exp[-N(1-e^{-\epsilon^2/2})/K]$. This proves both orders for any fixed target fraction strictly between zero and one.
\end{proof}
Here $J=f(\epsilon)$ is independent of $K$. The size of the control register remains essential to a shot budget, even when the asymptotic per-shot rate is known.

\section{Matched terminal and interleaved channels}\label{app:channel}

To compare a measurement adapted to the control with one adapted to energy, split the spectrum at zero into $E<0$ and $E\ge0$, with all $|E|\le10^{-10}$ assigned to the latter. The ranks are $(6,10)$, including a four-dimensional zero eigenspace. Denote the energy-block pinching by $\Delta_E$. At each step a fresh state $\rho$ is prepared. Before energy readout apply
\begin{align}
 \Lambda(\rho)&=(1-\alpha)\rho+\alpha\beta\Delta_E\rho+q\sigma_g,\notag\\
 q&=\alpha(1-\beta),
 \qquad \sigma_g=\ket{E_0}\bra{E_0}.\label{eq:noise}
\end{align}
Use $\alpha=0$ for $k\le30$, $(k-30)/60$ for $30<k\le60$ and $0.5+0.4(k-60)/90$ thereafter. The paired runs use $\beta=0.74$. The reset assumes a known ground state and serves only as a control. Equation~\eqref{eq:noise} is written for states. On arbitrary operators $T$ the reset term is $q\tr(T)\sigma_g$.

Since $\Delta_E$ fixes $H$, the terminal objective and gradient at fixed $k$ obey
\begin{align}
 L_\Lambda&=(1-q)L+qE_0,&
 \nabla L_\Lambda&=(1-q)\nabla L.\label{eq:terminal}
\end{align}
We update using this noisy gradient. At a fixed $q$, changing $\alpha$ and $\beta$ cannot change it. The diagnostic pulse of Eq.~\eqref{eq:gain} acts on the specified input to the diagnostic, including the channel output when indicated. Its responses need not rescale like derivatives of gates upstream of the channel. Keeping these locations separate is essential.

\begin{table}[!htbp]
\caption{Paired controls at step 150. Entries are medians over 50 parameter vectors from mixed-channel training. $C_E$ and $D_E$ are defined in Appendix~\ref{app:old} and measured in nats. $J$ is shown in units of $10^{-3}$ nats.}
\label{tab:controls}
\centering\small
\begin{tabular}{@{}lrrrr@{}}
\toprule
Input & $L$ & $C_E$ & $D_E$ & $10^3 J$\\
\midrule
Before & $-5.0760$ & .05312 & 1.79655 & 1.204\\
Dephase & $-5.0760$ & .00044 & 1.79655 & .719\\
Reset & $-5.1112$ & .03817 & 1.68409 & .815\\
Mixture & $-5.1112$ & .00054 & 1.68409 & .423\\
Pinch then mix & $-5.1112$ & .00000 & 1.68409 & .421\\
\bottomrule
\end{tabular}
\end{table}

Table~\ref{tab:controls} evaluates the same states with dephasing strength $0.9$, reset alone at $q=0.234$, their mixture in Eq.~\eqref{eq:noise}, and the mixture following complete energy-block pinching. At equal $q$ the within-block term agrees even when coherence is removed before mixing. Across all paired checkpoints the maximal discrepancy between the last two $D_E$ values was below $2\times10^{-13}$ nats. The matched $\beta$ scan used seed 20000 throughout, yielding final post-channel $J$ from $4.37\times10^{-5}$ to $9.51\times10^{-5}$ nats. This range describes one initialization.

To test placement, insert the same partial dephasing of strength $0.9$ after the second entangling chain instead of at the end. At the same 50 final parameter vectors, the median energy changes from $-5.0760$ to $-3.1935$, and the median gradient norm from $0.2138$ to $1.1530$. The median norm of the paired gradient difference is $1.1442$. Terminal dephasing alone gives zero difference by Eq.~\eqref{eq:terminal}. Internal noise need not decrease the gradient norm.

\par\medskip\noindent\begin{minipage}{\linewidth}\captionsetup{type=figure}
\centering
\begin{tikzpicture}
\begin{axis}[paperplot,xlabel={Adam updates},ylabel={Median},ymode=log,xmin=0,xmax=150,xtick={0,30,60,90,120,150},legend pos=south west,ymin=.0002,ymax=.42]
\addplot+[ocean,solid,mark=none,thick] coordinates {(0,0.234516255) (3,0.241696816) (6,0.244139279) (9,0.245619238) (12,0.246584524) (15,0.248013877) (18,0.249335599) (21,0.245694524) (24,0.241228894) (27,0.236488665) (30,0.230747514) (33,0.222231764) (36,0.212919845) (39,0.200726112) (42,0.18896057) (45,0.180053791) (48,0.168806198) (51,0.158363914) (54,0.150789783) (57,0.145174746) (60,0.138476787) (63,0.130980297) (66,0.122451498) (69,0.114937941) (72,0.108754292) (75,0.0975073103) (78,0.0920335561) (81,0.0883475595) (84,0.0835096012) (87,0.0787374431) (90,0.0744953511) (93,0.0698761981) (96,0.064958067) (99,0.058674529) (102,0.0546937588) (105,0.0515485673) (108,0.0480933211) (111,0.0456239807) (114,0.0443658799) (117,0.0432463766) (120,0.0422911863) (123,0.0395919412) (126,0.0366583093) (129,0.0358743453) (132,0.0351120168) (135,0.0343729548) (138,0.033658336) (141,0.0322994821) (144,0.0308018967) (147,0.0296718565) (150,0.0287206645)};
\addlegendentry{$\eta$ before}
\addplot+[brick,dashed,mark=none,thick] coordinates {(0,0.234516255) (3,0.241696816) (6,0.244139279) (9,0.245619238) (12,0.246584524) (15,0.248013877) (18,0.249335599) (21,0.245694524) (24,0.241228894) (27,0.236488665) (30,0.230747514) (33,0.199777031) (36,0.172660409) (39,0.148418228) (42,0.126802209) (45,0.106696366) (48,0.0887531622) (51,0.0743573865) (54,0.0598962562) (57,0.0487012443) (60,0.0391929725) (63,0.0354199393) (66,0.0317619927) (69,0.0276981746) (72,0.0241446594) (75,0.0214547996) (78,0.01912126) (81,0.0165245679) (84,0.0145177994) (87,0.0126125717) (90,0.0110096166) (93,0.00948319807) (96,0.00820186736) (99,0.00713893558) (102,0.00607520264) (105,0.00506607952) (108,0.00427064577) (111,0.00362135635) (114,0.00322036661) (117,0.00285460422) (120,0.00251253642) (123,0.00219969984) (126,0.00186576488) (129,0.00158399014) (132,0.00132786998) (135,0.00110147874) (138,0.000908544773) (141,0.000737627045) (144,0.000584125434) (147,0.000453093227) (150,0.000343451735)};
\addlegendentry{$\eta$ after}
\addplot+[black!68,densely dotted,mark=none,thick] coordinates {(0,0.0314976474) (3,0.0364322528) (6,0.0342527545) (9,0.0344532866) (12,0.0318620239) (15,0.035312503) (18,0.0365835143) (21,0.0353442135) (24,0.0334662463) (27,0.0307236016) (30,0.026826357) (33,0.0233863318) (36,0.0186395988) (39,0.0141226659) (42,0.0112565761) (45,0.0101649629) (48,0.00875806753) (51,0.00726414473) (54,0.00636934738) (57,0.00537317134) (60,0.00461987387) (63,0.00399539029) (66,0.00338570302) (69,0.00310734148) (72,0.00359451005) (75,0.00321588747) (78,0.00328055544) (81,0.00335293926) (84,0.00358595682) (87,0.00351671974) (90,0.00364757997) (93,0.00330451548) (96,0.00290989102) (99,0.00258542834) (102,0.00235268708) (105,0.00202419207) (108,0.00186780555) (111,0.0016371322) (114,0.00154060224) (117,0.00144733429) (120,0.00133727477) (123,0.00122754146) (126,0.00113568285) (129,0.00108118205) (132,0.000858322002) (135,0.000741086332) (138,0.000594071468) (141,0.00056360645) (144,0.000458309373) (147,0.00044596931) (150,0.000422708978)};
\addlegendentry{$J$ after}
\end{axis}
\end{tikzpicture}
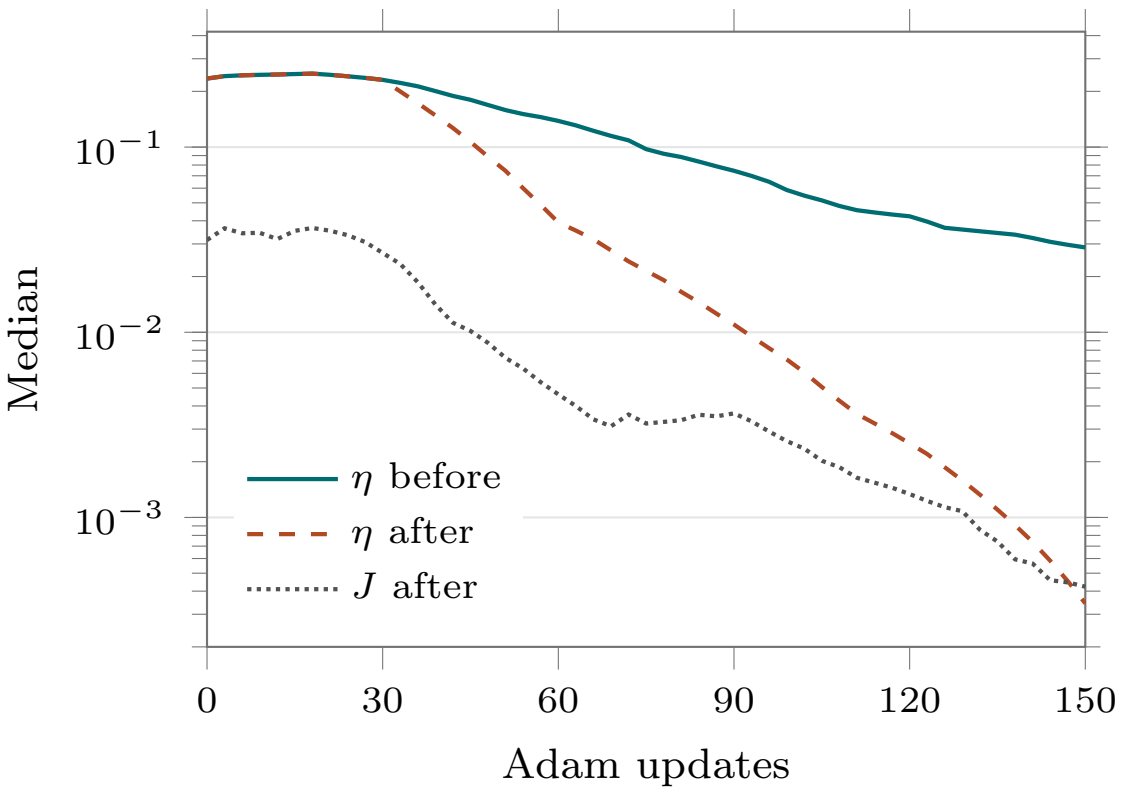
\caption{Medians over the 50 paired runs. The energy coherence fraction $\eta$ is dimensionless. $J$ is the reflection-resolved OE reduction in nats. The logarithmic scale displays how differently the two readouts respond to terminal noise.}
\label{fig:trajectory}
\end{minipage}\par\medskip

\section{Does the readout forecast stagnation?}\label{app:forecast}
A current directional derivative and the progress of a different optimizer over future steps are distinct targets. We tested a secondary forecasting question on the 240 clean runs. At $k=10,15,\ldots,130$, define a positive event by
\begin{align}
 L_k-E_0&>0.15,\notag\\
 L_k-\min_{1\le j\le20}L_{k+j}&\le 0.05.
 \label{eq:event}
\end{align}
All other checkpoints are negative, including those already within the target tolerance. The gap condition prevents a successful run from counting as stalled solely because little improvement remains. This operational label is specific to the energy units, learning rate and horizon.

We use the first 120 complete runs to fit extremely randomized trees \cite{Trees}, the next 40 to calibrate a threshold and the last 80 to test. The baseline $B$ includes step, energy, preceding ten-step improvement, gradient norm, low-energy probability, energy-block coherence and its fraction, and $S(\tr_{2,3}\rho)$ on sites $0,1$. Some components are deliberately redundant for a pure state. We retain all 32 slots when constructing the original gradient feature. The classifier uses 256 trees, all features as candidates at a split, minimum leaf size 12, and seed 440. No future normalization is applied. The decision threshold is the upper empirical 95th percentile of negative calibration scores, with a strict inequality for declaring a stall.

\par\medskip\noindent\begin{minipage}{\linewidth}
\centering\small
\captionsetup{type=table}\caption{Held-out forecast for Eq.~\eqref{eq:event}, using exact state features. FPR and TPR are realized false- and true-positive fractions, at calibration thresholds targeting a 5\% false-positive fraction.}\label{tab:forecast}
\begin{tabular}{@{}lrrr@{}}
\toprule
Features & AUROC & FPR & TPR\\
\midrule
Step & .8619 & .000 & .000\\
Gradient norm & .9396 & .085 & .679\\
Energy fraction $\eta$ & .8889 & .057 & .435\\
Response $J$ & .6979 & .041 & .084\\
$B$ & .9876 & .089 & .985\\
$B+J$ & .9873 & .090 & .985\\
$B+A+Q$ & .9875 & .087 & .977\\
$B+A+Q+J$ & .9872 & .090 & .977\\
$B+w_+,m_+,m_-$ & .9878 & .088 & .977\\
\bottomrule
\end{tabular}
\end{minipage}\par\medskip

Of the 2,000 test checkpoints, 131 were positive, distributed over 29 runs. The area under the receiver operating characteristic curve (AUROC) changed by $-0.00021$ when $J$ was added to $B$. The paired 95\% percentile interval was $[-0.00106,0.00070]$ using 2,000 resamples of test runs with the trained rules fixed. After $A,Q$ were also included, the change was $-0.00026$ with interval $[-0.00078,0.00018]$. Neither comparison supports incremental forecasting value. The high rank accuracy of time alone indicates strong temporal structure. Discrete calibration scores and seed variability also cause the realized false-positive fractions to differ from the target. We therefore do not interpret differences in TPR as equal-size improvements. Table~\ref{tab:forecast} compares this particular forecasting protocol, without a hardware cost comparison between its features.

For a common operating point we also interpolate the test ROC at 5\% FPR, randomizing on tied scores. This is a retrospective comparison. It gives TPRs of $0.931$ for $B$ and $0.908$ for $B+J$ (miss rates $0.069$ and $0.092$). The paired 95\% interval for the difference in TPR is $[-0.045,0.018]$. With $A,Q$ included, both TPRs are $0.931$.

At the original calibration thresholds, both rules $B$ and $B+J$ fired in 27 of the 29 affected runs at least once in the 20 updates up to and including the first positive checkpoint. The median lead was five updates in each group of 27 runs. Alerts strictly before onset are false positives under Eq.~\eqref{eq:event}. Of 209 test checkpoints already within the target gap, 64 and 66 triggered alarms, respectively. The exact simulator energy gap could veto those alarms if the ground energy were known.

\section{Energy coarse graining and a conversion control}\label{app:old}
For a general partition $\{P_x\}$, define $\Delta\rho=\sum_x P_x\rho P_x$, $p_x=\tr P_x\rho$, $V_x=\tr P_x$, $\rho_x=P_x\rho P_x/p_x$ on occupied blocks and $\kappa_x=P_x/V_x$. The standard decomposition \cite{Strasberg,Buscemi,Zhou} reads
\begin{align}
 O&=S_{\calP}(\rho)-S(\rho)=C+D_{\rm in},\notag\\
 C&=S(\Delta\rho)-S(\rho),\notag\\
 D_{\rm in}&=\sum_x p_x[\ln V_x-S(\rho_x)].
 \label{eq:old}
\end{align}
We use $C_E,D_E$ for the energy partition and $\eta=C/O$ when $O>0$, setting $\eta=0$ otherwise. For pure inputs and two blocks of ranks $V_L,V_H$ with lower-block probability $p$,
\begin{equation}
 \eta=\frac{h_2(p)}{h_2(p)+p\ln V_L+(1-p)\ln V_H}
\end{equation}
where the denominator is nonzero. Thus on the clean trajectories $\eta$ adds no information to $p$. For equal ranks $2^{n-1}$, $\eta\le1/n$. In 220 of 240 clean trajectories at least one step increased $\eta$ by more than $10^{-8}$.

The ratio is not a resource monotone for channels preserving block-diagonal states. Split two qubits by the first $Z$ outcome and start from $\ket{+}\ket{0}$. Depolarizing the second qubit leaves $C=\ln2$ and reduces $D_{\rm in}$ from $\ln2$ to zero, so $\eta$ increases from $1/2$ to one. In particular, an increase in $D_{\rm in}$ means a larger average deficit relative to the blockwise uniform states.

For the terminal channel in Eq.~\eqref{eq:noise},
\begin{equation}
 \Delta_E\Lambda\rho=(1-q)\Delta_E\rho+q\sigma_g
       =\Delta_E\Lambda\Delta_E\rho .
\end{equation}
Consequently $D_E$ has the same change on matched inputs $\rho,\Delta_E\rho$. The two terms of Eq.~\eqref{eq:old} can compensate even when the input coherence has no effect on $D_E$ at the output.

\subsection{A nontrivial equal endpoint}
Consider two blocks of dimension two in computational order. Choose the diagonal of $\rho$ to be $(3,1,1,3)/8$ and only two off-diagonal entries $\rho_{14}=\rho_{41}=1/4$ using one-based indices. Set $\rho_e=(1-e)\rho+e\ket{00}\bra{00}$. Its eigenvalues are $(1-e)/8$ twice and
\[
 \frac{3+e\pm 2\sqrt{5e^2-2e+1}}{8}.
\]
We use bits in this paragraph for comparison with the earlier formulation. At $e=0$ one finds $O=0.45120506$. The change in $O$ is $-0.00202690$ at $e=0.25$ and $+0.00023991$ at $e=0.26$ to the precision shown. Continuity gives a nonzero root, numerically $e_*=0.25897214$. Here $C$ falls by $0.13132195$ bits, $D_{\rm in}$ rises by the same amount, and $\eta$ changes from $0.581738$ to $0.290691$. The control identity applies with $\sigma_g$ replaced by $\ket{00}\bra{00}$. The equality is an endpoint property.

\subsection{A transfer that does depend on coherence}
Let $\mathcal K=\{\sum_x u_x\kappa_x\}$ with $u$ a probability vector. Direct expansion gives
\begin{equation}
 D\left(\rho\middle\|\sum_x u_x\kappa_x\right)=O(\rho)+\KL(p\|u).
\end{equation}
A channel $\Phi$ preserving $\mathcal K$ thus obeys $O'\le O$ and $D_{\rm in}'-D_{\rm in}\le C-C'$. In fact, let $\omega_\rho=\sum_x p_x\kappa_x$. Then
\[
 O(\Phi\rho)\le D(\Phi\rho\|\Phi\omega_\rho)
 \le D(\rho\|\omega_\rho)=O(\rho).
\]
Equality holds precisely when $\Phi\omega_\rho=\omega_{\Phi\rho}$ and one recovery channel recovers both inputs $\rho,\omega_\rho$ from their outputs. The first condition follows from the unique minimizer above, the second from the Petz criterion \cite{Petz}. To attain equality, measure the first qubit in the $X$ basis, reset it to $\id/2$ and prepare the second in $\ket0$ or $\ket1$ according to the sign. Every block-diagonal input maps to $\id/4$. On $\ket+\bra+\otimes\id/2$, $(C,D_{\rm in})$ changes from $(\ln2,0)$ to $(0,\ln2)$. Pinching the input first makes both output terms zero. This channel illustrates detectable transfer. No conclusion about the gradients of an unrelated circuit follows from that transfer.

\section{Reproduction and numerical checks}\label{app:checks}
Each initialization uses NumPy's default generator with seed $20000+j$ for $j=0,\ldots,239$. The first 50 paired runs reuse those angles. The sweep uses $\beta=i/29$, $i=0,\ldots,29$. At each update we compute the full noiseless gradient by reverse differentiation and verify all components by the $\pm\pi/2$ parameter-shift rule \cite{Schuld,Wierichs}. We then apply Eq.~\eqref{eq:terminal} to obtain the terminal gradient. A separate shift calculation evaluates the channel cost on both shifted states, summing the energies of the two unnormalized projected amplitudes for its pinching term. Trajectories and Monte Carlo experiments use double precision. The five-sector construction also uses rational intervals, and selected moment equations use higher precision. The following checks were performed on the released run.
\begin{itemize}
\setlength{\itemsep}{1pt}
\item Across $320\times151\times32$ derivatives, the maximum absolute difference between the two methods, both before and after the terminal channel, was below $10^{-12}$. At 30 randomly selected stored points, independent matrix exponentiation and central differences verified the state features and sector derivatives to $10^{-10}$ and $10^{-8}$, respectively.
\item For each recorded state we evaluated $J$ by both the rank-weighted entropies and Eq.~\eqref{eq:f}. The direct energy drop under the optimized unitary agreed with Eq.~\eqref{eq:gain} to within $10^{-12}$ on the main pre- and post-channel records. The four-site ground energy is $-5.22625186$. With $E_0<0$ and $L\ge p E_0$, we checked $D_E\le\ln10-(L/E_0)\ln(10/6)$.
\item The root formula was checked against direct constrained minimization over $2K$ probabilities using all $2^K$ sign inequalities. We tested 25 random laws at each of $K=2,3,4,5$, with positive weights and $|r_c|<0.98$. The maximum absolute difference in objective was below $10^{-9}$.
\item Sampling seeds are 965 for projection checks, 76413 for conditional tests, 6742 for the Ising shot experiment, 4162 for the pulse comparison, 57732 for size ensembles, 9890 for forecast resampling, and 698 for the independent matrix checks. The intervals describe Monte Carlo or seed variability under these protocols. They do not include experimental systematics.
\end{itemize}

\paragraph{Independent checks and tolerances.}
A second implementation propagates all forward tangent vectors and indexes computational basis amplitudes independently. For the same 320 trajectories, pre- and post-channel gradients agreed with the reverse calculation to $7\times10^{-14}$ and recorded state features to $6\times10^{-14}$. The four redundant $R_x$ angles differed by up to $2.15\times10^{-8}$ because Adam amplifies roundoff near zero. All other angles agreed to $2\times10^{-13}$. The earlier simulation archive used Python 3.12.16. The numerical results distributed with this release were regenerated under 64-bit CPython 3.13.5 on Linux with NumPy 2.3.5, SciPy 1.17.0, scikit-learn 1.8.0, Matplotlib 3.11.2 and mpmath 1.3.0. The archive specifies the package versions and single-thread settings. The code specifies sampling order and tie rules.

At $K=2$, enumerating all 20,474 count vectors with $1\le N\le24$ gave a maximum discrepancy below $1.1\times10^{-14}$ between $N\widehat J$ and the explicit log-likelihood difference. For each of $a=0.1,0.3,0.6$, we checked the primal and dual values and feasibility in the same enumeration. Of 61,422 inputs, 11,860 used the endpoint $t=1$. The maximum absolute gap on active inputs was below $3.1\times10^{-16}$.

For 80 further random interior laws, 20 per $K=2,\ldots,5$, we enumerated every ternary action and all assignments with at most two positive levels. Agreement with the interval algorithm was within $10^{-12}$. We minimized the divergence separately under each of $F(q)\le d$ and $G_{\phi^*}(q)\le d$ using the original $2K$ cells. The maximum discrepancies from the scalar solution were $6.88\times10^{-13}$ and $1.14\times10^{-13}$ or less. We used SLSQP with objective tolerance $5\times10^{-13}$ and a nonbinding cell floor of $10^{-7}$. Each of the 243 points underlying Fig.~\ref{fig:frontier} was also checked against Eq.~\eqref{eq:frontier} to $10^{-8}$. For $\mathrm{R}$, symmetry allows equal speeds in the two weak groups. The strong group is at unit speed by the capped inner solution. Above the plateau the common weak speed is $(s-0.32)/0.16$.

For Fig.~\ref{fig:moments}, we separately solved the two moment equations together with the target equation at 70-digit working precision. Differentiating the two parametrized paths independently reproduced the maximum reconstruction error. All 83 pairs of plotted endpoints before typesetting agreed within $10^{-14}$. The equal-weight construction was also checked by solving its three matching equations simultaneously. For the C versus GE comparison we recomputed each sine and cosine difference by the angle addition formulas. Across 1,008 component rows the largest absolute difference in a mean or standard error was below $10^{-12}$.

The additional seeds are 84153 for optimization checks, 88872 for Table~\ref{tab:kt} and 357121 for the shared-budget policies. Pilot and validation batches are generated independently before any policy is applied. We store the per-initialization averages for paired uncertainty calculations. A numerical tolerance of $10^{-13}$ is used in classifying a strict improvement. No gate or readout noise is added to these comparisons.

We tested the two curvature inequalities for 100,000 independent five-sector inputs with Dirichlet$(1,\ldots,1)$ weights and independent biases uniform on $[-0.998,0.998]$ (seed 69821). For Fig.~\ref{fig:fixed}, the maximum rate discrepancy between the direct cell program and the fixed-pulse factor was below $2\times10^{-12}$.

We also constructed the joint measurement effects and the two controlled circuits of Sec.~\ref{sec:ising} as matrices on all four qubits. For 128 independent angle vectors per circuit, drawn uniformly on $[-\pi,\pi]$ per component with seed 27357, the largest entrywise difference between gate synthesis and direct exponentiation was below $6\times10^{-16}$.

\section{Computing and checking the matched comparisons}\label{app:implement}
\subsection{A scalar calculation for C and H}
Let $p$ now be the positive pilot fit. Work in the frame of its sector signs and write $x_c=|r_c(p)|$. Write $y_c$ for a projected mean in this frame, $v_c$ for the sine of the selected angle in that frame, and $z_c'=\sqrt{1-y_c^2}$. In H, $v_c=a$ even when $y_c$ becomes negative. In C, $v_c$ is $y_c$ clipped at $a$ since the optimizer can be taken aligned. Reversing a negative $y_c$ preserves the capped constraint and improves the divergence when $x_c>0$. For $x_c=0$ uniqueness gives $y_c=0$ in C.

Dropping the sector index, put $f_v=yv-h(v)z'$ and $T_b=bv-h(v)(1-by)/z'$, with $b$ the sign in this frame. Write the multiplier in Eq.~\eqref{eq:groupfactor} as $\eta=t/(1-t+td)$. The factor, projected weights and fitted means satisfy
\begin{align}
 V_b&=\frac{1-t+tT_b}{1-t+td},\qquad
 w_c^*\ \propto\ \frac{w_c}{1-t+t f_{v_c}},\notag\\
 x&=\frac{(1-t)y+tv}{1-t+t f_v}.
 \label{eq:inner}
\end{align}
These identities follow by summing and differencing the two equations $p_b=q_b^* V_b$. Normalize the weights to sum to one. Conversely, imposing $\sum w_c^* f_{v_c}=d$ makes the proportionality constant $1-t+td$ and recovers both cell equations.

Write $k=1-t$. In C the interior branch $x(k+td)\le a$ has the solution in Eq.~\eqref{eq:shrink} with $r_c=x$ and $\delta=t$. This branch ends at $y=a$ by Eq.~\eqref{eq:inner}. On the remaining branch of C and throughout H, set
\[
 B=k-xta,\quad E=xtd,\quad U=xk-ta.
\]
Then $By+E\sqrt{1-y^2}=U$ and
\[
 y=\frac{BU-E\sqrt{B^2+E^2-U^2}}{B^2+E^2}.
\]
For C, $x(k+td)>a$ implies $t<(1-a)/(1-d)<1/(1+a)$, using $d<a^2$. For H use $0\le t<1/(1+\sqrt{2d})$. Hence $k>ta$ in either case on this branch, so $B>0$ and $B^2-U^2=(1-x^2)(k^2-t^2a^2)>0$. The displayed root lies in $(-1,1)$ and solves the unsquared equation, uniquely by concavity and opposite endpoint signs relative to $U$. In C, substitution at $y=a$ gives $a-x(k+td)<0$, so the capped root exceeds $a$.

For C, $f_v\ge0$. For H, $f_a\ge-\sqrt{a^2+d^2}=-\sqrt{2d}$. Our intervals therefore keep all weight denominators positive. At a root the reconstructed identity $q^*V=p$ guarantees positive factors. For active fits, bracket the gain equation starting at $t=0$. As $t\uparrow1$ in C, all cells enter the interior branch with $y\to0$. At the upper endpoint for H, all means tend to $-a/\sqrt{2d}$ by substitution and uniqueness, so the limiting gain is $-\sqrt{2d}$. The gain equation changes sign relative to $d$ in each case. Every root gives the unique projection by the tangent argument. We use 45 bisection steps, check the cell identities and the gain residual, and abstain on inactive fits. A separate implementation of H uses the half-angle variable $(U-E)/(B+\sqrt{B^2+E^2-U^2})$ and reconstructs $p/q^*$ directly.

For arbitrary tied groups the closed form above need not apply. The code enumerates small signed partitions, computes the maximizing angles by clipped two-argument arctangents, and solves the constrained divergence minimization on the original cells. Theorem~\ref{th:orderedpulse} reduces the list in the maximization in Eq.~\eqref{eq:groupenergy} at positive target. We retain all failure constraints in the common null of Eq.~\eqref{eq:existencegain}. Only the slope solver uses the interval recursion of Sec.~\ref{sec:speed}.

\subsection{Resources and sampling order}
\begin{center}
\small
\begin{tabular}{@{}lccccc@{}}
\toprule
Task & $K$ & Settings & Read & Pulse & Ancillas\\
\midrule
Reflection & 2 & 1 & 1 & $\le6$ & 0\\
Local & 4 & 1 & 0 & $\le4$ & 0\\
\bottomrule
\end{tabular}
\end{center}
Read and pulse count logical CNOTs per diagnostic copy and per subsequent application, respectively. The construction in Sec.~\ref{sec:ising} assumes the indicated connections. Neither the time to route gates nor finite precision is included. One accepted pulse requires another preparation. Measuring its achieved energy on hardware would incur a separate sampling cost.

For each seed, generate the matched laws $\mathrm L,\mathrm R$ in turn at $(a,N)=(0,64),(0.30,256),(0.30,512)$. Next process the ring at $k=0,60,120$, then the local input, each at $N=512,2048$. Within each case draw the pilot batches for all initializations, then their independent validation batches, with signs ordered $+,-$ inside each sector. The six base policies and the two crossed rules reuse these batches. We report all 15 pairwise contrasts for each positive-target case in the data supplement. Repeating seed 357121 with a new stream 780193 leaves the initialization ensemble unchanged.

\paragraph{Numerical checks.}
On 100 additional interior laws (25 per $K=2,\ldots,5$, seed 149103), we minimized directly in the $2K$ cell probabilities under the C envelope, its selected fixed pulse, and the H pulse. We also compared the optimal exponent for a signed partition against the optimum for its contact pulse. The four maximum discrepancies were below $3\times10^{-12}$ nats. These checks used SLSQP with objective tolerance $3\times10^{-13}$ and a nonbinding probability floor $10^{-10}$. An independent simulation with separately constructed trajectories, slope rules and energy factors reproduced the six policies for both streams. The maximum absolute deviation in the ten recorded per-initialization summaries was below $4\times10^{-13}$. These numerical comparisons test implementations under the stated sampling law. The risk bound follows from the conditional expectation inequality.

\subsection{Factors in the crossed experiment}\label{app:crossed}
For GE put $v_c=\sin|\phi_{{\rm G},c}|$ and $k_c=h(v_c)$. Each angle is aligned to the fitted sign. The equations for H apply cellwise with $a,d$ in $B,E,U$ replaced by $v_c,k_c$, respectively. Keep the target $d=h(a)$ unchanged in the normalization of $V$ and the gain equation. In particular
\[
 B=1-t-xtv_c,\quad E=xt k_c,\quad U=x(1-t)-tv_c.
\]
With $b_*=\max_c\sqrt{2k_c}>0$ search $0\le t<1/(1+b_*)$. Since $b_*\ge v_c$, the same root solves the unsquared equation. The weight denominators are positive. At the upper limit, sectors attaining $b_*$ have $y_c\to-v_c/b_*$ and $f_{v_c}\to-b_*$. Their unnormalized weights diverge. All other denominators stay positive, so the total gain tends to $-b_*$. This brackets the root for an active pulse. We bisect 46 times and form the tangent factor, checking the cell and gain equations to $10^{-10}$. A zero pulse or inactive fit gives the constant factor one.

For CS, with original sign $b$ let $Z_{cb}=bu_c-a$, $u=\phi_{\rm C}/\tau$. Choose $\ell\ge0$ maximizing
\[
 \sum_{cb}\widehat p_{cb}\ln(1+\ell Z_{cb}),\qquad
 \ell<1/(a+\|u\|_\infty),
\]
where $\widehat p$ is the smoothed pilot. The derivative decreases strictly. If it is nonpositive at zero we take $\ell=0$. Otherwise the upper endpoint forces a negative divergent derivative since every cell has positive fitted mass. We use 46 bisections. The factor $1+\ell Z_{cb}$ has expectation at most one whenever $u\cdot m\le a$. Proposition~\ref{prop:finite-sharp} puts every common failure in this null. Both GE and CS fit entirely before validation.

\paragraph{Checks on the selection and summary calculations.}
For $K=3,4,5$ we used respectively $30,20,3$ positive-target instances, with $L=1$ or $2$ and seed 8579. The script includes ties and zero biases. Among 3,213 nonempty signed partitions up to relabeling and group reversal, the ordered search needed 255 across the same inputs. It agreed with exhaustive maximization to $10^{-9}$ nats, including a check after reversing sector order and alternating signs. A separate enumeration evaluates Eq.~\eqref{eq:orderfactor} at the selected levels. Its log objective reproduced the primal result within $10^{-10}$ nats.

For Eq.~\eqref{eq:expansion} and Proposition~\ref{prop:existencegap} we checked probability projections using square roots of cell masses as separate optimization variables. As a check with two active groups and one idle sector, take $w=(0.1,0.25,0.15,0.3,0.2)$ and $r=(0.2,-0.79,-0.45,-0.87,0.1)$, with signed group labels $(1,-1,2,2,0)$ and $\tau=0.35$. The two sides in Eq.~\eqref{eq:asymptoticOE} bound the squared-coefficient difference $0.031341$ between $0.022954$ and $0.042927$. The limiting coefficient of $\sqrt{2d}$ is $0.026149$. At $d=10^{-7}$ the scaled difference is $0.026122$.

For the entropy comparison we tested the curvature chain on $10^5$ five-sector laws with Dirichlet$(1,\ldots,1)$ weights and biases uniform on $[-0.999,0.999]$ (seed 99017). On the first 1,000 laws we also checked the two interpolants in Proposition~\ref{prop:moments} on a grid and compared the bounds with the exact gain functional. Independent 48-digit decimal arithmetic recovered the interval endpoints in Fig.~\ref{fig:moments} to the displayed precision.

A separate implementation constructs the four-qubit state by tensor products of local unitaries, differentiates a local factor in each layer and fits the validation laws via square-root odds. For both streams it reproduces all 144 original policy summaries and all 360 pairwise contrasts including their standard errors. The 144 arrays for the crossed study and the S and H controls agree to $4\times10^{-13}$ entrywise. These arrays contain per-initialization means or, for $\mathrm L$ and $\mathrm R$, individual batch outcomes. All 264 rows in the crossed file are checked against the corresponding arrays.

\paragraph{Checks of the additional bounds and event decomposition.}
For Proposition~\ref{prop:knownA}, we tested 500 seven-sector distributions with seed 878202. We drew the cap uniformly on $[0.3,0.98]$, the relative magnitudes uniformly on $[0.04,0.97]$ and the weights from a symmetric Dirichlet law with parameter two. All gains lay in the predicted intervals. For the interior cases of the two mixtures and the five-sector example, we also solved the simultaneous primal moment equations and the two linear interpolation systems at 65-decimal working precision. The primal and dual expectations agreed within $10^{-49}$, and the gain endpoints agreed with the scalar computation within $10^{-13}$.

An additional enumeration (seed 831944) compared 738 nonempty signed partitions with 64 ordered candidates on 12 instances, including tied and zero biases. The optimal values agreed within $10^{-9}$ nats. A separate calculation using local shifted gate derivatives and the log shifts of Appendix~\ref{app:orderedpulse} regenerated the 144 arrays for the crossed comparisons. The frequency entries agreed exactly and the maximum absolute difference was below $4\times10^{-14}$. Both implementations formed Eq.~\eqref{eq:parts} before averaging. The release includes the component estimates for five contrasts, twelve settings and both draw streams.

\section{Ordering the angles by conditional bias}
\label{app:orderedpulse}
\begin{proof}[Proof of Theorem~\ref{th:orderedpulse}]
If $E_{d,L}^\tau(p)=0$, take the all-idle partition. Otherwise start with a maximizing partition in Eq.~\eqref{eq:groupenergy}, its projection $q^*$ and its contact pulse $\phi^*$ from Theorem~\ref{th:groupenergy}.

\emph{Factors that allow reassignment.}
In sector $c$ write the angle as $\epsilon\arcsin v$, with $\epsilon=\pm1$ and $0\le v\le\sin\tau$. Orient the outcome as $b=\epsilon B$ and put $a_b=q_{c,\epsilon b}$ for a trial law $q$. For any $\ell\in\R$ define
\[
 T_b(v,\ell)=bv-h(v)e^{-b\ell}.
\]
Since $a_+e^{-\ell}+a_-e^\ell\ge2\sqrt{a_+a_-}$, the sum $\sum_b a_bT_b(v,\ell)$ bounds the sector gain from below, including at zero cell masses. For the contact pulse, setting $\ell=\operatorname{atanh}(\epsilon r_c(q^*))$ gives equality at $q^*$ and the tangent in Eq.~\eqref{eq:groupfactor}. The shifts $\ell$ may differ even within a tied group.

At least one contact magnitude is nonzero since $d>0$. Its $b=-1$ coefficient is negative. Positivity of the contact factor thus implies $1-\eta d>0$. With $\kappa=\eta/(1-\eta d)>0$, that factor becomes
\begin{equation}
 V=\frac{1+\kappa T}{1+\kappa d}.
 \label{eq:orderfactor}
\end{equation}
Keep $\kappa$ fixed. For any new pulse $\phi$ and any sector shifts giving positive numerators, Eq.~\eqref{eq:orderfactor} still satisfies $\EE_q V\le1$ whenever $G_\phi(q)\le d$. This follows by summing the sector bounds. The choice of shifts affects only the test.

\emph{Optimizing a sector.}
Write $u=\epsilon r_c(p)\in(-1,1)$ and let $S(u,v)$ be the largest conditional expected log numerator over admissible shifts. Set $S(u,0)=0$. For $v>0$, positivity at $b=-1$ requires $\kappa v<1$. Put
\[
 \alpha=\operatorname{atanh}(\kappa v),\qquad
 \chi=\frac{\kappa h(v)}{\sqrt{1-\kappa^2v^2}}.
\]
With $z=\ell+\alpha$ the numerator factors as
\[
 1+\kappa T_b=\sqrt{1-\kappa^2v^2}\,e^{b\alpha}
 (1-\chi e^{-bz}).
\]
Hence a shift exists precisely when $0<\chi<1$ given $\kappa v<1$, and its domain is $|z|<-\ln\chi$. Since $v^2+h(v)^2=2h(v)$, the two restrictions are equivalent to $2\kappa^2h(v)<1$ for $v>0$. This condition is independent of the sector bias, so every positive contact level can be offered in every sector. We obtain
\begin{align*}
 S(u,v)&=\tfrac12\ln(1-\kappa^2v^2)+\alpha u\\
 &\quad+\max_{|z|<-\ln\chi}
 \sum_{b=\pm1}\frac{1+bu}{2}\ln(1-\chi e^{-bz}).
\end{align*}
The maximized sum is even in $u$ by reversal of $b,z$. Thus $u=x_c$ is optimal. The objective in $z$ is strictly concave and tends to $-\infty$ at either endpoint because $|u|<1$. Its unique maximizer satisfies
\[
 \frac{(1+u)e^{-z}}{1-\chi e^{-z}}
 =\frac{(1-u)e^z}{1-\chi e^z}.
\]
Clearing denominators gives $\sinh z=u(\cosh z-\chi)$. Thus $\sinh(z-\operatorname{atanh}u)=-\chi u/\sqrt{1-u^2}$, which specifies $z$ smoothly. Its derivative drops out by stationarity. At $u=x\in[0,1)$ we obtain
\begin{align*}
 \partial_x S(x,v)
 &=\alpha+\tfrac12\ln\frac{1-\chi e^{-z}}{1-\chi e^z}\\
 &=\alpha+\operatorname{atanh}x-z\\
 &=\alpha+\operatorname{arsinh}
 \frac{\chi x}{\sqrt{1-x^2}} .
\end{align*}

\emph{Ordering and attainment.}
Both $\alpha$ and $\chi$ increase strictly with positive $v$ on the admissible domain. Hence $\partial_x S(x,v)$ increases strictly with $v$, including the idle derivative zero. At $x=0$ the maximizing shift has $z=0$ and $S(0,v)<0$ for $v>0$.

Offer every sector the distinct positive contact levels and zero. Choose the smallest maximizer of $S(x_c,v)$. For $v_2>v_1$, the difference $S(x,v_2)-S(x,v_1)$ increases strictly in $x$. Thus the choices are nondecreasing, equal biases in magnitude receive the same level and zero biases idle. Drop unused levels. The new pulse respects the cap and the level budget.

For its signed partition $\varpi'$ and optimized shifts, the sectorwise choices can only increase $\EE_p\ln V$ since the denominator in Eq.~\eqref{eq:orderfactor} is unchanged. The log-sum inequality on the failure set of the new pulse gives
\begin{align*}
 E_{d,L}^\tau(p)&\ge R_{\varpi',\tau}(p,d)\\
 &\ge\min_{q:G_\phi(q)\le d}\KL(p\|q)\\
 &\ge\EE_p\ln V\ge E_{d,L}^\tau(p).
\end{align*}
The last bound uses the original contact value $\EE_p\ln(p/q^*)$. At the new partition's projection $q$ all bounds are tight, forcing $\EE_q V=1$ by the log-sum inequality. Hence $d=\EE_q T\le G_\phi(q)\le F_{\varpi',\tau}(q)\le d$. The ordered pulse itself attains contact.
\end{proof}

\section{Numerical checks of the decision bounds}
\label{app:scalar}
\subsection{From summaries to a pulse decision}
Use the baseline of Proposition~\ref{prop:joint}. For Fig.~\ref{fig:nesting} we vary the upper law $U_z$ and, separately for each statistic, find the lower law with the same expectation by bisection. Every maximum is obtained on this path since it traverses the full summary range. To compute Table~\ref{tab:risk} we match both the expectations and the slopes of the two endpoints, independently of the plotting grid. The equal-slope calculation and a separate linear program on 8,001 evenly spaced nodes agree to within $5.4\times10^{-11}$ in absolute error radius for all three scalars. The program maximizes the difference of two gains subject to two normalized, nonnegative weight vectors, each with the given first two moments and both sharing the extra expectation. The grid is a numerical check on the continuous result.

\par\medskip\noindent\begin{minipage}{\linewidth}
\centering\captionsetup{type=figure}
\begin{tikzpicture}
\begin{axis}[paperplot,width=.99\linewidth,height=4.92cm,
 xmin=.24,xmax=.72,ymin=0,ymax=590,xtick={.24,.36,.48,.60,.72},ytick={0,150,300,450},
 xlabel={Middle node $z$ of $U_z$},ylabel={$10^6$ half-width},legend pos=north east]
\addplot[thick,brick,dashed] coordinates {
(0.240,0.000000000) (0.246,44.081667179) (0.252,84.298422181) (0.258,121.162106606)
(0.264,155.082276383) (0.270,186.392242787) (0.276,215.367200018) (0.282,242.237186806)
(0.288,267.196570105) (0.294,290.411124269) (0.300,312.023408851) (0.306,332.156917771)
(0.312,350.919325037) (0.318,368.405055342) (0.324,384.697342757) (0.330,399.869896168)
(0.336,413.988258977) (0.342,427.110928495) (0.348,439.290284574) (0.354,450.573365396)
(0.360,461.002519769) (0.366,470.615958829) (0.372,479.448225228) (0.378,487.530594144)
(0.384,494.891417610) (0.390,501.556421426) (0.396,507.548962179) (0.402,512.890250514)
(0.408,517.599545707) (0.414,521.694325714) (0.420,525.190436156) (0.426,528.102221132)
(0.432,530.442638282) (0.438,532.223360134) (0.444,533.454863463) (0.450,534.146508105)
(0.456,534.306606484) (0.462,533.942484886) (0.468,533.060537401) (0.474,531.666273281)
(0.480,529.764358398) (0.486,527.358651346) (0.492,524.452234681) (0.498,521.047441706)
(0.504,517.145879162) (0.510,512.748446113) (0.516,507.855349281) (0.522,502.466115042)
(0.528,496.579598253) (0.534,490.193988053) (0.540,483.306810734) (0.546,475.914929782)
(0.552,468.014543111) (0.558,459.601177547) (0.564,450.669680544) (0.570,441.214209112)
(0.576,431.228215923) (0.582,420.704432512) (0.588,409.634849484) (0.594,398.010693604)
(0.600,385.822401631) (0.606,373.059590710) (0.612,359.711025117) (0.618,345.764579124)
(0.624,331.207195703) (0.630,316.024840758) (0.636,300.202452507) (0.642,283.723885635)
(0.648,266.571849719) (0.654,248.727841424) (0.660,230.172069856) (0.666,210.883374395)
(0.672,190.839134248) (0.678,170.015168837) (0.684,148.385628037) (0.690,125.922871130)
(0.696,102.597333186) (0.702,78.377377402) (0.708,53.229131721) (0.714,27.116307781)
(0.720,0.000000000)
};
\addlegendentry{$M_3$}
\addplot[thick,ink,densely dotted] coordinates {
(0.240,0.000000000) (0.246,23.994177242) (0.252,46.767471780) (0.258,68.406548013)
(0.264,88.987245599) (0.270,108.576307314) (0.276,127.232767590) (0.282,145.009079418)
(0.288,161.952037143) (0.294,178.103538357) (0.300,193.501217645) (0.306,208.178977404)
(0.312,222.167435262) (0.318,235.494303410) (0.324,248.184711933) (0.330,260.261485791)
(0.336,271.745383164) (0.342,282.655301424) (0.348,293.008455820) (0.354,302.820535031)
(0.360,312.105837021) (0.366,320.877388033) (0.372,329.147047083) (0.378,336.925597933)
(0.384,344.222830181) (0.390,351.047610898) (0.396,357.407947959) (0.402,363.311046096)
(0.408,368.763356526) (0.414,373.770620864) (0.420,378.337909976) (0.426,382.469658291)
(0.432,386.169694030) (0.438,389.441265764) (0.444,392.287065634) (0.450,394.709249522)
(0.456,396.709454439) (0.462,398.288813334) (0.468,399.447967520) (0.474,400.187076866)
(0.480,400.505827896) (0.486,400.403439905) (0.492,399.878669171) (0.498,398.929811361)
(0.504,397.554702161) (0.510,395.750716192) (0.516,393.514764228) (0.522,390.843288730)
(0.528,387.732257701) (0.534,384.177156844) (0.540,380.172979999) (0.546,375.714217818)
(0.552,370.794844630) (0.558,365.408303426) (0.564,359.547488885) (0.570,353.204728349)
(0.576,346.371760635) (0.582,339.039712555) (0.588,331.199073000) (0.594,322.839664422)
(0.600,313.950611527) (0.606,304.520306969) (0.612,294.536373800) (0.618,283.985624415)
(0.624,272.854015699) (0.630,261.126600008) (0.636,248.787471651) (0.642,235.819708403)
(0.648,222.205307598) (0.654,207.925116254) (0.660,192.958754622) (0.666,177.284532480)
(0.672,160.879357393) (0.678,143.718634068) (0.684,125.776153818) (0.690,107.023972994)
(0.696,87.432279120) (0.702,66.969243270) (0.708,45.600857008) (0.714,23.290751984)
(0.720,0.000000000)
};
\addlegendentry{$M_4$}
\addplot[thick,ocean] coordinates {
(0.240,0.000000000) (0.246,3.413774035) (0.252,6.799114928) (0.258,10.155036084)
(0.264,13.480525305) (0.270,16.774543629) (0.276,20.036024108) (0.282,23.263870541)
(0.288,26.456956155) (0.294,29.614122228) (0.300,32.734176647) (0.306,35.815892412)
(0.312,38.858006065) (0.318,41.859216052) (0.324,44.818181010) (0.330,47.733517970)
(0.336,50.603800482) (0.342,53.427556646) (0.348,56.203267052) (0.354,58.929362616)
(0.360,61.604222310) (0.366,64.226170783) (0.372,66.793475860) (0.378,69.304345909)
(0.384,71.756927082) (0.390,74.149300404) (0.396,76.479478712) (0.402,78.745403437)
(0.408,80.944941203) (0.414,83.075880248) (0.420,85.135926651) (0.426,87.122700344)
(0.432,89.033730906) (0.438,90.866453115) (0.444,92.618202252) (0.450,94.286209129)
(0.456,95.867594827) (0.462,97.359365132) (0.468,98.758404628) (0.474,100.061470448)
(0.480,101.265185634) (0.486,102.366032099) (0.492,103.360343145) (0.498,104.244295522)
(0.504,105.013900977) (0.510,105.664997263) (0.516,106.193238578) (0.522,106.594085362)
(0.528,106.862793445) (0.534,106.994402450) (0.540,106.983723433) (0.546,106.825325676)
(0.552,106.513522577) (0.558,106.042356560) (0.564,105.405582936) (0.570,104.596652613)
(0.576,103.608693594) (0.582,102.434491121) (0.588,101.066466406) (0.594,99.496653784)
(0.600,97.716676206) (0.606,95.717718902) (0.612,93.490501091) (0.618,91.025245574)
(0.624,88.311646043) (0.630,85.338831940) (0.636,82.095330682) (0.642,78.569027065)
(0.648,74.747119676) (0.654,70.616074124) (0.660,66.161572953) (0.666,61.368462106)
(0.672,56.220693900) (0.678,50.701266560) (0.684,44.792160507) (0.690,38.474271892)
(0.696,31.727344193) (0.702,24.529899357) (0.708,16.859170863) (0.714,8.691042615)
(0.720,0.000000000)
};
\addlegendentry{$J$}
\end{axis}
\end{tikzpicture}

\begin{tikzpicture}
\begin{axis}[paperplot,width=.99\linewidth,height=3.44cm,
 xmin=108.2,xmax=108.8,ymin=-.57,ymax=1.57,
 xtick={108.2,108.35,108.5,108.65,108.8},
 xticklabels={108.2,108.35,108.5,108.65,108.8},
 ytick={0,1},yticklabels={Odd,Even},xlabel={$10^3$ guaranteed gain}]
\addplot[brick,dashed] coordinates {(108.5,-.57) (108.5,1.57)};
\addplot[very thick,mark=|,mark size=3pt,ink] coordinates {(108.240563886,1) (108.441270491,1)};
\addplot[only marks,mark=*,ink,mark options={draw=white,fill=ink}] coordinates {(108.268152114,1)};
\addplot[very thick,mark=|,mark size=3pt,ocean] coordinates {(108.559045557,0) (108.773058733,0)};
\addplot[only marks,mark=*,ocean,mark options={draw=white,fill=ocean}] coordinates {(108.740685667,0)};
\end{axis}
\end{tikzpicture}
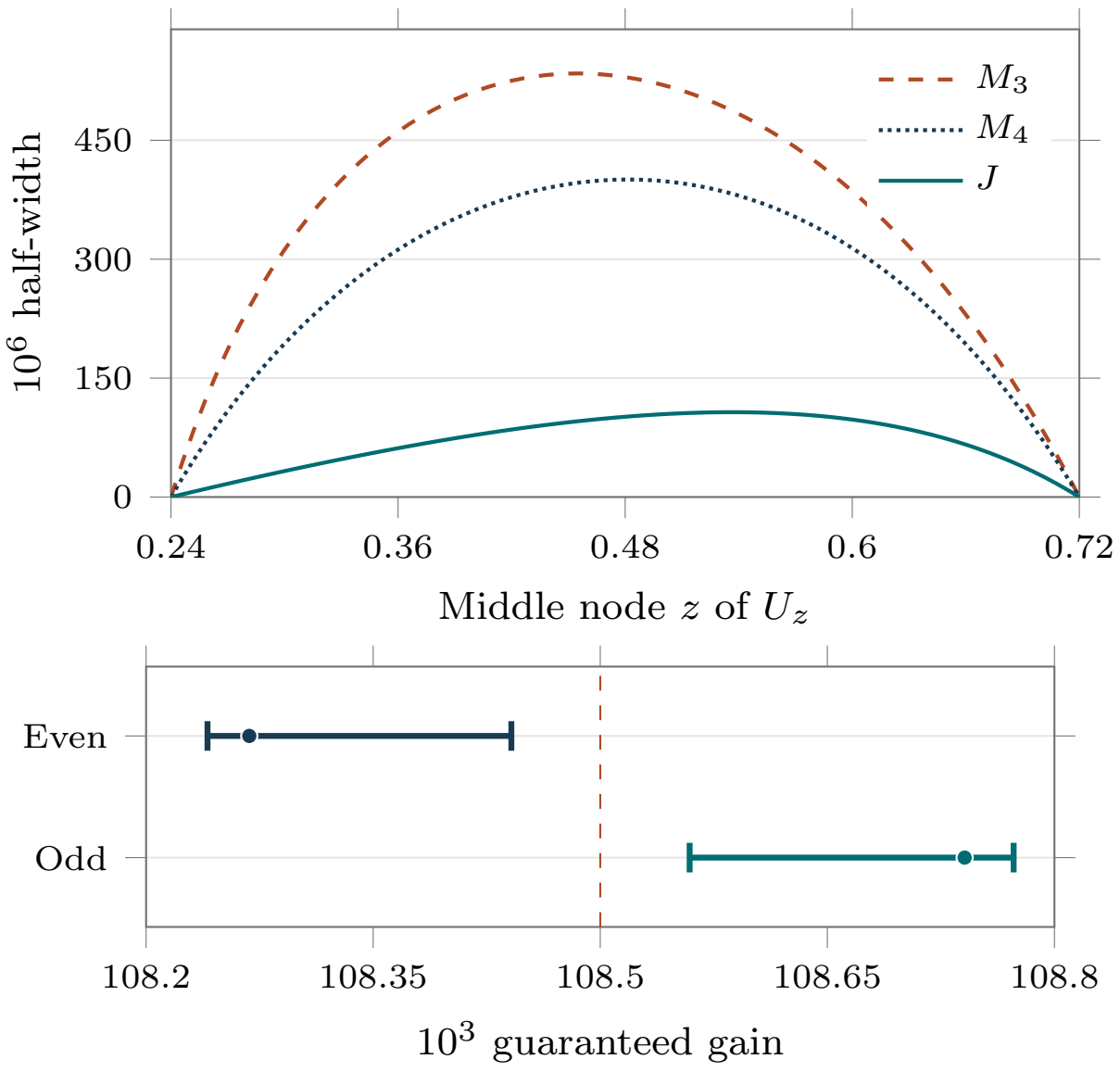
\caption{Sharp uncertainty for the fixed pulse of Fig.~\ref{fig:moments}. Top, half-widths for three added scalars evaluated at the same law $U_z$. Bottom, two preparations with identical first four moments. Dots show their guarantees. Bars use each preparation's entropy in addition to the baseline, dropping the higher moments. The vertical line is the target $0.10850$.}
\label{fig:nesting}
\end{minipage}\par\medskip

\paragraph{A three-sector test of strictness.}
The law $V=U_{0.60}$ has masses $(3/10,8/15,1/6)$ at $(0,0.60,0.96)$. Its gain is $0.1083796491$. Each upper bound is this same value. The final column of Table~\ref{tab:risk} shows why only OE among the three individual summaries certifies $G>0.108$.

\par\medskip\noindent\begin{minipage}{\linewidth}
\centering\captionsetup{type=table}
\caption{One additional population summary. The widest interval is at $y_*$. The final column is the sharp lower guarantee for $U_{0.60}$ in units of $10^{-3}$.}\label{tab:risk}
\footnotesize\setlength{\tabcolsep}{3.35pt}
\begin{tabular}{@{}lrrrr@{}}
\toprule
Extra & $y_*$ & $10^6 R$ & $R_0/R$ & $10^3 g_-$ \\
\midrule
None & --- & 1277.438 & 1.000 & 107.3364 \\
\midrule
$M_3$ & .279381 & 534.317 & 2.391 & 107.6080 \\
$M_4$ & .238537 & 400.520 & 3.189 & 107.7517 \\
$J$ & .205873 & 107.008 & 11.938 & 108.1842 \\
\bottomrule
\end{tabular}
\end{minipage}\par\medskip

This decision can be checked with rational inequalities. The law $L_{0.12}$ exceeds $V$ in $M_3,M_4$ by $0.009216,0.00626688$, respectively. Conversely $j(V)-j(L_{0.16})>0.00011005$. For the latter bound, sum the series for $f$ through degree 48 and bound the remaining positive tail by $x^{50}/[50\cdot49(1-x^2)]$. Squaring rational bounds on the square roots gives
\[
 G(L_{0.12})<0.10786,\quad G(L_{0.16})>0.10815 .
\]
Monotonicity of the lower path completes the check. For the joint comparison in Proposition~\ref{prop:joint}, the supplement uses interval arithmetic at 50 decimal digits. The nodes use $\cos(\pi/5)=(1+\sqrt5)/4$ and $\cos(2\pi/5)=(\sqrt5-1)/4$. The two tangent slopes are ratios of derivatives of finite weighted sums with respect to their free nodes. No root finder is needed for the strict comparison.

\subsection{A large cost near the decision boundary}
For a fixed pulse $\phi$ and target $d$ put
\[
 I_\phi(p,d)=\min_{q:G_\phi(q)\le d}\KL(p\|q).
\]
Suppose a decision based on $N$ independent copies measured in the given setting accepts with probability at least $\pi$ at $p$ and at most $\alpha<\pi$ on \emph{every} law in the displayed null. Applying the data processing argument of Eq.~\eqref{eq:nshot} to this binary event gives
\[
 N I_\phi(p,d)\ge
 \pi\ln(\pi/\alpha)+(1-\pi)\ln[(1-\pi)/(1-\alpha)] .
\]
All null laws are relevant because a compatible state attains the guarantee. The expression on the right is $1.90644205418$ at $(\pi,\alpha)=(0.80,0.05)$.

\par\medskip\noindent\begin{minipage}{\linewidth}
\centering\captionsetup{type=table}
\caption{Necessary number of fixed-readout shots for a prescribed pulse. The divergence is in nats per shot.}\label{tab:cost}
\footnotesize\setlength{\tabcolsep}{2.4pt}
\begin{tabular}{@{}lrrrr@{}}
\toprule
Law & $d$ & $G_\phi-d$ & $I_\phi$ & $N$ bound \\
\midrule
R & .10800 & $1.89128\times 10^{-3}$ & $2.22582\times 10^{-5}$ & 85652 \\
$\mathbf{x}_1$ & .14897 & $4.46775\times 10^{-5}$ & $1.42728\times 10^{-8}$ & 133571304 \\
\bottomrule
\end{tabular}
\end{minipage}\par\medskip

The two independent calculations use a tangent test factor and the cell probabilities at the constrained projection, respectively. R uses the prescribed signs of Fig.~\ref{fig:moments}. The other law is the first five-sector vector of Proposition~\ref{prop:five}. We use the ceiling before rounding the divergence. The bounds are necessary and need not suffice. If exact moments or a finite list of possible states restrict the null, recompute the projection. A pilot choosing among pulses with a different target also defines a different experiment.

\subsection{Which returned angles change the gain?}
\label{app:saturation}
Use the two independent draw streams of Table~\ref{tab:parts}, retaining their shared initial states. On the initial ring count a sector as saturated when $|\phi_c|\ge\tau-10^{-12}$ radians. Every returned pulse in the four crossed arms reached the cap in at least one sector. Table~\ref{tab:sat} partitions the first term of Eq.~\eqref{eq:parts}. On every joint return we found $|\phi_{{\rm C},c}|\le|\phi_{{\rm GE},c}|+10^{-12}$ in each sector. This ordering is an empirical observation. The grouping is descriptive because the pilots determine which angles saturate.

\par\medskip\noindent\begin{minipage}{\linewidth}
\centering\captionsetup{type=table}
\caption{Saturated sector counts on joint returns at initialization. Shares use 99,050 joint returns. Contributions to $10^3$ times C minus GE gain use all 122,880 trials, counting zero outside the indicated class.}\label{tab:sat}
\footnotesize\setlength{\tabcolsep}{4.4pt}
\begin{tabular}{@{}lrrrr@{}}
\toprule
GE & C & Batches & Share (\%) & $10^3$ contrib. \\
\midrule
1 & 1 & 70086 & 70.76 & -0.305833 \\
2 & 1 & 28935 & 29.21 & -0.424098 \\
2 & 2 & 29 & .03 & 0 \\
1 & 2 & 0 & .00 & 0 \\
\bottomrule
\end{tabular}
\end{minipage}\par\medskip

\par\medskip\noindent\begin{minipage}{\linewidth}
\centering\captionsetup{type=table}
\caption{C minus GE at 2,048 shots per trial. We average the two streams within each start, then report mean and paired standard error over 240 starts. Adequacy is in percentage points. Gain includes zero for abstention.}\label{tab:replicate}
\footnotesize\setlength{\tabcolsep}{4.4pt}
\begin{tabular}{@{}lrr@{}}
\toprule
Input & Adequacy (pp) & $10^3$ gain \\
\midrule
Step 0 & $+1.138\pm0.320$ & $-0.690\pm0.065$ \\
Step 60 & $+2.930\pm0.620$ & $-0.618\pm0.076$ \\
Step 120 & $+0.126\pm0.070$ & $-0.101\pm0.020$ \\
\midrule
Local & $+0.181\pm0.084$ & $-1.003\pm0.048$ \\
\bottomrule
\end{tabular}
\end{minipage}\par\medskip

At initialization, C yielded less mean gain than GE for 196 starts, more for 37 and the same for seven, using $10^{-13}$ as the tie tolerance. The corresponding counts for adequacy were 34, 68 and 138. Among the 68 starts with increased adequacy, gain rose for 34 and fell for 34. We averaged the two streams within each start and resampled 240 starts with replacement 25,000 times (seed 844720). Paired 95\% percentile intervals were $[0.566,1.816]$ percentage points for adequacy and $[-0.820,-0.566]$ for $10^3$ times gain. These descriptive intervals average over simulated starts and records, with no multiplicity correction. Table~\ref{tab:replicate} reports other inputs at the same shot count. The sign reversal for the matched R law in Sec.~\ref{sec:ising} cautions against extrapolating a candidate ordering.

\section{Joint recovery and decision reversal}
\label{app:jointcert}
For the calculations in this appendix, $\rho=0.96$, $\mu=a_1=0.48$, $q=0.3456$ and $\sin\theta=0.30$ with $\theta\in(0,\pi/2)$. We write $c=1-\cos\theta$.

\subsection{Upper and lower certificates for the joint radius}
The lower bound uses one pair of probability laws. The upper bound must hold for \emph{every} matched pair. Take the following terminating decimals as exact rationals.
{\scriptsize
\begin{align*}
 b&=.31879908518468287444800546549312768809922611285675,\\
 b'&=.88254211961680362774680292165018027261019438967845.
\end{align*}}
For any three proposed nodes $x,y,z$, set
\[
 w_x=\frac{q-a_1(y+z)+yz}{(x-y)(x-z)}
\]
and use cyclic permutations for the other masses. These are the expectations of the Lagrange cardinal polynomials, so the baseline holds identically.

Take $\nu_-$ on $0,b,b'$ and write $t_i=\EE_-[(\rho-X)X^i]$ for $0\le i\le3$. Solve
\[
 t_{i+2}-u t_{i+1}+v t_i=0,\qquad i=0,1 .
\]
The determinant $t_0t_2-t_1^2$ is positive by nonzero variance under the tilted law. Let $a,a'$ be the ordered roots of $x^2-ux+v$ and take $\nu_+$ on $a,a',\rho$. The nodes satisfy
\[
 0<a<b<a'<b'<\rho
\]
and both laws have positive masses. For $\nu_+$ the polynomial $(\rho-x)(x^2-ux+v)$ vanishes on the support. Its expectations after multiplication by $1,x$ vanish also for $\nu_-$ by construction. Since the lower moments match, the first equation forces equality of $M_3$ and the second forces equality of $M_4$. No tolerance for moment matching is needed. The two gains are approximately $0.1084275535430$ and $0.1089080487574$.

Let $P_\pm$ be the quartic interpolants of $h$ through the corresponding three nodes with double contact at each interior node. As in Proposition~\ref{prop:fourmax}, $P_-\le h\le P_+$. Write $P_+-P_-=\sum_{i=0}^4 e_i x^i$. Any pair with equal $Y$ gives the same expectation for each polynomial. Bounding its common third and fourth moments by $\rho^3,\rho^4$ gives
\begin{align*}
 \tfrac12[G(\nu_+)-G(\nu_-)]&\le R_{34},\\
 2 R_{34}/c &\le e_0+e_1 a_1+e_2q\\
 &\quad+|e_3|\rho^3+|e_4|\rho^4 .
\end{align*}
The nodes were found by seeking $e_3=e_4=0$. The bounds only require the verified inequalities $|e_3|,|e_4|<10^{-48}$. A separate linear program on 8,001 equally spaced nodes agrees to within $7\times10^{-11}$ in radius. The continuous certificate, rounded outwards, gives
\[
 240.2476072090192<10^6R_{34}<240.2476072090193 .
\]
An explicit near-optimal estimator is the expectation of $(P_++P_-)/2$ multiplied by $c$, plus $\mu\sin\theta-c$. Its error is bounded by half the expected polynomial gap times $c$, giving the same upper bound. In terms of the supplied moments it is approximately
\begin{align*}
 \widehat G_{34}&=0.1152119160710-0.0777306257382 M_3\\
 &\quad+0.0636474341307 M_4 .
\end{align*}
The certificate uses the unrounded polynomials.

\subsection{An independent bound on the entropy radius}
Choose $L=L_\ell$ and $U=U_z$ with the exact inputs
{\scriptsize
\begin{align*}
 \ell&=.19164832916914536768946250060177974248941813960038,\\
 z&=.53656674050077599486307205925630834705417173645483.
\end{align*}}
Here $J(U)<J(L)$. Increasing the upper path entropy to $J(L)$ increases its gain, so $[G(U)-G(L)]/2$ is a lower bound on $R_J$. The lower and upper supporting lines through $L$ and $U$ bound the width from above. Their difference is affine, so we need only its two values at the extreme feasible entropies. For clarity, the slopes are $c\,D_i(h)/D_i(f)$ for $i=L,U$, where $u=(q-a_1\ell)/(a_1-\ell)$ and
\begin{align*}
 D_L(k)&=k'(\ell)+k'(u)-2\frac{k(u)-k(\ell)}{u-\ell},\\
 D_U(k)&=k'(z)-\frac{(2z-\rho)k(z)}{z(z-\rho)}
                -\frac{zk(\rho)}{\rho(\rho-z)}.
\end{align*}
These forms cancel the quadratic part of the contact interpolants, using $k(0)=0$ for the upper formula. The bounds yield
\[
 107.0075597643417<10^6R_J<107.0075597643419 .
\]
Together the enclosures imply Eq.~\eqref{eq:jointnum}. Use the midpoint of the two supporting lines above as a fixed estimator. Its slope has magnitude below $0.098596$. A deterministic entropy error of at most $0.00135$ nats then gives an absolute error below $0.000240113<R_{34}$ when the baseline is exact. No sampling guarantee follows from this perturbation bound.

\subsection{Reading the two directions of separation}
\label{app:reverse}
In Table~\ref{tab:witness} the last column uses the true guarantee for each preparation. The bars in Fig.~\ref{fig:reversal} answer a different question. They show how much the guarantee could vary if one retained only the indicated summaries with the baseline. A bar entirely to the right of zero certifies success. A bar entirely at or to the left of zero rules it out.

\par\medskip\noindent\begin{minipage}{\linewidth}
\centering\captionsetup{type=table}
\caption{Six laws with the same baseline and $d=0.10850$. The first two pairs have five equal weights. The last pair uses two and three freely weighted atoms, respectively. $J$ is in nats.}\label{tab:witness}
\footnotesize\setlength{\tabcolsep}{2.0pt}
\begin{tabular}{@{}lrrrr@{}}
\toprule
Law & $J$ & $M_3$ & $M_4$ & $10^6(G-d)$ \\
\midrule
$E$ & .20258954 & .27648000 & .23224320 & $-231.848$ \\
$O$ & .20591225 & .27648000 & .23224320 & $+240.686$ \\
\midrule
$A_*$ & .20443184 & .28370585 & .24259437 & $-67.223$ \\
$B_*$ & .20443184 & .27219750 & .22618346 & $+77.912$ \\
\midrule
$L_*$ & .20423407 & .28623563 & .24516464 & $-104.080$ \\
$U_*$ & .20423407 & .26672437 & .21932176 & $+106.564$ \\
\bottomrule
\end{tabular}
\end{minipage}\par\medskip

\par\medskip\noindent\begin{minipage}{\linewidth}
\centering\captionsetup{type=figure}
\begin{tikzpicture}
\begin{axis}[paperplot,width=\linewidth,height=7.2cm,
 xmin=-320,xmax=320,ymin=-.55,ymax=5.55,
 xtick={-300,-200,-100,0,100,200,300},
 ytick={0,1,2,3,4,5},yticklabels={$U_*$,$L_*$,$B_*$,$A_*$,$O$,$E$},
 xlabel={$10^6(G-d)$},ymajorgrids=false,xmajorgrids=true,
 legend style={at={(.5,1.01)},anchor=south,font=\footnotesize,draw=none,legend columns=2,/tikz/every even column/.append style={column sep=12pt}}]
\addlegendimage{only marks,mark=*,ocean}\addlegendentry{$J$}
\addlegendimage{only marks,mark=diamond*,ink}\addlegendentry{$(M_3,M_4)$}
\addplot[brick,dashed,thin] coordinates {(0.000000000,-0.55) (0.000000000,5.55)};
\addplot[black!23,thin] coordinates {(-320.000000000,1.50) (320.000000000,1.50)};
\addplot[black!23,thin] coordinates {(-320.000000000,3.50) (320.000000000,3.50)};
\addplot[ocean,very thick,mark=|,mark size=2.3pt] coordinates {(-259.436114132,5.15) (-58.729509414,5.15)};
\addplot[only marks,mark=*,mark size=2.4pt,mark options={draw=white,fill=ocean}] coordinates {(-231.847886338,5.15)};
\addplot[ink,very thick,mark=|,mark size=2.3pt] coordinates {(-231.847886338,4.85) (240.685666685,4.85)};
\addplot[only marks,mark=diamond*,mark size=2.8pt,mark options={draw=white,fill=ink}] coordinates {(-231.847886338,4.85)};
\addplot[ocean,very thick,mark=|,mark size=2.3pt] coordinates {(59.045557486,4.15) (273.058732955,4.15)};
\addplot[only marks,mark=*,mark size=2.4pt,mark options={draw=white,fill=ocean}] coordinates {(240.685666685,4.15)};
\addplot[ink,very thick,mark=|,mark size=2.3pt] coordinates {(-231.847886338,3.85) (240.685666685,3.85)};
\addplot[only marks,mark=diamond*,mark size=2.8pt,mark options={draw=white,fill=ink}] coordinates {(240.685666685,3.85)};
\addplot[ocean,very thick,mark=|,mark size=2.3pt] coordinates {(-85.105155518,3.15) (126.298153123,3.15)};
\addplot[only marks,mark=*,mark size=2.4pt,mark options={draw=white,fill=ocean}] coordinates {(-67.223495526,3.15)};
\addplot[ink,very thick,mark=|,mark size=2.3pt] coordinates {(-110.365662195,2.85) (257.310460906,2.85)};
\addplot[only marks,mark=diamond*,mark size=2.8pt,mark options={draw=white,fill=ink}] coordinates {(-67.223495526,2.85)};
\addplot[ocean,very thick,mark=|,mark size=2.3pt] coordinates {(-85.105155518,2.15) (126.298153123,2.15)};
\addplot[only marks,mark=*,mark size=2.4pt,mark options={draw=white,fill=ocean}] coordinates {(77.912438355,2.15)};
\addplot[ink,very thick,mark=|,mark size=2.3pt] coordinates {(-262.968929696,1.85) (174.481587534,1.85)};
\addplot[only marks,mark=diamond*,mark size=2.8pt,mark options={draw=white,fill=ink}] coordinates {(77.912438355,1.85)};
\addplot[ocean,very thick,mark=|,mark size=2.3pt] coordinates {(-104.080067437,1.15) (106.564224919,1.15)};
\addplot[only marks,mark=*,mark size=2.4pt,mark options={draw=white,fill=ocean}] coordinates {(-104.080067437,1.15)};
\addplot[ink,very thick,mark=|,mark size=2.3pt] coordinates {(-104.080067437,0.85) (-104.080067437,0.85)};
\addplot[only marks,mark=diamond*,mark size=2.8pt,mark options={draw=white,fill=ink}] coordinates {(-104.080067437,0.85)};
\addplot[ocean,very thick,mark=|,mark size=2.3pt] coordinates {(-104.080067437,0.15) (106.564224919,0.15)};
\addplot[only marks,mark=*,mark size=2.4pt,mark options={draw=white,fill=ocean}] coordinates {(106.564224919,0.15)};
\addplot[ink,very thick,mark=|,mark size=2.3pt] coordinates {(106.564224919,-0.15) (106.564224919,-0.15)};
\addplot[only marks,mark=diamond*,mark size=2.8pt,mark options={draw=white,fill=ink}] coordinates {(106.564224919,-0.15)};
\end{axis}
\end{tikzpicture}
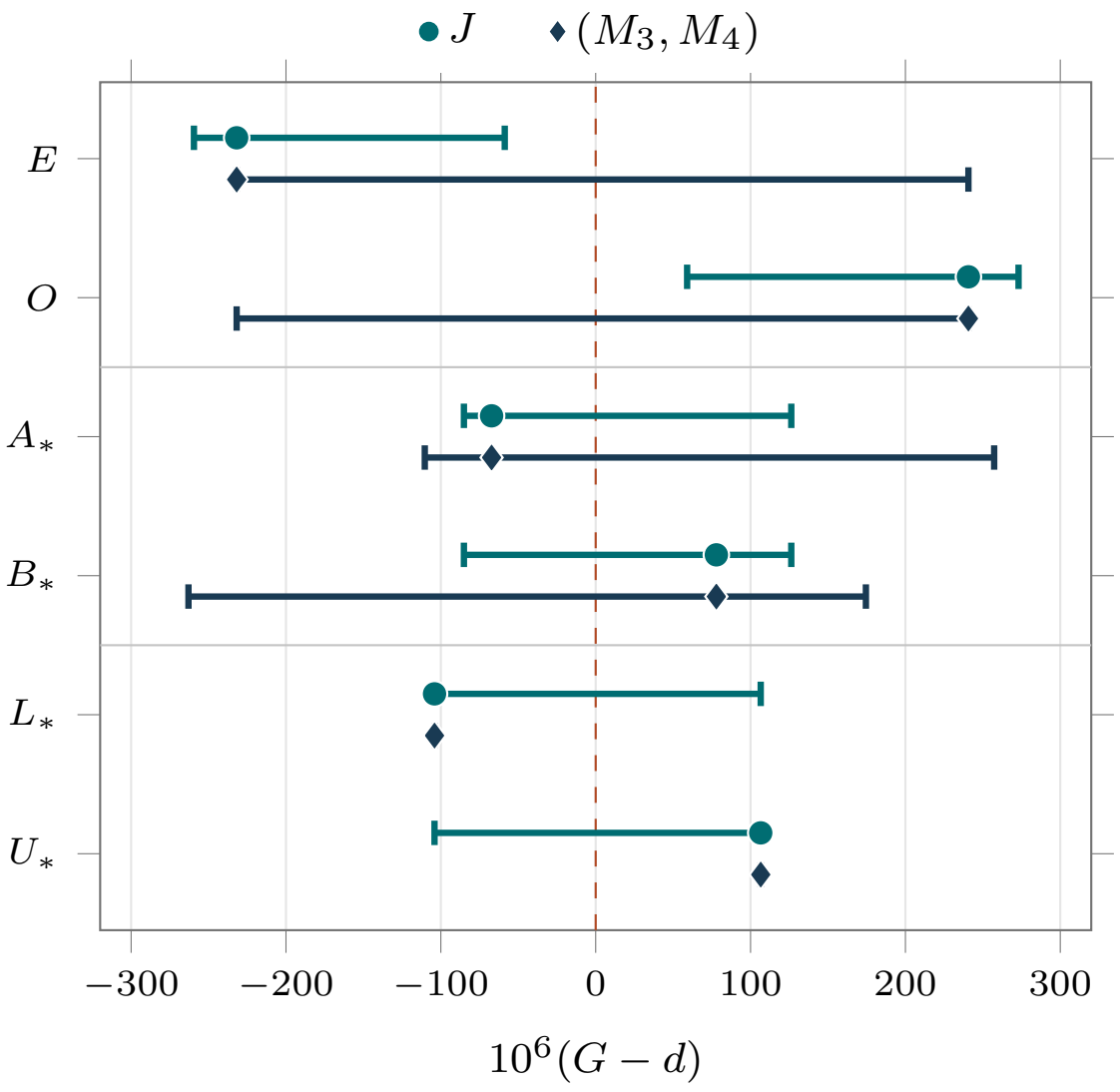
\caption{Sharp ranges of the guaranteed margin with arbitrary masses. In each row the upper segment uses $J$ and the lower uses both higher moments. Markers show the given law's guarantee. Singleton ranges appear as isolated diamonds. The dashed line is the decision boundary. Imposing five equal weights collapses the lower segments for $A_*,B_*$ to their diamonds while leaving the lower segments for $E,O$ intact.}
\label{fig:reversal}
\end{minipage}\par\medskip

For $A_*,B_*$ the entropy intervals in the free model coincide. To check the two free joint intervals, use each list's moments and repeat the quadratic construction above for each endpoint $v_0\in\{0,\rho\}$ with $t_i=\EE[|X-v_0|X^i]$. The endpoint and the two roots give the required three nodes. Positivity and exact matching are checked as above. The two Hermite bounds are attained, giving, to ten decimal places,
\begin{align*}
 I_{34}(A_*)&\simeq[0.1083896343,0.1087573105],\\
 I_{34}(B_*)&\simeq[0.1082370311,0.1086744816].
\end{align*}
Both straddle $0.10850$. When the five equal weights are known, the quintic argument in Proposition~\ref{prop:reverse} collapses each interval to its own marker. In contrast the $L_*,U_*$ joint intervals are already singletons with arbitrary masses.

\paragraph{Numerical verification.}
We use exact rational interval endpoints. Square roots are enclosed with integer square roots on a grid of spacing $10^{-90}$. For a positive logarithm argument reduce by powers of two to $y\in[1,2]$, put $r=(y-1)/(y+1)$ and use the first 100 terms of $2\operatorname{atanh} r$. The tail is bounded by
\[
 \frac{2(1/3)^{201}}{201(1-1/9)} .
\]
Outward rounding accounts for the finite grid. The same calculations enclose the sign changes defining both reverse examples, verify positive masses and bound the Radau nodes and gains. Separate high-precision programs compute the plotted endpoints and table entries by bisection. The interval certificates establish the comparisons independently of the plots.

\end{document}